\documentclass{aa}

\usepackage[utf8]{inputenc}
\usepackage{natbib}
\usepackage{graphicx}
\usepackage[section]{placeins}
\usepackage{txfonts}
\usepackage{hyperref}
\usepackage{upquote}
\usepackage{xspace}
\usepackage{multirow}
\usepackage{lastpage}
\usepackage{enumitem}
\makeatletter
\renewcommand*\aa@pageof{, page \thepage{} of \pageref*{LastPage}}
\makeatother

\newcommand{\mass}[1]{\ensuremath{#1\, \mathrm{M}_\odot}}

\def\Gaia{\textit{Gaia}\xspace}
\def\gmag{\ensuremath{G}\xspace}
\def\gbp{\ensuremath{G_{\rm BP}}\xspace}
\def\grp{\ensuremath{G_{\rm RP}}\xspace}
\def\trimmedrange{\ensuremath{QR_5}\xspace}
\def\trimmedrangeG{\ensuremath{\trimmedrange(\gmag)}\xspace}
\def\trimmedrangeRV{\ensuremath{\trimmedrange(\mathrm{RV})}\xspace}
\def\lpvcatDRthree{{DR3-LPV}\xspace}
\def\lpvcatDRfour{{DR4-LPV}\xspace}
\def\fieldName#1{{\texttt{#1}}}
\def\tableName#1{{\texttt{#1}}}

\newcommand{\InstSauverny}{1}
\newcommand{\InstPadova}{2}
\newcommand{\InstOAPD}{3}
\newcommand{\InstVienna}{4}
\newcommand{\InstEcogia}{5}
\newcommand{\Sednai}{6}
\newcommand{\InstESAC}{7}
\newcommand{\InstStarion}{8}
\newcommand{\InstCambridge}{9}

\title{\Gaia Data Release 4: The third \Gaia catalogue of Long-Period Variable candidates}

\subtitle{}

\titlerunning{\Gaia DR4 Long Period Variable candidates}
  
\author{
     N.~Mowlavi             \inst{\InstSauverny}         \corrauth{Nami.Mowlavi@unige.ch}
\and M.~Trabucchi           \inst{\InstPadova,\InstOAPD} \corrauth{Michele.Trabucchi@unipd.it}
\and T.~Lebzelter           \inst{\InstVienna}           \corrauth{Thomas.Lebzelter@univie.ac.at}
\and M. Audard              \inst{\InstSauverny}         \email{Marc.Audard@unige.ch}
\and C. Chaudet             \inst{\InstEcogia}           \email{Claude.Chaudet@unige.ch}
\and N. Chornay             \inst{\InstEcogia}           \email{Nick.Chornay@unige.ch}
\and B. Holl                \inst{\InstSauverny}         \email{Berry.Holl@unige.ch}
\and G. Jevardat de Fombelle\inst{\InstEcogia}           \email{Gregory.Jevardat@unige.ch}
\and K. Nienartowicz        \inst{\InstEcogia,\Sednai}   \email{Krzysztof.Nienartowicz@unige.ch}
\and L. Rimoldini           \inst{\InstEcogia}           \email{Lorenzo.Rimoldini@unige.ch}
\and P. Garc\'ia-Lario      \inst{\InstESAC}             \email{Pedro.Garcia.Lario@esa.int}
\and P. Gavras              \inst{\InstStarion}          \email{Panagiotis.Gavras@ext.esa.int}
\and D. W. Evans           \inst{\InstCambridge}         \email{dwe@ast.cam.ac.uk}
\and M. Riello              \inst{\InstCambridge}        \email{mriello@ast.cam.ac.uk}
\and L. Eyer                \inst{\InstSauverny}         \email{Laurent.Eyer@unige.ch}
}

\institute{
    Department of Astronomy, University of Geneva, Ch. Pegasi 51, CH-1290 Versoix, Switzerland
\and
    Dipartimento di Fisica e Astronomia, Universit\`a di Padova, Vicolo dell'Osservatorio 3, I-35122 Padova, Italy
\and
    INAF-Osservatorio Astronomico di Padova, Vicolo dell'Osservatorio 5, I-35122 Padova, Italy
\and
    University of Vienna, Department of Astrophysics, Tuerkenschanz\-strasse 17, A1180 Vienna, Austria
\and
    Department of Astronomy, University of Geneva, Chemin d'Ecogia 16, 1290 Versoix, Switzerland
\and
    Sednai S\`arl, Rue des Marbriers 4, 1204 Geneva, Switzerland
\and
    European Space Agency (ESA), European Space Astronomy Centre (ESAC), Camino bajo del Castillo, s/n, Urbanizaci\'on Villafranca del Castillo, E-28692 Villanueva de la Ca\~nada, Madrid, Spain
\and
    Starion for European Space Agency (ESA), Camino bajo del Castillo, s/n, Urbanizaci\'on Villafranca del Castillo, Villanueva de la Ca\~nada, E-28692 Madrid, Spain
\and
    Institute of Astronomy, University of Cambridge, Madingley Road, Cambridge CB3 0HA, United Kingdom
}

\abstract{
\Gaia DR4 provides about 2000~d of epoch photometry baseline in three bands, together with time series of radial velocity (RV) and low-resolution spectra.
}{
We present the third \Gaia catalogue of long-period variable (LPV) candidates, its construction, content and quality, with illustrative study cases.
}{
Candidates were taken from the \Gaia variability classification and filtered on colour, signal-to-noise ratio of the \gmag time series and number of epochs, with no amplitude condition.
Up to three photometric and RV periods were searched and used to fit Fourier models, with the photometric periods retained only if detected in at least two bands among \gmag, \grp, \gbp.
Carbon stars were identified from the epoch RP spectra, with a much improved procedure since \Gaia DR3.
}{
The catalogue contains 4\,437\,454 candidates, 28\,436 of them identified as carbon stars.
The candidates include pulsating, long-secondary-period (LSP), and ellipsoidal variables.
1\,208\,338 have a photometric model with up to three periods (the first one $>35$~d), 104\,842 of them also having an RV model.
Completeness is estimated above 90\% compared to OGLE and large-amplitude ASAS-SN LPVs, exceeding 98\% for the OGLE Miras and SRVs, and purity is estimated to be $\sim$95\% based on ASAS-SN classification.
The periods agree well with OGLE, best for Miras.
For the small-amplitude variables the two surveys prove complementary, \Gaia frequently returning the LSP where OGLE lists a shorter one.
A comparison with a reference sample of Galactic carbon stars confirms 91\% of the cross-matched ones as C-rich.
Three study cases are presented, the period--luminosity relations, LPV sub-classification into pulsating, LSP and ellipsoidal variables, and the \Gaia--2MASS diagram.
}{
This is the largest catalogue of LPV candidates to date, and the first \Gaia one to publish several periods per source with radial velocities, opening new ground for studies of multi-periodicity and binarity among red giants.
}


\begin{document}

\maketitle
\nolinenumbers

\section{Introduction}
\label{Sect:Introduction}

Long-period variables (LPVs) form the oldest-known group of variable stars, dating back to Fabricius' detection of Mira's variability in 1596 \citep{1997_Hoffleit}.
Their large variability amplitudes, reaching more than ten magnitudes in the visual for the most extreme Miras, make them easily and reliably detectable pulsators.
They also constitute the most numerous group of pulsating stars, representing the very late evolutionary stages of low- and intermediate-mass stars.
In \Gaia Data Release 3 (DR3), they constituted the largest group among the pulsating variables \citep{Eyer_etal_2023,Lebzelter_etal_2023}. 

The study of LPVs is motivated by several aspects of their nature.
First, their evolutionary phase, the Asymptotic Giant Branch (AGB), is a major contributor to the chemical enrichment of the interstellar medium, and pulsation plays a central role in driving the mass loss that feeds it \citep[e.g.][]{Hofner_Olofsson_2018}.
Second, they trace stellar populations over a wide range of ages, while their high luminosity and their large variability amplitudes make them detectable far into the Galaxy and beyond, so that they are excellent probes of Galactic structure and of the stellar content of nearby galaxies \citep[e.g.][]{Grady_Belokurov_Evans_2020}.
Finally, their variability follows period--luminosity (PL) relations, which makes them well suited as distance indicators \citep[e.g.][]{Wood_2000,Sanders_2023}. 

Although LPVs have been studied for more than 400 years, major advances were achieved in the past three decades thanks to the advent of large surveys in the Magellanic Clouds (MCs), which made it possible to identify features common to these individually very diverse stars \citep[e.g.][]{Wood_2000, Soszynski_etal_2007}.
The study of LPVs in Local Group galaxies and beyond benefits from the known distances of their host galaxies.
In contrast, the study of Galactic LPVs has long been hampered by the lack of reliable distances, available for only a small number of objects from interferometric maser measurements \citep[e.g.][]{Vlemmings_etal_2003, Vlemmings_vanLangevelde_2007, VERA_Collaboration_2020}.
The \Gaia mission has transformed this situation, providing distances, velocities and variability information consistently for a large number of LPVs throughout the Milky Way.

Long-period variable candidates have already been searched for and analysed in the two previous data releases, DR2 \citep{Mowlavi_etal_2018} and DR3 \citep{Lebzelter_etal_2023}, which delivered 151\,761 and 1\,720\,588 candidates for \gmag amplitudes larger than 0.2 and 0.1~mag, respectively.
These catalogues provided periods and amplitudes, in addition to the astrometric information available for these sources, and DR3 introduced a flag identifying carbon star candidates from the shape of their epoch RP spectra.
The \Gaia Focused Product Release (FPR) further provided radial-velocity (RV) time series for a subsample of 9\,614 of the DR3 LPVs \citep{Trabucchi_FPR_2023}.

This fourth \Gaia Data Release (DR4) covers over 2000~d of epoch photometry in three bands, time series of radial velocities (RVs) for the brighter objects, and time series of low-resolution spectra.
We refer to Eyer et al. (in prep.) for a general description of the DR4 variability processing under the responsibility of Coordination Unit 7 (CU7) within the Data Processing and Analysis Consortium (DPAC).
The subsequent analysis of the DR4 LPVs by the Specific Object Study work package within CU7 leads to this third catalogue of LPV candidates, hereafter denoted \lpvcatDRfour.

The catalogue construction and the derivation of the data products are described in Sect.~\ref{Sect:Catalogue}.
Section~\ref{Sect:quality} assesses the quality of the catalogue, including its completeness and purity.
Illustrative study cases are further presented in Sect.~\ref{Sect:cases}, while an additional application is illustrated in \citet{DR4-DPACP-277} with the derivation of distances to Galactic LPVs using the PL relations.
Section~\ref{Sect:Summary} summarises the paper.

Several appendices complete the main body of the paper.
Appendices~\ref{Appendix:Spectra} and \ref{Appendix:Periods} detail the procedures for the identification of carbon stars and for the extraction of the periods, respectively.
Appendix~\ref{Appendix:dr4_dr3} briefly compares the results of \lpvcatDRfour with those of DR3, and Appendix~\ref{Appendix:interCU} briefly compares it with CU5 and CU8 results.
Finally Appendix~\ref{Appendix:recommendations} lists our recommendations to the users of the catalogue.
Supplementary figures and tables mentioned in the main body of the text are provided in Appendix~\ref{Appendix:figures_tables}.

\section{Catalogue construction}
\label{Sect:Catalogue}

The \lpvcatDRfour catalogue is available in the table \tableName{vari\_long\_period\_variable} in the \Gaia archive.
We describe here the processing steps that led to its construction.

\subsection{Filtering criteria}
\label{Sect:catalogue_filter}

\begin{figure}
\centering
\includegraphics[width=\columnwidth]{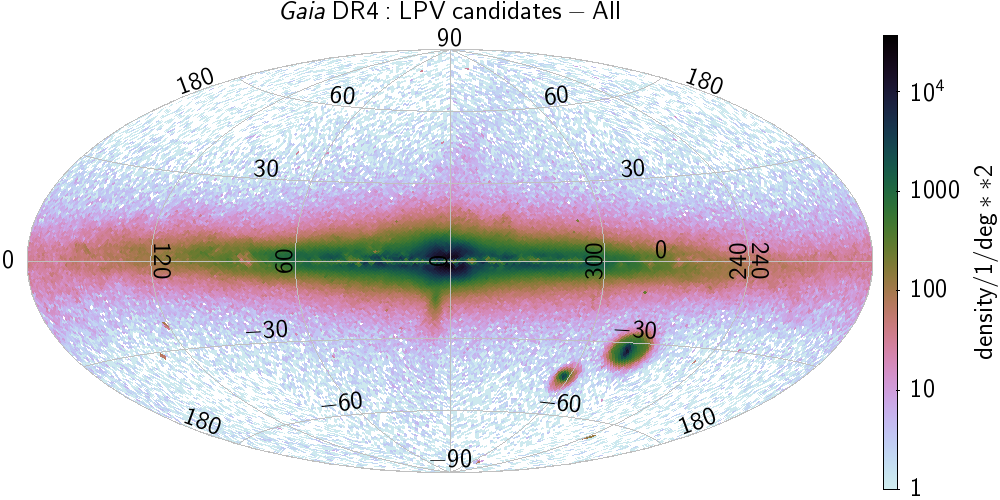}
\includegraphics[width=\columnwidth]{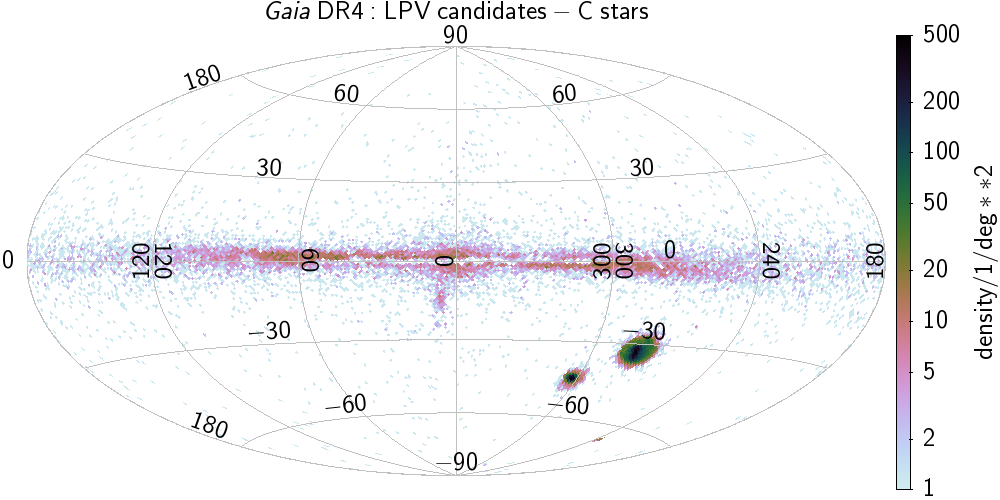}
\caption{Density map of the sky distribution in Galactic coordinates of LPV candidates published in \Gaia DR4.
\textit{Top panel}: all LPV candidates.
\textit{Bottom panel}: Carbon star candidates.
}
\label{Fig:Sky}
\end{figure}

The input list of LPV candidates is taken from table \tableName{vari\_classifier\_result} \citep{DR4-DPACP-258}, combining three criteria: $\texttt{prob\_lpv}\!>\!0.5$ in the one-versus-rest classifier \texttt{Ovr} (5\,087\,920 sources), $\texttt{prob\_m}\!>\!0.5$ in the same classifier (109\,932 more sources), and $\texttt{prob\_lpv}\!>\!0.5$ in the \texttt{Multiclass} classifier (an additional 466\,038 sources), where \texttt{prob\_lpv} and \texttt{prob\_m} are the probabilities in the mentioned classifiers to be, respectively, an LPV and a Mira.
When cross-validation classifications are available (\texttt{OvrCv} and \texttt{MulticlassCv}), i.e. for the sources used to train the classifiers, they are used instead of \texttt{Ovr} and \texttt{Multiclass} in order to avoid bias, following the recommendation of \citet{DR4-DPACP-258}.
The subclasses grouped under the LPV class of the one-versus-rest classifier are LPV, LSP, M, M|SR, OSARG, PPN, SARG, SR, SRA, SRB, SRC, SRD, and SRS \citep[see][for the definition of these acronyms]{DR4-DPACP-258}.
We note that the L class of irregular variables was not included in this LPV grouping (in either the one-versus-rest or the multiclass classifier) nor in the negative (`rest') class mixture of the one-versus-rest LPV classifier, as this class gathers poorly studied stars of uncertain nature.
Due to a processing-configuration issue, 552 of the training sources used in the classification procedure were not included in the input list of LPV candidates.
The resulting initial list of LPV candidates extracted from the classification results amounts to 5\,663\,338 sources.

This initial list is then filtered with three additional criteria:
the $\textrm{mean}(\gbp) - \textrm{mean}(\grp)$ colour must be greater than 1~mag (63\,997 sources removed);
the signal-to-noise ratio of the \gmag time series (i.e. its standard deviation over the root mean square of the epoch uncertainties) must be larger than 2, if $\textrm{mean}(\gmag)$ is fainter than 13~mag (883\,176 additional sources removed);
and both \gmag and \grp time series must consist of at least 20 epochs after outlier removal by CU7 (278\,511 additional sources removed)%
\footnote{
Throughout this paper, the \gmag, \gbp, \grp and RV time series are those cleaned by the CU7 variability processing (Eyer et al., in prep.).
}.
The signal-to-noise criterion is restricted to sources fainter than 13~mag in \gmag so as not to reject bright stars whose signal-to-noise ratio is lowered by gating or saturation (see Fig.~\ref{Fig:snr_vs_gmag} in Appendix~\ref{Appendix:figures_tables}).
In practice, this exemption retains only 42 sources.
All quantities used in the filtering criteria are available in table \tableName{vari\_summary} (fields \fieldName{mean\_mag\_bp}, \fieldName{mean\_mag\_rp}, \fieldName{mean\_mag\_g\_fov}, \fieldName{std\_dev\_over\_rms\_err\_mag\_g\_fov}, \fieldName{num\_selected\_g\_fov} and \fieldName{num\_selected\_rp}).
Additionally, five of the remaining sources failed during the LPV processing.

A very small number of sources in the resulting set of LPV candidates are found to overlap with other variability catalogues published in \Gaia DR4.
After inspection, 195 of them were removed from the catalogue of LPVs and kept only in the other catalogues: 158~Cepheids, 24~microlensing events, 8~active galactic nuclei, and 5~young stellar objects.

The resulting \lpvcatDRfour candidates contains 4\,437\,454 sources%
\footnote{
Additional potential LPV candidates are available in the classification table, see \citet{DR4-DPACP-258}.
}.
Their sky distribution is shown in Fig.~\ref{Fig:Sky} (top panel).

\subsection{Carbon star identification}
\label{Sect:catalogue_Cstar}

The classification of C-rich and O-rich LPVs is based on the time series of RP spectra, taking advantage of their distinctive shapes dictated by the molecular absorption bands visible in low-resolution spectra.
The main molecules responsible for the absorption bands in the RP spectral range are TiO and related oxides in O-rich red giants, and CN and C$_2$ in C-rich red giants.
Typical examples of O-rich and C-rich RP spectra are shown in Fig.~3 of \citet{Lebzelter_etal_2023}.
These distinctive spectral shapes, and in particular the pseudo-wavelength locations of the two highest peaks in the spectra, offer the possibility to determine the chemical type of the source.
The shape of the molecular bands of an LPV changes along its variability cycle as a result of temperature variations, especially in large-amplitude LPVs.
The spectral features are therefore measured in each individual epoch spectrum rather than in a mean spectrum, and then combined into a single result per source.

The approach adopted here is similar to that in \Gaia DR3, with two significant changes (see the details of the computations in Appendix~\ref{Appendix:Spectra}).
The first concerns the selection of the epoch spectra and the location of the peaks.
In \lpvcatDRthree, the two highest peaks were located in each smoothed epoch spectrum.
In \lpvcatDRfour, noisy epoch spectra are first discarded on the basis of their Abbe value \citep{Mowlavi_2014,Mowlavi_etal_2017}.
The dominant and second, if present, peaks are then located from the distributions of the peak pseudo-wavelengths over all valid spectra of the source, and epoch spectra with inconsistent peak locations are rejected.

The second change concerns the classification procedure.
In \lpvcatDRthree, it relied on a single quantity, the median over the epoch spectra of the pseudo-wavelength separation $\Delta\lambda_\mathrm{RP}$ between the two highest peaks, and resulted in a flag, \fieldName{is\_cstar}.
Sources with $\Delta\lambda_\mathrm{RP}>7$ were flagged as carbon stars, with a recommendation to restrict this flag to $7<\Delta\lambda_\mathrm{RP}<11$ and $\gbp<19$~mag to obtain a reliable sample \citep{Lebzelter_etal_2023}.
In \lpvcatDRfour, a source is classified as C-rich when enough of its epoch spectra show two consistent peaks and the median locations of these peaks fall within a box in the plane of the larger versus the smaller of the two peak pseudo-wavelengths (Fig.~\ref{Fig:min_max_pwl_peaks} in Appendix~\ref{Appendix:Spectra}).
The classification therefore no longer relies on the separation alone (Fig.~\ref{Fig:dr3_dr4_deltawl} in Appendix~\ref{Appendix:dr4_dr3}).
Moreover, sources for which the algorithm cannot reach a conclusion despite the presence of two peaks are now left unclassified.

In addition to the above two procedural changes, \lpvcatDRfour publishes eight fields from the spectral analysis, against two in \lpvcatDRthree (which were \fieldName{median\_delta\_wl\_rp} and \fieldName{is\_cstar}).
The eight fields are described in Appendix~\ref{Appendix:Spectra}.

A chemical type could be derived for 2\,033\,981 sources (46\%).
We note that interstellar extinction makes a source appear fainter, which lowers the signal-to-noise ratio of its RP spectra and can leave it unclassified, but it does not appear to move sources between the C-rich and O-rich classes (Sect.~\ref{Sect:quality_Cstars}).
Of the classified sources, 28\,436 (1.4\%) are carbon stars.
This fraction reflects the populations sampled.
It ranges from 0.18\% in the Galactic bulge to 23.6\% in the Large Magellanic Cloud (LMC) and 58.0\% in the Small Magellanic Cloud (SMC), as analysed in Sect.~\ref{Sect:quality_Cstars}.
The carbon star sky distribution is shown in Fig.~\ref{Fig:Sky} (bottom panel).

\subsection{Period determination and model fits}
\label{Sect:catalogue_period}

For each time series, candidate frequencies are searched with a least-squares periodogram and extracted iteratively, up to a maximum of three frequencies.
For the photometric time series, the frequencies independently found in the individual bands are reconciled into a common set of periods detected in at least two bands, as explained in Appendix~\ref{Appendix:Periods}.
This common set of at most three periods is subsequently used to model the \gmag, \gbp and \grp time series by a Fourier series containing a constant term and, for each period, the fundamental component and its first harmonic ($f$ and $2f$, respectively).
For the RV time series, a Fourier model is fitted to the time series with the detected period(s), independently of the photometric periods.
Each RV period is modelled by the fundamental component and up to two harmonics ($2f$ and $3f$).
The same reference time is used for all photometric and, if present, RV models.

A photometric model is published only when its period and Fourier parameters satisfy a set of quality criteria, and an RV model is released only for the subset of sources that additionally meet RV quality criteria, as described in Appendix~\ref{Appendix:Periods}.
In either case, only models whose primary period is longer than 35~d are kept, while secondary and tertiary periods may be somewhat shorter.
The number of published photometry frequencies equals 2, 4 or 6 (always including $f$ and $2f$).
The number of published RV frequencies, each RV period having a number of harmonics of its own, ranges from 1 to 8, for 79\,461, 19\,626, 4\,469, 944, 278, 53, 9 and 2 sources, respectively.
No source has the maximum of nine frequencies (three periods each with two harmonics).
All model parameters, the constant term, frequencies, amplitudes and phases, are published.

1\,208\,338 of the LPV candidates have their \gmag, \grp and \gbp models published in DR4 (664\,881, 360\,068 and 183\,389 with one, two and three fundamental periods, respectively), and 104\,842 of them also have a published RV model (95\,787, 7\,957 and 1\,098 with one, two and three fundamental periods, respectively).
Example time series are shown in Fig.~\ref{Fig:TimeSeries} of Appendix~\ref{Appendix:figures_tables}.

In the following, unless indicated otherwise, `period' refers to a fundamental of the Fourier model and not to its harmonics.
Two amplitude measures are used in this paper: the trimmed range \trimmedrange of a time series, the difference between its 95th and 5th percentiles, and the semi-amplitude $A$ of a Fourier term of the model (Eq.~\ref{Eq:fourier_model}).
The \trimmedrange values are available in table \tableName{vari\_summary} for the \gmag, \grp and \gbp time series, and in table \tableName{vari\_rad\_vel\_statistics} for the RV time series.
The amplitudes of the residual time series after subtraction of the published model, on the other hand, are provided in the \lpvcatDRfour catalogue (fields \fieldName{model\_[g,rp,bp,rv]\_qr5\_residuals}) when the corresponding model is available.

\subsection{Quality score}
\label{Sect:catalogue_score}

The reliability of the periodicity is graded by a quality score (\fieldName{score\_lpv}) ranging from~1 to~4.
Its \gmag distribution is shown in Fig.~\ref{Fig:hist_score} of Appendix~\ref{Appendix:Periods}.
This quantity does not represent the likelihood that a source is an LPV.
The meaning of its value is:
\begin{enumerate}
\item \fieldName{score\_lpv}=1 (3\,359\,364): no period (3\,229\,116), or period not common\footnote{
 A period is called common to two bands when it is detected independently in both, the two periods matching according to Eq.~\ref{Eq:period_match} in Appendix~\ref{Appendix:Periods}.
} to \gmag + \grp (130\,248).
Among them, 11\,657 also have RV period(s);
\item \fieldName{score\_lpv}=2 (593\,755): at least one common period in $\gmag\!+\grp$.
Among them, 17\,067 also have RV period(s);
\item \fieldName{score\_lpv}=3 (408\,217): at least one period common in $\gmag\!+\grp\!+\gbp$, but no RV period;
\item \fieldName{score\_lpv}=4 (76\,118): same as \fieldName{score\_lpv}=3, but with RV period(s).
\end{enumerate}

\begin{figure}
\centering
\includegraphics[width=\columnwidth]{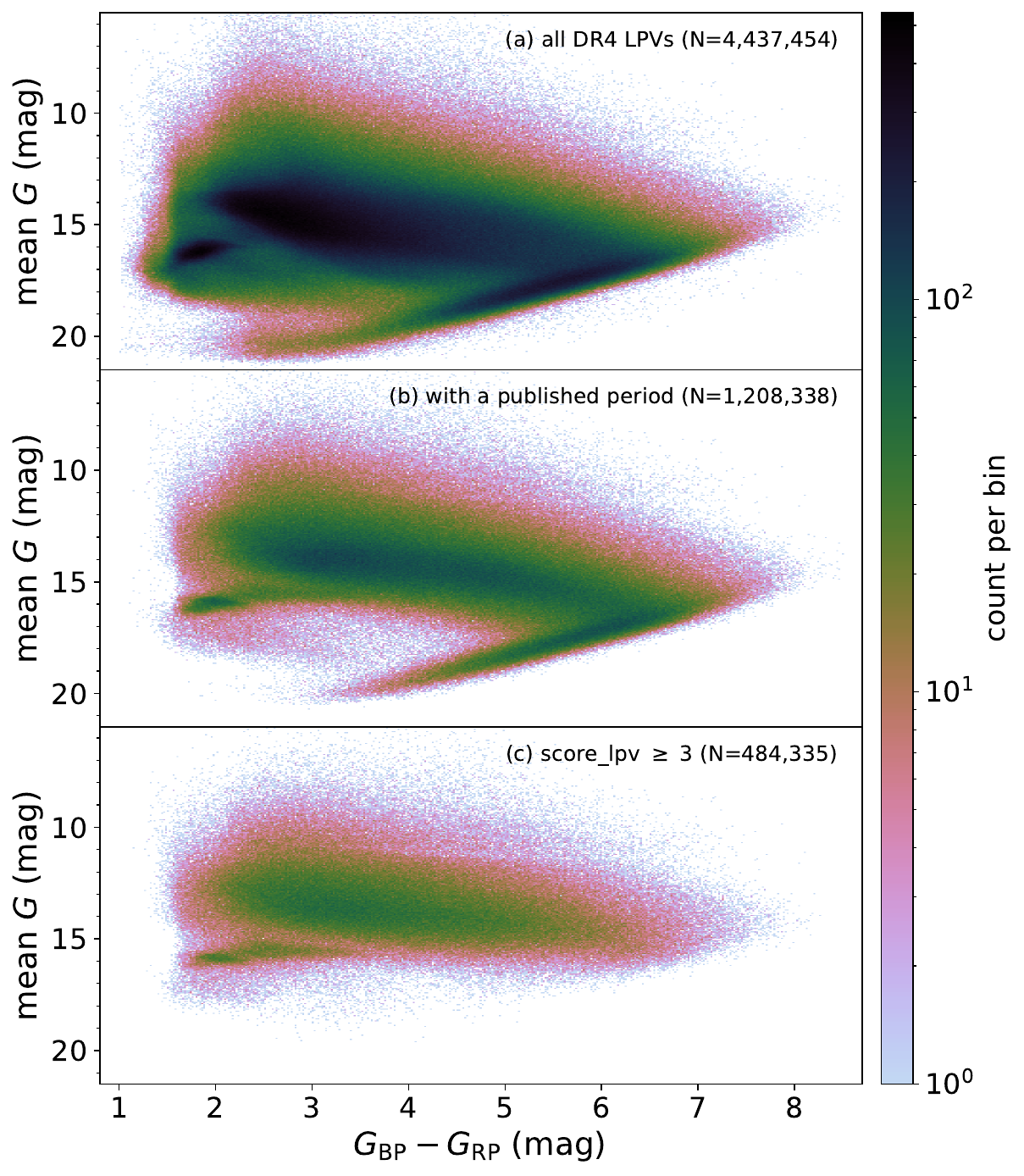}
\caption{Colour--magnitude diagram of \lpvcatDRfour in mean(\gmag) versus mean(\gbp) $-$ mean(\grp), for (a) all candidates, (b) those with a published photometric model, and (c) those with \fieldName{score\_lpv} $\geq$ 3.
The colour scale, common to the three panels, gives the number of sources per bin of 0.020~mag in colour and 0.049~mag in \gmag.
The \gmag axis has been truncated for better visibility.
}
\label{Fig:CM}
\end{figure}

The colour--magnitude diagram of the \lpvcatDRfour candidates is shown in Fig.~\ref{Fig:CM} for the full catalogue (panel a), for the candidates with a published photometric model (panel b), and for those with \fieldName{score\_lpv}\,$\geq$\,3 (panel c).

\section{Catalogue quality}
\label{Sect:quality}

The completeness and purity of \lpvcatDRfour are estimated in Sects~\ref{Sect:quality_completeness} and \ref{Sect:quality_purity}, respectively.
We then check the carbon-star classification in Sect.~\ref{Sect:quality_Cstars} and the periods determinations in Sect.~\ref{Sect:quality_periods}.
The quality of the photometric models is finally addressed in Sect.~\ref{Sect:quality_models}, where we also discuss the different mean photometric values available in DR4 for the LPVs.

\subsection{Completeness}
\label{Sect:quality_completeness}

We compare the \lpvcatDRfour catalogue with OGLE and ASAS-SN LPVs in Sects.~\ref{Sect:quality_completeness_OGLE} and \ref{Sect:quality_completeness_ASASSN}, respectively, and with a selected list of well known LPVs extracted from SIMBAD in Sect.~\ref{Sect:quality_completeness_SIMBAD}.

\subsubsection{Completeness with respect to OGLE}
\label{Sect:quality_completeness_OGLE}

\begin{figure*}
\centering
\includegraphics[width=\textwidth]{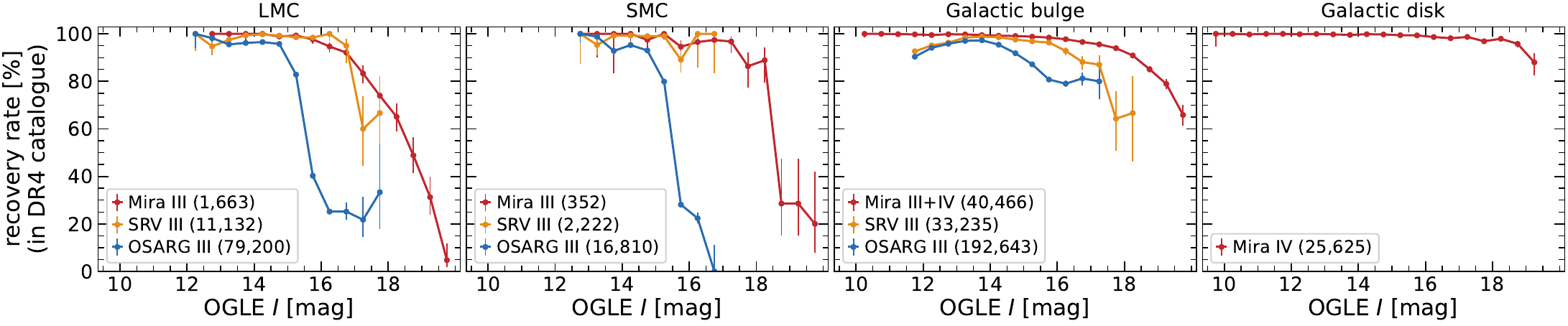}
\caption{
Recovery rate of \lpvcatDRfour candidates with respect to OGLE, as a function of the OGLE $I$ magnitude, for the LMC, the SMC, the Galactic bulge, and the Galactic disk (left to right).
The panels give the fraction of OGLE LPVs having a counterpart in \lpvcatDRfour within $1\arcsec$.
Miras, SRVs, and OSARGs are shown in red, orange, and blue, respectively.
In the disk, OGLE-IV released only Miras.
Error bars are 68\% binomial (Wilson) confidence intervals, and bins containing fewer than 5~sources are omitted.
}
\label{Fig:completeness_ogle}
\end{figure*}

The OGLE surveys provide catalogues of LPVs in the MCs, the bulge, and the disk \citep{Soszynski_etal_2009,2011AcA....61..217S,Soszynski_Udalski_etal_2013,Iwanek_etal_2022}, against which \lpvcatDRfour candidates can be compared.
The OGLE surveys are, however, not uniform.
The most complete census is found in the MCs, where OGLE has observed over 8~yr in the LMC ($\sim$500 observations per target) and up to 13~yr in the SMC ($\sim$850 observations), against $\sim$230 observations in the bulge and $\sim$130 in the disk.
The LPV selection also differs between the OGLE samples, being based, where applicable, on magnitude, light-curve amplitude and shape (inspected visually), and location in the PL diagrams, with contaminants removed in the MCs through their proper motions and, in the LMC, known YSOs and quasars.

The overall recovery rate of \lpvcatDRfour in the LMC reaches 90, 99 and 83\% ($1\arcsec$ crossmatch) for the Miras, SRVs and OSARGs, respectively.
The drop occurs mainly at the faint end (Fig.~\ref{Fig:completeness_ogle}, leftmost panel).
The number of missing Miras above $I=17$\,mag, for example, amounts to 143 out of 356.
Of these, 34 are absent from the classification, 82 have no best class, 2 have a non-LPV class, and the remaining 25 are filtered out by \lpvcatDRfour due to an insufficient number of \grp measurements.
The drop in the recovery rate of OSARGs above $I=15$~mag, on the other hand, is primarily related to the small amplitudes of these variables.
About one third of the missing ones are absent in classification, while $\sim$10\% of them did not reach a high enough LPV classification probability.
And of the remaining missing ones, 99\% were filtered out of \lpvcatDRfour due to poor \gmag signal to noise.
With amplitudes of the order of 0.01~mag in $I$, the scatter of OSARG light curves at faint magnitudes is small with respect to photometric uncertainties.
OGLE succeeds to extract their (multi-)periodic variability due to the large number of epochs ($\sim$500), which is not the case for \Gaia despite better per-epoch precisions (3--8~mmag in \gmag against 6--10~mmag in $I$ over $I = 15$--$17$~mag) and larger amplitudes in \gmag than in $I$.

A similar pattern is observed in the SMC (Fig.~\ref{Fig:completeness_ogle}, second panel), with recovery rates of 91, 98 and 66\% for the Miras, SRVs and OSARGs, respectively.

The overall recovery rates of Miras (98\%) and OSARGs (95\%) in the bulge (third panel in Fig.~\ref{Fig:completeness_ogle}) are better than in the MCs.
This is partly due to them being on average 0.9~mag brighter (in \gmag) in the bulge than in the MCs.
Another part is due to the fact that the OGLE survey is less complete in the bulge than in the MCs, where the stellar density is much higher and the number of OGLE measurements smaller.
The recovery rate of SRVs in the bulge (98\%) is comparable to that in the MCs.

In the disk, the Miras recovery rate reaches 99\% in OGLE-IV, and remains high down to the faintest magnitudes (rightmost panel in Fig.~\ref{Fig:completeness_ogle}).
This results from a larger number of \gmag measurements in the disk (mean of 88) compared to the bulge (mean of 62), and, for the faintest stars, a correspondingly larger number of \grp measurements, which keeps most of them above the 20 \grp measurements required for inclusion in \lpvcatDRfour (98\% in the disk versus 92\% in the bulge).

In conclusion, the overall completeness with respect to OGLE is above 92\%, with \Gaia recovery rates above 90\% up to at least \gmag$\simeq$18~mag for Miras and SRVs, and up to at least \gmag$\simeq$16.7~mag for OSARGs with $\trimmedrangeG > 0.06$~mag.
OGLE's strength resides in its cadence, with one hundred to several thousand epochs per target depending on the field, allowing it to characterise the smallest amplitudes, while \Gaia is more precise per epoch, has a much more homogeneous selection function with a known scanning law, and covers the whole sky.
The two surveys are thus complementary, as is further demonstrated in Sect.~\ref{Sect:quality_purity_OGLE}.
The details of the non-recovered OGLE sources in \lpvcatDRfour are given in Table~\ref{Tab:ogle_incompleteness_origin} in Appendix~\ref{Appendix:figures_tables}.

\subsubsection{Completeness with respect to ASAS-SN}
\label{Sect:quality_completeness_ASASSN}

The All-Sky Automated Survey for SuperNovae \citep[ASAS-SN,][]{Kochanek_etal_2017} provides an all-sky catalogue of variable stars limited to $V \lesssim 17$ \citep{Jayasinghe_etal_2021}, complementing the deeper but localised OGLE surveys.
Its LPV content comprises 300\,616 stars, of which 11\,251 are Miras, 205\,161 SRVs, 185 long-secondary-period (LSP) variables, and 84\,019 irregular variables (L type).
No new sources have been added to the ASAS-SN catalogue since DR3.

\lpvcatDRfour recovers 90\% of the ASAS-SN-classified LPVs ($2\arcsec$ crossmatch, larger than for OGLE because of the coarser ASAS-SN positions, and as in \lpvcatDRthree).
The recovery rate is slightly larger in the sample with amplitudes $\Delta V > 0.15$~mag (92\%) than at smaller amplitudes.
This is a significant increase compared to DR3, where the recovery rate was 79\% in the large-amplitude sample \citep[][their table~5]{Lebzelter_etal_2023}.
Table ~\ref{Tab:asassn_recovery_rates} in Appendix~\ref{Appendix:figures_tables} gives the detailed recovery rates per ASAS-SN classification type, for both the larger- and smaller-amplitude samples.
The recovery rate is the largest for LSPs and Miras (97\%), then for SRVs (92\%).

The recovery rate mainly depends on magnitude.
It stays above 90\% at $V \gtrsim 11.5$~mag in the large-amplitude sample, and falls towards brighter magnitudes, the decline setting in near the ASAS-SN saturation limit of $V = 10\!-\!\!11$~mag \citep{Kochanek_etal_2017}.
Part of that decline is an artefact of the crossmatch, ASAS-SN astrometry degrading in the saturation regime.
Indeed, widening the crossmatch radius from $2\arcsec$ to $5\arcsec$ extends down to $V \simeq 9$~mag the magnitude range where the recovery rate is about 90\% or higher.
The stars  below $V = 9$ that remain missing in \lpvcatDRfour are almost exclusively ASAS-SN irregulars.
It is to be noted that a) the recovery rate of fainter irregular variables is still very good, reaching 88\% in the large-amplitude sample and still 64\% in the smaller-amplitude one (Table ~\ref{Tab:asassn_recovery_rates}), and b) \lpvcatDRfour still contains 725 sources with $\gmag < 6$~mag.

\begin{figure*}
\centering
\includegraphics[width=\textwidth]{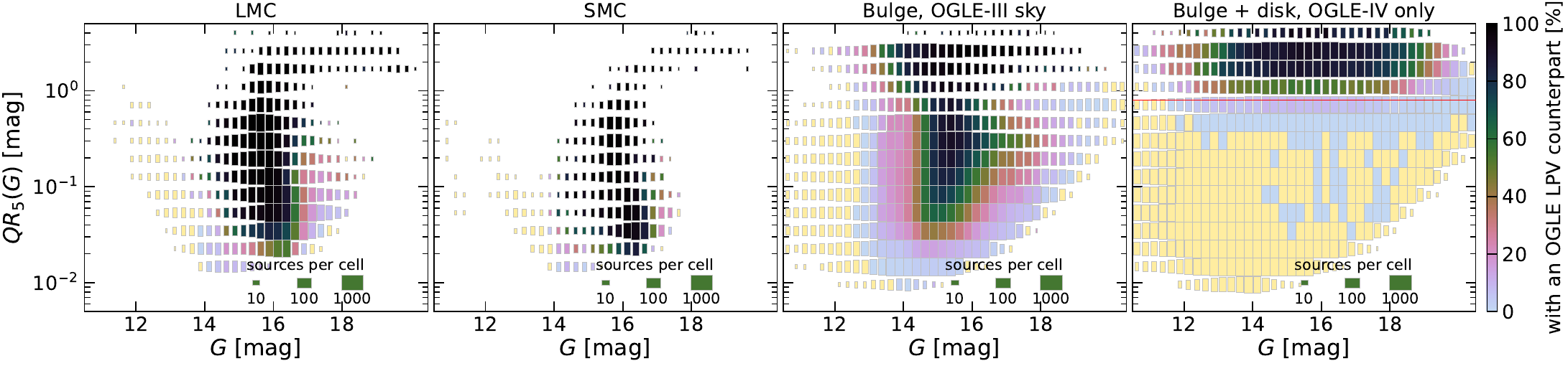}
\caption{
Fraction of \lpvcatDRfour candidates having an OGLE LPV counterpart ($1\arcsec$ crossmatch), in the \gmag versus \trimmedrangeG plane, for the LMC, SMC, Galactic bulge in the OGLE-III footprint, and Galactic bulge+disk in the OGLE-IV-only footprint (left to right).
The colour of each cell gives that fraction according to the colour scale shown in the right of the figure, light yellow representing a cell with no OGLE counterpart.
The size of the squares gives the number of DR4 sources in the cell, as shown in the lower-right corner of each panel (cells containing fewer than five sources are not drawn).
In the fourth panel, the red line marks $\trimmedrangeG = 0.8$~mag, the counterpart in \gmag of the peak-to-peak $I$-band amplitude of 0.8~mag above which OGLE classifies a star as a Mira, calibrated on the OGLE-III bulge sample (97\% complete, 94\% pure).
}
\label{Fig:purity_ogle}
\end{figure*}

\subsubsection{Comparison with a sample of well-studied field LPVs}
\label{Sect:quality_completeness_SIMBAD}

We compiled a sample of 497 well-studied field LPVs from SIMBAD.
We first selected all sources containing ``LP*'' or ``M'' in one of the SIMBAD types, and that have more than 60 references (end of 2025).
In order to minimise false classifications, we removed from this list all objects without spectral type, of spectral classes G or earlier, classified as dwarfs, QSOs or BLLs, without UBVRI photometric information, or without variability information.
We also removed the very bright star $\alpha$ Ori that is problematic for \Gaia.
Finally, four well-studied stars removed by at least one of these criteria were put back manually:
the long-period, large-amplitude S-type Mira S~Cas and the very red C-rich Mira V358~Lup, both lacking UBVRI photometry in SIMBAD;
the M7\,III semi-regular variable R~UMi, whose SIMBAD spectral type is incomplete;
and the post-AGB star V814~Her, an SRd variable, as a test of whether \lpvcatDRfour includes such objects.

This list was then cross-matched with \lpvcatDRfour (1$\arcsec$ crossmatch, after taking the \Gaia positions back to the SIMBAD epoch J2000 with their proper motions), leading to 479 stars being recovered.
The 18 stars that have no counterpart fall into five groups.
Six are symbiotic systems (RS~Oph, RR~Tel, Z~And, AG~Dra, AX~Per, V835~Cen), and they are classified as such in the variability classification table.
Nine are bright cool giants and supergiants with $2.3\!<\!V\!<\!5.2$.
One, the post-AGB test case V814~Her, is correctly absent, having no best class assigned by the variability classification, while RS~Peg, a genuine Mira of ordinary brightness ($V=8.2$, M6e), has been filtered out due to it having only 19 good points in \grp.
The last absent object, RT~Nor, is missed due to the processing-configuration issue mentioned in Sect.~\ref{Sect:catalogue_filter}. 

In conclusion, if we remove the symbiotic stars, which are training sources of the symbiotic class of the DR4 variability classification and which did not reach the LPV probability threshold, and the post-AGB test star V814~Her, only 11 candidates of our initial sample of well-studied SIMBAD LPVs are absent in \lpvcatDRfour.
This represents an effective recovery rate of 98\%.

\subsection{Purity}
\label{Sect:quality_purity}

The purity of the \lpvcatDRfour catalogue is checked against OGLE in Sect.~\ref{Sect:quality_purity_OGLE}, and against ASAS-SN in Sect.~\ref{Sect:quality_purity_HR}.

\subsubsection{Purity with respect to OGLE}
\label{Sect:quality_purity_OGLE}

\begin{figure*}
\centering
\includegraphics[width=\textwidth]{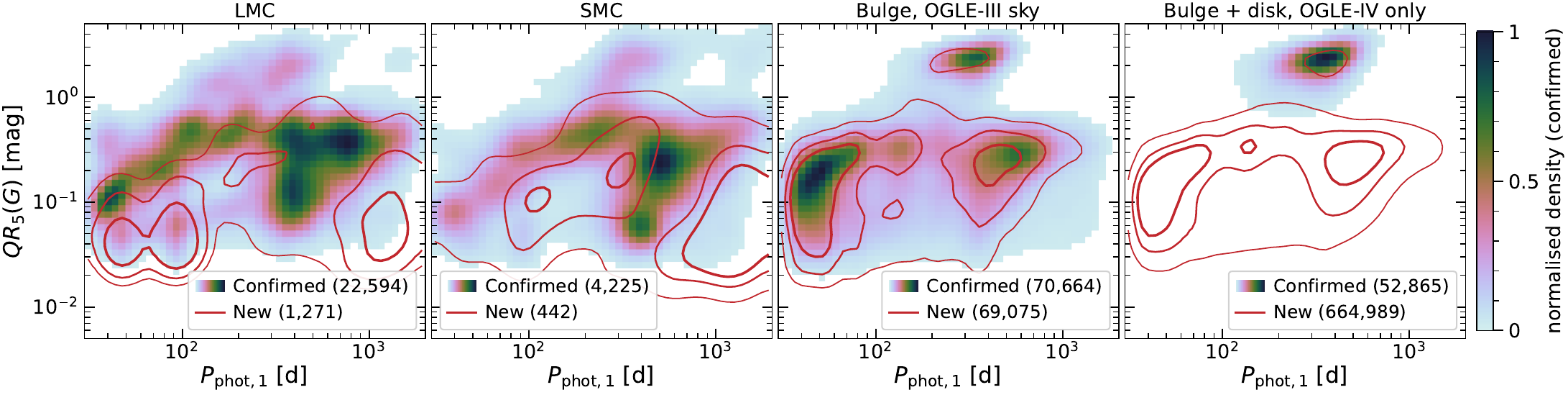}
\caption{
Period-amplitude diagram of \lpvcatDRfour, for the four sky regions of Fig.~\ref{Fig:purity_ogle}.
The colour map shows the density of candidates that have an OGLE LPV counterpart (`confirmed'), on a linear scale normalised to its maximum in each panel (colour bar).
Cells below 2\% of the maximum are left blank.
The red contours enclose 30\%, 60\%, and 90\% (thickest to thinnest lines) of the candidates without an OGLE counterpart (`new').
}
\label{Fig:PA_ogle}
\end{figure*}

We investigate the \lpvcatDRfour candidates that are new with respect to OGLE in the specific sky footprints of OGLE-III and OGLE-IV, defined by OGLE's own fields that contain at least one OGLE LPV \citep{Udalski_etal_2008a,Udalski_etal_2008b,Szymanski_etal_2011,Soszynski_Udalski_etal_2013,Udalski_etal_2002,Udalski_etal_2015,Mroz_etal_2019}, with the OGLE-IV-only footprint being the part of the OGLE-IV footprint outside the sky observed by OGLE-III.
The fraction of \lpvcatDRfour sources that have an OGLE LPV counterpart (an OGLE-III LPV or an OGLE-IV Mira) is shown colour-coded in the magnitude--amplitude diagram in Fig.~\ref{Fig:purity_ogle}.
An OGLE counterpart exists for all DR4-LPV sources in black cells.
Moving towards green, magenta, and grey cells, that fraction decreases, and thereby the fraction of newly-discovered LPVs increases, while yellow bins indicate that all the sources are new.

In the three OGLE-III regions (three leftmost panels of Fig.~\ref{Fig:purity_ogle}), the candidates without an OGLE counterpart (24\% of the 102\,718 sources in the LMC, 17\% of the 16\,361 in the SMC, and 67\% of the 671\,492 in the bulge) lie mainly on the bright and faint sides of the distribution and at small amplitudes.
In the Clouds, their fraction rises towards the crowded centres (from 21 to 38\% in the LMC and from 11 to 44\% in the SMC).
In the bulge, 16\% of them have an $I$ magnitude, estimated from \Gaia photometry, brighter than the OGLE saturation limit of about 12.5~mag \citep{Soszynski_Udalski_etal_2013}.
Part of the new candidates are absent from the OGLE catalogues most probably because of OGLE selection criteria and detection limits, such as the $K_\mathrm{s}<14$~mag limit of the LMC period search \citep{Soszynski_etal_2009} or, in the bulge, completeness dependence on stellar brightness, variability amplitude, interstellar extinction, and number and time span of observations \citep{Soszynski_Udalski_etal_2013}.
In the bulge, the fraction of new candidates rises from 55\% at $|b| < 3\degr$ to 92\% at $b < -5\degr$ (Fig.~\ref{Fig:ogle_new_sky_bulge} in Appendix~\ref{Appendix:figures_tables}).
Only between about 20 and 50\% of this rise may be traced to the smaller number of OGLE-III observations in the outer fields \citep{Szymanski_etal_2011}.
The origin of the remaining new candidates is unclear.

In addition to these OGLE-III surveys, OGLE-IV extended the search of Miras to a larger area for the bulge, and to the Galactic disk (rightmost panel of Fig.~\ref{Fig:purity_ogle}).
On that sky footprint, \lpvcatDRfour detects 40\,167 new candidates with $\trimmedrangeG > 0.8$~mag (against 55\,191 matched to OGLE-IV Miras), a sample likely to contain SRVs as well as Miras, and 2\,633\,862 new LPVs at smaller amplitudes (against 1\,118 matched to OGLE-IV Miras).
The latter \lpvcatDRfour sample of smaller-amplitude LPVs includes SRVs, OSARGs and ellipsoidal variables%
\footnote{
The ellipsoidal variables in \lpvcatDRfour are close binaries with a red giant tidally deformed by its companion, producing small-amplitude, near-sinusoidal variability at half the orbital period.
It makes them photometrically hard to distinguish from small-amplitude pulsating LPVs.
},
for which no OGLE-IV LPV catalogue has been released.

The distributions in the period-amplitude diagram of the new \lpvcatDRfour candidates relative to OGLE are shown as contour lines in Fig.~\ref{Fig:PA_ogle}, per sky region, for the subsamples having photometric models.
These are overlaid on the distribution of the candidates having an OGLE match.
They reveal a remarkable match to the patterns shown by the OGLE-confirmed samples, including in the OGLE-IV-only footprint (rightmost panel) when compared to the bulge distribution (third panel).
This suggests that the new candidates are genuine LPVs, at least for the ones with published periods, although some contamination cannot be excluded.
Most of the new candidates, however, have no published DR4 period (95\%, 84\%, and 85\% respectively in the LMC, the SMC, and the bulge on OGLE-III sky, and 75\% in the outer bulge+disk on the OGLE-IV-only sky), against 68--71\% of the OGLE-confirmed ones in the Clouds and the bulge.
Their LPV nature rests on the classification and the scatter of their light curves alone.
We note that the over-density seen for the new candidates in the Clouds at $P_1 \simeq 1000$~d and $\trimmedrangeG \lesssim0.15$~mag (two left panels) is not present in the background OGLE-confirmed density distribution.
These stars may be LSPs that OGLE misses (see also Sect.~\ref{Sect:quality_periods_OGLE}).

In summary, the comparison with OGLE supports the purity of \lpvcatDRfour as far as it can be tested.
Most new candidates (84\%) are smaller-amplitude (non-Mira) candidates in the outer bulge and the disk, where OGLE-IV released only Miras.
In the Clouds and the bulge (OGLE-III fields), OGLE selection criteria and detection limits may explain part of the new candidates, the origin of the others being unclear.
The period-amplitude distributions of the new candidates having a DR4 period support their genuine LPV nature.
The new candidates without a published period, on the other hand, would benefit from further confirmation, in particular in the crowded centres of the Clouds.
Such confirmation should come from specific science case studies on the full DR4 sample of LPV candidates, a task left to the scientific community at large.

\subsubsection{Purity in the observational HR diagram from ASAS-SN}
\label{Sect:quality_purity_HR}

\begin{figure}
\centering
\includegraphics[width=\columnwidth]{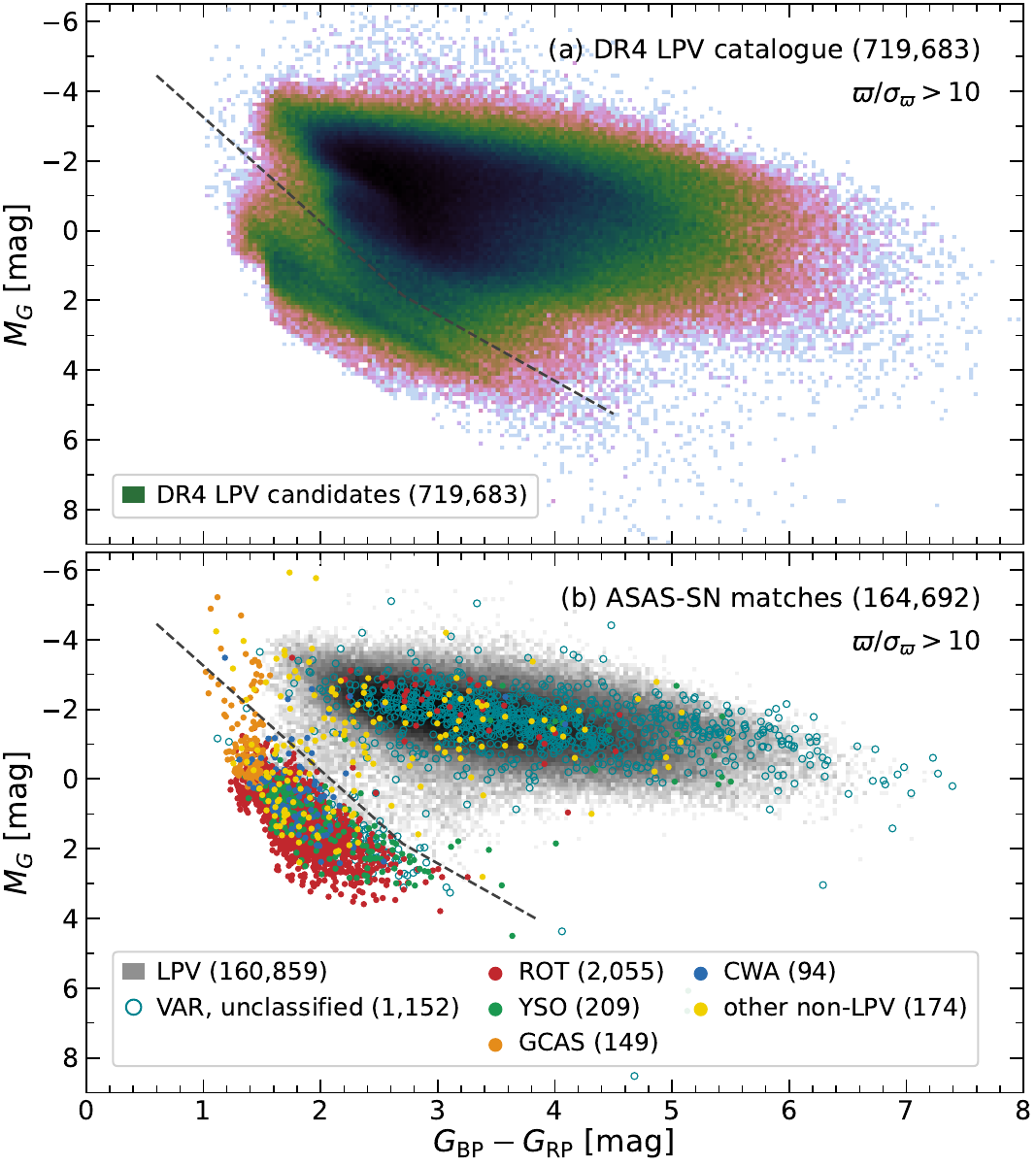}
\caption{
Observational HR diagram of the \Gaia DR4 LPV candidates with a parallax better than 10\%.
\textit{Panel a}: \lpvcatDRfour as a density map.
\textit{Panel b}: \lpvcatDRfour candidates cross-matched with ASAS-SN ($2\arcsec$), colour-coded by the ASAS-SN classification as indicated in the legend.
The grey map shows the density of the LPV-classified ones.
The dashed line is $M_G = 3\,(G_\mathrm{BP}-G_\mathrm{RP}) - 6.25$ for $G_\mathrm{BP}-G_\mathrm{RP}<2.7$~mag, placed visually at the upper envelope of the bulk distribution of the ASAS-SN-classified non-LPVs, and $M_G = 1.89\,(G_\mathrm{BP}-G_\mathrm{RP}) - 3.25$ at redder colours, following the extinction vector \citep{Wang_Chen_2019}.
}
\label{Fig:purity_HR}
\end{figure}

The observational Hertzsprung-Russell (HR) diagram of the \lpvcatDRfour sources with parallaxes%
\footnote{
Throughout the paper, absolute magnitudes are derived by inverting the parallaxes, without zero-point correction.
This is acceptable for the samples used in this paper, whose relative parallax uncertainties are at most 20\%, corresponding to absolute-magnitude uncertainties of at most 0.43~mag.
The zero-point correction would shift the magnitudes coherently by less than a few tenths at the smallest parallaxes used here, without consequence for the analyses.
}
better than 10\% is shown in the upper panel of Fig.~\ref{Fig:purity_HR}.
The stars therein that match ASAS-SN (164\,692 sources) are shown in the bottom panel, with their ASAS-SN classification.
160\,859 of them are classified as LPVs, 2\,681 as non-LPVs, and 1\,152 sources remain unclassified.
The purity of that sample is thus 98\%.

This purity estimate in the 10\% parallax crossmatch sample cannot be directly transposed to the whole \lpvcatDRfour 10\% parallax sample, because ASAS-SN preferentially reaches the brighter population while contaminants are primarily found on the faint side.
We therefore calculate the fraction of contaminants in the \lpvcatDRfour--ASAS-SN crossmatch sample separately for the bright and faint sources, before transposing them to the whole \lpvcatDRfour catalogue.
The bright and faint subsamples are separated by the broken line in Fig.~\ref{Fig:purity_HR}, steeper than the extinction vector at $\gbp-\grp<2.7$~mag to include the bluer contaminants.
It keeps 99.2\% of the ASAS-SN-classified LPV candidates on the luminous side, while 92\% of the ASAS-SN classified contaminants lie below the line.
Below the line, 1\,269 sources are LPVs, predominantly semi-regular and irregular variables on the red giant branch, 2\,472 are non-LPVs, and 246 are unclassified, leading to a contamination fraction of 66\% if we exclude unclassified sources (62/68\% if all of them were LPVs/contaminants).
Above the line, 159\,590 sources are classified as LPVs, 209 are non-LPVs, and 906 are unclassified, leading to a contamination fraction of 0.13\% (0.69\% if all unclassified sources were contaminants).

These numbers of contaminants can now be transposed to the full 10\% parallax \lpvcatDRfour sample, assuming that the same fractions of contaminants above and below the line in Fig.~\ref{Fig:purity_HR} apply to both samples.
Considering the worst case where all ASAS-SN unclassified sources are contaminants, the number of contaminants in the sample of 51\,380 \lpvcatDRfour candidates below the line would be 35\,027, while 4\,637 contaminants are expected among the 668\,303 candidates above the line.
As a result, the purity in the parallax better than 10\% sample would be 94.5\%.
Transferring the contamination fractions in bins of apparent \gmag and \trimmedrangeG on each side of the line, to account for the brighter, larger-amplitude ASAS-SN crossmatch sample, confirms a purity between 94 and 96\%.
The contaminants identified by ASAS-SN are dominated by rotational variables (77\%) and young stellar objects (8\%).
Their location in the diagram, some 2.7~mag fainter and 1.6~mag bluer than the ASAS-SN LPVs, would support the ASAS-SN identification.

The above estimate is only relative to the 23\% of the DR4 sample with good parallaxes that cross-match with ASAS-SN, which is biased towards the bright end.
It nevertheless suggests a purity of about 95\% at parallaxes better than 10\%.

\subsection{Carbon star identification}
\label{Sect:quality_Cstars}

The 28\,436 carbon stars identified in \lpvcatDRfour represent 1.4\% of the 2\,033\,981 sources to which a chemical type could be assigned (46\% of the catalogue).
Most of the other sources do have valid epoch RP spectra, but too few of them show the two maxima on which the identification relies, mainly for bluer stars and, at a given colour, for fainter ones (see Appendix~\ref{Appendix:Spectra}).
The fraction of carbon stars among the sources with a chemical type ranges from 0.2\% in the Galactic bulge and 1.4\% in the disk to 24\% in the LMC and 58\% in the SMC, reflecting the classical increase of the carbon-star fraction towards lower metallicity.
The Magellanic Clouds supply by themselves 43\% of the carbon stars in \lpvcatDRfour.

Interstellar extinction may affect the classification, as already cautioned for \Gaia DR3 by \citet{Lebzelter_etal_2023}.
Besides dimming faint stars to signal-to-noise ratios too low for a classification, it could alter the shape of the RP spectra at all magnitudes.
We test this on the sample of 38\,282 LPVs of similar magnitudes ($10.5<\grp<11.5$) with good parallaxes ($\varpi/\sigma_\varpi>10$) out of the Galactic plane ($|b|>5\degr$), and with extinction-corrected $(\gbp-\grp)_0\geq2.5$~mag ($A_{550}$ is integrated up to the distance $1/\varpi$ in the 3D map of \citealt{Vergely_etal_2022}, and we take $E(\gbp-\grp)=0.413\,A_{550}$ from \citealt{Wang_Chen_2019}).
We exclude intrinsically bluer stars, which are frequently unclassified at all extinctions owing to their weaker molecular bands (Fig.~\ref{Fig:chemtype_fraction_rp_bprp} in Appendix~\ref{Appendix:Spectra}).
The unclassified fraction of this sample rises from $\sim$3\% at $A_{550}<2$~mag to $\sim$8\% at $A_{550}=2$--5~mag, that is, by a factor of about three (Fig.~\ref{Fig:chemtype_vs_extinction} in Appendix~\ref{Appendix:figures_tables}).
This rise is likely due to extinction, as errors in $A_{550}$ scattering bluer sources above the colour limit would have to reach 0.8--1.0~mag to explain it alone, four to six times the difference between the maps of \citet{Vergely_etal_2022} and \citet{Lallement_etal_2022}.
Extinction does not, on the other hand, appear to move sources between the two chemical types.
Both peak pseudo-wavelengths increase with $A_{550}$, but shifting the low-extinction sources of the same magnitude range by the drift expected for 2.5~mag of extinction moves none of them across the boundary of the C-rich box in either way.
The effect of interstellar extinction thus seems restricted to an increase of the fraction of unclassified sources.

We check our carbon star classification with the spectroscopically determined chemical compositions of two samples of field stars.
The first is the sample of 497 SIMBAD well-studied LPVs used in Sect.~\ref{Sect:quality_completeness_SIMBAD}.
The \lpvcatDRfour catalogue provides a chemical type to 77\% of the sample, listed according to the SIMBAD spectral types in Table~\ref{tab:SIMBADspec} of Appendix~\ref{Appendix:figures_tables}.
The table shows that none of the SIMBAD K, M* and O-rich stars are classified as C-rich in \lpvcatDRfour, and none of the C, SC and N stars are classified as O-rich.
Instead, 25\% of the SIMBAD O-rich stars (83/328) and 16\% of the C-rich ones (19/119) are unclassified in \lpvcatDRfour.
The case of S stars, which are enriched in s-process elements, is on the other hand more delicate, as their C/O ratio lies between those of O-rich and C-rich stars.
Indeed, their classification is distributed between O-rich (19 out of 32 S-type stars), undefined (10), and C-rich (3).
Overall, the comparison with the SIMBAD spectral types confirms the reliability of our classification.

The second comparison sample is the list of Galactic carbon-rich giants of \citet{Bergeat_etal_2002}, restricted to the 384 stars of their carbon-star groups%
\footnote{
\citet{Bergeat_etal_2002} sort their sample into photometric groups based on the spectral energy distributions: HC0--HC5 (`hot carbon'), CV1--CV7 (`carbon variable') and SCV (stars of spectral type SC).
The majority of the HC members are, however, not variable.
}.
This leaves out the Ba\,II giants (but one) and the other stars of their oxygen photometric groups, which contain most, but not all, R~CrB variables.
Of the 384 stars, 290 have a counterpart in \lpvcatDRfour within $5''$, the \Gaia positions being brought back to epoch J2000 with their proper motions, and 264 of them (91\%) are classified as carbon stars.
Twenty-four have no chemical type, either due to no valid epoch RP spectrum (20 of them) or too few spectra with two valid maxima (4 of them).
Only two objects are classified as O-rich in \lpvcatDRfour, RU\,Cam and V4152\,Sgr, both hydrogen-deficient carbon (HdC) stars according to \citet{Bergeat_etal_2002}, the latter being an R~CrB variable according to SIMBAD.

A check on the HdC census of \citet{Crawford_etal_2023}, which assigns each star a spectral temperature class, shows that the misclassified HdC stars are mostly those of intermediate temperature.
All 10 stars of classes HdC2--HdC3 having a chemical type in \lpvcatDRfour are misclassified as O-rich, while the warmest ones (HdC0--HdC1) are all left unclassified and the coolest ones (HdC5--HdC7) are mostly correctly classified as C-rich (only 2 out of 15 are misclassified as O-rich).
The method thus fails mainly for HdC stars of intermediate temperature, and, by construction, for S stars whose C/O ratio is close to unity, while in other difficult cases (other blue stars, faint or reddened stars) it predominantly leaves the source unclassified.

To test the chemical classification efficiency on faint and very red LPVs, we turn to APOGEE data \citep[DR17;][]{Abdurrouf_etal_2022}, based on $H$-band spectra.
Of the 1\,484 stars found O-rich by APOGEE with $G \geq 17$~mag and $G_\mathrm{BP}-G_\mathrm{RP} \geq 4$~mag (median 2MASS $H = 10.1$~mag, all but 11 of them at $|b| < 5\degr$), 686 are classified as O-rich in \lpvcatDRfour, none as C-rich, and 798 (54\%) are unclassified.
APOGEE, however, identifies only five carbon stars in these magnitude and colour ranges.
We therefore add the 65 infrared carbon stars of \citet{Chen_Yang_2012} in these ranges, identified by the SiC emission feature in their IRAS low-resolution spectra.
Of the resulting 70 carbon stars, 10 are classified as C-rich in \lpvcatDRfour, none as O-rich, and 60 (86\%) are unclassified.
At faint magnitudes, the classification thus remains reliable when it is given, but it is given less often.

The risk of classifying a carbon star falsely as O-rich thus seems low, apart from HdC stars of intermediate temperature.
None of the 100 SIMBAD carbon stars (C, SC, and N) having a chemical type in \lpvcatDRfour is classified as O-rich, and only 2 (0.8\%) of the 266 carbon stars of \citet{Bergeat_etal_2002} having a chemical type are, both HdC stars, placing this risk below 3\% (95\% confidence) in either sample.

\subsection{Periods determination}
\label{Sect:quality_periods}

The reliability of the periods is investigated at two levels.
We first compare in Sect.~\ref{Sect:quality_periods_OGLE} our photometric periods with the ones published by OGLE.
We then check the internal consistency of our RV periods with the photometric ones in Sect.~\ref{Sect:quality_periods_photom_RV}.

\subsubsection{Comparison with OGLE}
\label{Sect:quality_periods_OGLE}

\begin{figure}
\centering
\includegraphics[width=\columnwidth]{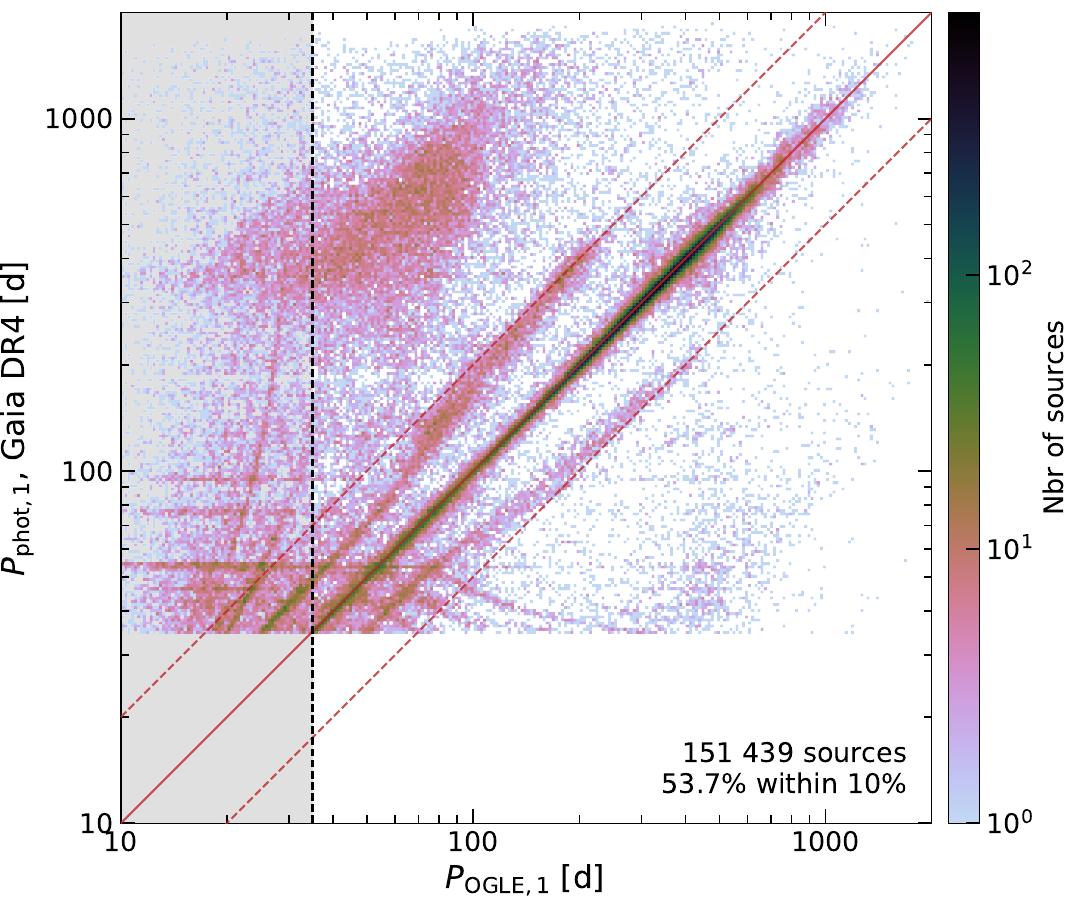}
\caption{
First \Gaia photometric period against first OGLE period for the 151\,439 crossmatches ($1\arcsec$) for all OGLE-III SRVs and OSARGs (Galactic bulge, LMC and SMC) and all OGLE-III~$+$~IV Miras (OGLE-IV covering the Galactic disk).
The red lines show the 1:1 (solid), 2:1 and 1:2 (dashed) relations.
The vertical dashed line marks the 35~d lower limit applied to the published \Gaia periods, with the grey band to its left locating OGLE periods that cannot be recovered by \Gaia, by construction.
}
\label{Fig:period_dr4_vs_ogle_all}
\end{figure}

We assess the degree of period recovery with respect to OGLE by comparing the first \Gaia period with the first OGLE one in the matched sources (see Sect.~\ref{Sect:quality_completeness_OGLE}).
This is shown in Fig.~\ref{Fig:period_dr4_vs_ogle_all} for all OGLE sky regions and LPV types together (the same figure, but split by region and type is provided in Fig.~\ref{Fig:periods_gaia_ogle_by_type_region} of Appendix~\ref{Appendix:figures_tables}).
The same comparison was performed for \lpvcatDRthree in Sect.~4.4.1 of \citet{Lebzelter_etal_2023}, whose Fig.~25 can be read against Fig.~\ref{Fig:period_dr4_vs_ogle_all}.

The bulk of the sources lie tightly along the 1:1 relation, the two periods agreeing to within 10\% for 54\% of them.
A further 15\% have an OGLE period below the 35~d limit applied to the published \Gaia periods (Fig.~\ref{Fig:period_dr4_vs_ogle_all}) and thus cannot agree by construction.
Removing these sources from the comparison sample would lead to a recovery rate of 63\% instead of 54\%. 
The agreement is best for the Miras (95.1\%; from 89\% in the SMC to 94\% in the LMC and the bulge, and 97\% in the disk, see Fig.~\ref{Fig:periods_gaia_ogle_by_type_region}).
In the bulge, 1.6\% of the Miras have a \Gaia period twice the OGLE one and 0.4\% half of it (both within 10\%).
The former have short OGLE light curves, and the \Gaia light curves we inspected suggest that the OGLE period is half the true one.
For most of the latter, the OGLE light curves favour the OGLE period, the \Gaia period then being the first harmonic of the true one.
The agreement is much lower for the SRVs and the OSARGs, 31\% and 21\% (54\% and 36\% when a match with the second or third period of either survey is allowed), which contribute almost all the residual structures away from the 1:1 relation.

Three such structures stand out in Fig.~\ref{Fig:period_dr4_vs_ogle_all}.
The first consists of stripes running between the 1:1 and the 2:1 (or 1:2) relations, the ratio rising from about 1.4 near 50~d to close to 2 at 200~d (using the shorter of the \Gaia and OGLE periods).
Such a variation can be interpreted as emerging from ratios of modes of adjacent radial order, between the fundamental and first-overtone modes for SRVs, and from the first up to the third overtone for OSARGs \citep{Wood_2015, Trabucchi_etal_2017}.

The second structure, appearing below approximately 150~d, takes the form of arch-like features.
They are the signature of \Gaia aliases \citep[see Sect.~4.4.1 of][in particular their Fig.~27]{Lebzelter_etal_2023}.

\begin{figure}
\centering
\includegraphics[width=\columnwidth]{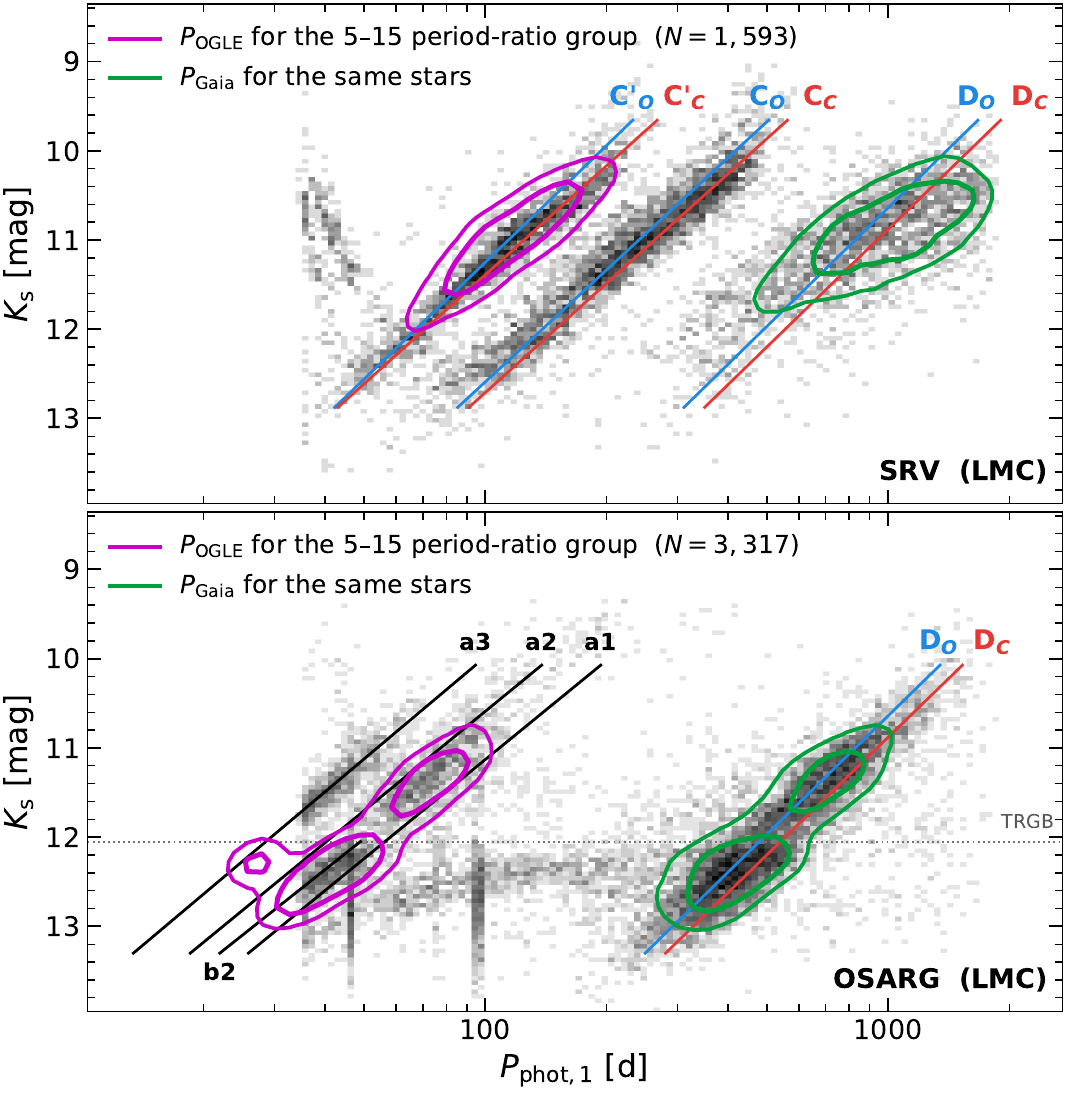}
\caption{
Period--luminosity diagram of \Gaia DR4 LPVs matched with OGLE-III LMC sources classified as SRVs (top panel) and OSARGs (bottom panel), with $K_{\rm s}$-band photometry from 2MASS (uncorrected for reddening).
Best-fit lines to the sequences are taken from  \citet{Soszynski_etal_2007}, in blue for O-rich, red for C-rich and black for chemistry-independent relations.
The horizontal dotted line in the bottom panel marks the tip of the RGB at $K_\mathrm{s}=12.05$.
Contour lines enclose 39\% and 68\% of the sources whose primary \Gaia period is 5 to 15 times the primary OGLE one (visible in the upper part of Fig.~\ref{Fig:period_dr4_vs_ogle_all}).
Magenta and green contours show the OGLE and \Gaia DR4 periods, respectively.
\Gaia periods that fall within 2\% of known spurious scan-angle signals have been excluded from the \Gaia contours (120 OSARG sources).
}
\label{Fig:periods_gaia_ogle_PL}
\end{figure}

The third structure consists of a concentration at long \Gaia periods ($P_\textrm{phot,1} \gtrsim 350$~d) and comparatively short ($P_\textrm{OGLE,1}\lesssim 100$~d) OGLE periods, seen in the upper left part of Fig.~\ref{Fig:period_dr4_vs_ogle_all}.
This concentration is present for both SRVs and OSARGs (see Fig.~\ref{Fig:periods_gaia_ogle_by_type_region}).
As demonstrated in Fig.~\ref{Fig:periods_gaia_ogle_PL} for LMC candidates, the primary OGLE periods of these stars lie on the first-overtone mode sequences of the PL diagram \citep[sequences a1, a2 and b2 as labelled by][and identified with first overtone pulsation by \citealt{Trabucchi_etal_2017}]{Soszynski_etal_2004}, whereas the corresponding primary periods in \Gaia are clearly located along sequence-D of LSPs.
The short periods associated with an overtone mode pulsation in OSARGs are more easily detectable in the higher-cadence OGLE time series than in the \Gaia ones.
At the same time, the LSP picked up in \lpvcatDRfour is not necessarily among the three periods listed by OGLE, out of the 15 extracted per star \citep{Soszynski_etal_2009}.
This is not surprising as these multi-periodic sources can realistically vary in more than three periods.
The LSP appears as the second or third OGLE period in a quarter to a third of the cases in the Magellanic Clouds, and in less than 10\% in the bulge.
We checked that the LSP is nevertheless present in the OGLE-III light curves in most of these stars.
The reverse comparison gives the same picture.
Limiting to sources with OGLE periods larger than the \Gaia floor limit of 35~d, the short OGLE periods are seldom found in the \Gaia model, chiefly because only a single significant period is detected for most of these stars in the \Gaia light curves.
Indeed, only about a quarter of the OSARGs and half of the SRVs with a published period have a second \Gaia period.
Where a second period is available, the OGLE period is recovered in roughly two fifths of the cases.
The \Gaia and OGLE catalogues are therefore essentially complementary.

One final aspect deserves consideration.
The lower panel of Fig.~\ref{Fig:periods_gaia_ogle_PL} shows a stripe that extends from the a--b sequences to sequence D while remaining below the tip of the RGB.
The stars in this stripe are OSARGs whose true pulsation periods, shorter than 35~d, appear as aliases resulting from their combination with the \Gaia precession period.
This is more clearly seen in the diagram of OGLE versus \Gaia periods for the LMC OSARGs (central panel of the bottom row in Fig.~\ref{Fig:periods_gaia_ogle_by_type_region}), where a set of sources lies along a very narrow arch at $P_{\rm OGLE}\lesssim35$~d, spanning almost the entire range of \Gaia periods.
This indicates that, even though these short periods are not detected by the pipeline because of the lower period limit, their signal is present in the \Gaia time series.

\subsubsection{Photometric versus RV periods}
\label{Sect:quality_periods_photom_RV}

\begin{figure}
\centering
\includegraphics[width=\columnwidth]{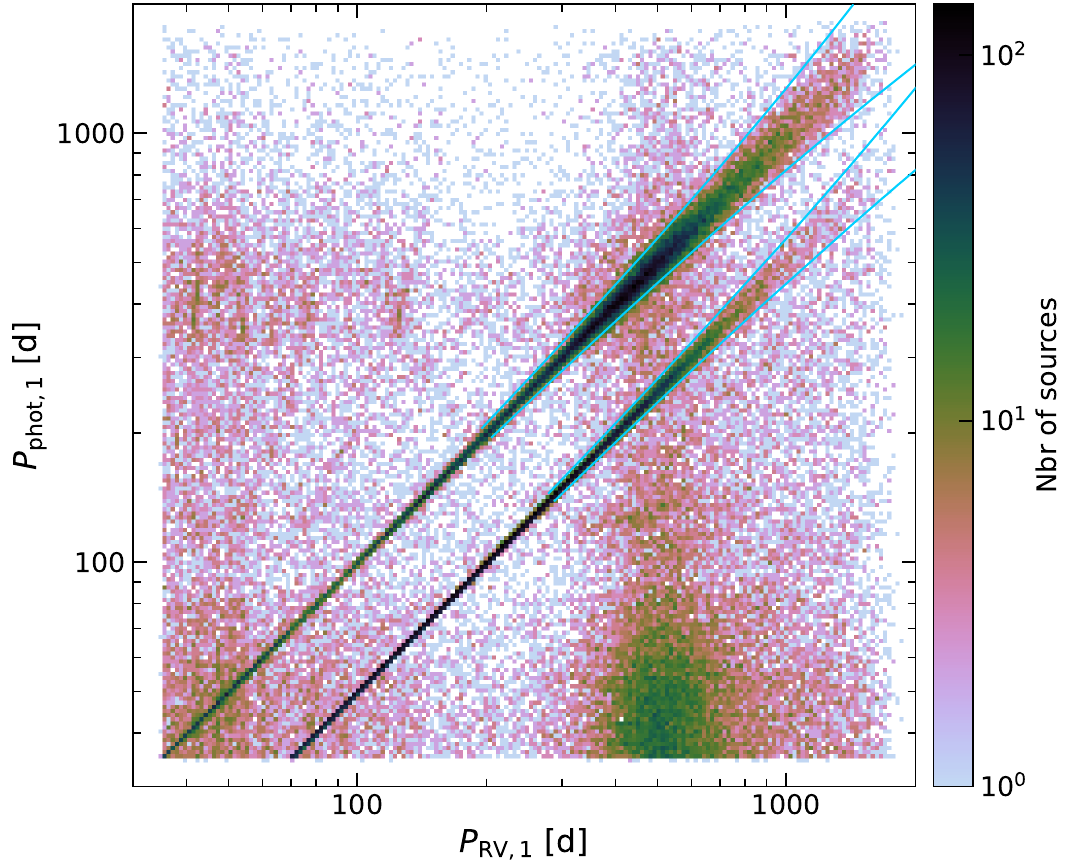}
\caption{
First photometric period against first RV period.
Cyan solid curves bound the regions around the 1:1 and 2:1 relations within which the phase difference accumulated at the last cycle stays below half a cycle (Eq.~\ref{Eq:period_match} in Appendix~\ref{Appendix:Periods}).
The colour scale gives the number of sources per bin.
}
\label{Fig:periods_rv_phot_distribution}
\end{figure}

The RV periods are compared to the photometric ones in Fig.~\ref{Fig:periods_rv_phot_distribution} (see Fig.~\ref{Fig:periods_rv_phot_distribution_Pphot2} in Appendix~\ref{Appendix:figures_tables} for a comparison to the second photometric period).
A substantial number of sources lie tightly along the 1:1 and 2:1 relations (26\% and 17\%, respectively), indicating strong agreement between the two periods, with the 2:1 ratio usually being the signature of binarity \citep[][see also Sect.~\ref{Sect:cases_subclassif}]{Trabucchi_FPR_2023}.
The fraction on the 1:1 relation depends strongly on the photometric amplitude, rising from 16\% for the 62\% of sources with a \gmag semi-amplitude below 0.05~mag to 74\% between 0.2 and 1~mag.
Conversely, 84\% of the sources on the 2:1 relation have \gmag semi-amplitudes below 0.05~mag, with a median RV semi-amplitude of 12~km/s, consistent with ellipsoidal variability.

Figure~\ref{Fig:periods_rv_phot_distribution} further reveals a concentration of sources having short photometric periods ($\lesssim70$~d) but comparatively long RV periods (400--700~d).
No such feature is evident in the opposite case (i.e., longer photometric periods and shorter RV periods), the small over-density in the upper-left part of the diagram being most likely due to spurious signals \citep[cf. Sect.~4.4.1 of][]{Lebzelter_etal_2023}.
These data suggest that relatively short periods detected in the photometric time series are comparatively difficult to identify in the RV time series, perhaps due to their small amplitude or to the different epoch coverage (photometric time series typically have three times more epochs than the RV ones).
As a result, the pipeline tends to pick up longer RV periods instead.

The presence of a long RV period and a short photometric period would suggest that the star is an LSP variable.
Ratios of $P_\mathrm{RV,1}/P_\mathrm{phot,1} \simeq 10$ are indeed typical in these stars, the longer RV period being an LSP and the shorter photometric one arising from pulsation \citep{Nicholls_etal_2009}.
We note that the longer RV period is detected in photometry as well (second or third period) in about 10\% of cases.

Finally, a word of caution.
Among the O-rich stars with an RV model, the fraction whose first RV period is much shorter than the photometric one (less than 0.6 times) increases towards redder colours, from 16\% at $\gbp-\grp = 2$--3~mag to 22\% and 40\% above $\gbp-\grp = 5$~mag for stars brighter and fainter than $\grp \approx 10$~mag, respectively (RV periods longer than three times the photometric one, mostly LSP-like ratios, are excluded).
Among the large-amplitude stars ($\trimmedrangeG > 2$~mag) fainter than $\grp \approx 10$~mag, whose RV and photometric periods should agree, it rises from about a third at $\gbp-\grp = 3$--4~mag to 59\% above 5~mag.
This may be due to the strong molecular bands of the coolest stars, which complicate the determination of their RVs \citep{DR4-DPACP-240}.
Further analysis of the RV time series of these stars is therefore advised when their RV period does not match the photometric one at a 1:1 or 2:1 ratio.

\subsection{Light curve models and mean magnitudes}
\label{Sect:quality_models}

\begin{figure}
\centering
\includegraphics[width=\columnwidth]{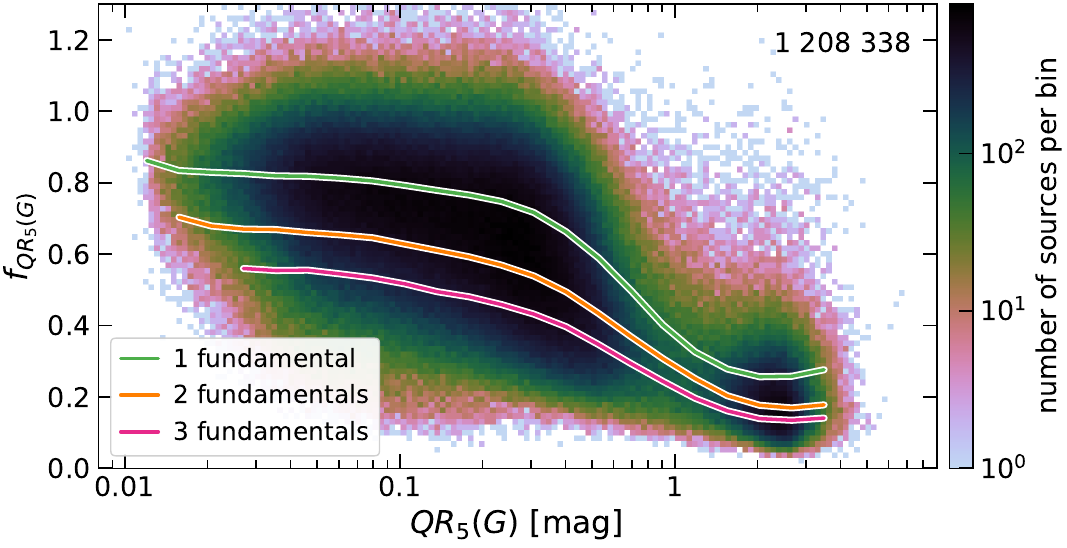}
\caption{
Fraction $f_{\trimmedrangeG}$ of unexplained \trimmedrangeG versus \trimmedrangeG of all sources having published photometric models.
Values above unity are possible because the \trimmedrangeG of the residuals, unlike their variance, is not bounded by the Fourier model fit.
The three curves give the median $f_{\trimmedrangeG}$ in bins of \trimmedrangeG for the models with one, two and three fundamentals.
The Y-axis range has been truncated for better visibility.
}
\label{Fig:fit_quality}
\end{figure}

To quantify how well the models reproduce the light curves, we use the fraction $f_{\trimmedrange}$ of the amplitude left unexplained by the model, i.e. the ratio of the \trimmedrange of the residual time series (provided in \lpvcatDRfour, see Sect.~\ref{Sect:catalogue_period}) to that of the time series (in \tableName{vari\_summary}).
A value of 0 means a perfect fit and 1 a model that explains none of the amplitude.
Both \trimmedrange values include the photometric noise, but its contribution is small, changing $f_{\trimmedrange}$ by less than 5\% for 98\% of the sources, so that $f_{\trimmedrange}$ essentially measures the intrinsic variability not captured by the model.
The distribution of $f_{\trimmedrange}$ for \gmag is shown in Fig.~\ref{Fig:fit_quality} as a function of \trimmedrangeG amplitude.
The models are seen to reproduce the large-amplitude pulsators better than the small-amplitude ones, as expected from the nature of their variability.
Models incorporating a higher number of fundamental periods (solid curves in the figure) naturally lead to  lower levels of unexplained \trimmedrangeG.

The complex nature of LPV light curves combined with the properties of the \Gaia scanning law challenges the estimation of their mean magnitudes.
Two such quantities are available in DR4: the mean magnitudes of the clean time series published in \tableName{vari\_summary} (\fieldName{mean\_mag\_g\_fov} for \gmag) and the Fourier constant term of the light curve models (\fieldName{model\_g\_mean\_mag} for \gmag), when published in \lpvcatDRfour.
The difference is typically 0.05 to 0.1~mag across the Mira range of amplitudes, exceeding half a magnitude for about 1\% of them, and falls to below 0.01~mag for \trimmedrangeG amplitudes smaller than 0.1~mag.
Only a weak dependency is observed with magnitude, the median difference increasing by 20 to 50\% between \gmag = 10 and 19~mag at fixed amplitude.
In addition to these two mean magnitude estimates, a third one is available, the weighted-flux mean published by CU5 (\fieldName{phot\_g\_mean\_mag} in \tableName{all\_source\_photometry}).
Its relation with the CU7 mean magnitude (\fieldName{mean\_mag\_g\_fov}) is presented in Appendix~\ref{Appendix:interCU_cu7_cu5}.
For large-amplitude LPVs, it is predominantly fainter than the CU7 values, and the latter would be preferred over the CU5 ones.
For a statistical study of LPVs, we recommend using the CU7 means taken from the \tableName{vari\_summary} table.
These are available for all variable sources, in contrast to the Fourier constants that are available only for the 27\% that have published photometric models (80\% with \trimmedrangeG>0.8~mag).
For studies of specific LPVs, however, it is advisable to inspect the light curves before deciding which of the three estimates is preferable.

\section{Illustrative study cases}
\label{Sect:cases}

We illustrate the use of the catalogue with three study cases:
the PL relations in the period--Wesenheit diagrams (Sect.~\ref{Sect:cases_PL}),
the sub-classification into ellipsoidal, pulsating and LSP variables with an investigation of LSPs from their combined light and RV curves (Sect.~\ref{Sect:cases_subclassif}),
and the study of the chemical types using the \Gaia-2MASS diagram (Sect.~\ref{Sect:cases_cstars}).

\subsection{Period--luminosity relations}
\label{Sect:cases_PL}

\begin{figure}
\centering
\includegraphics[width=\columnwidth]{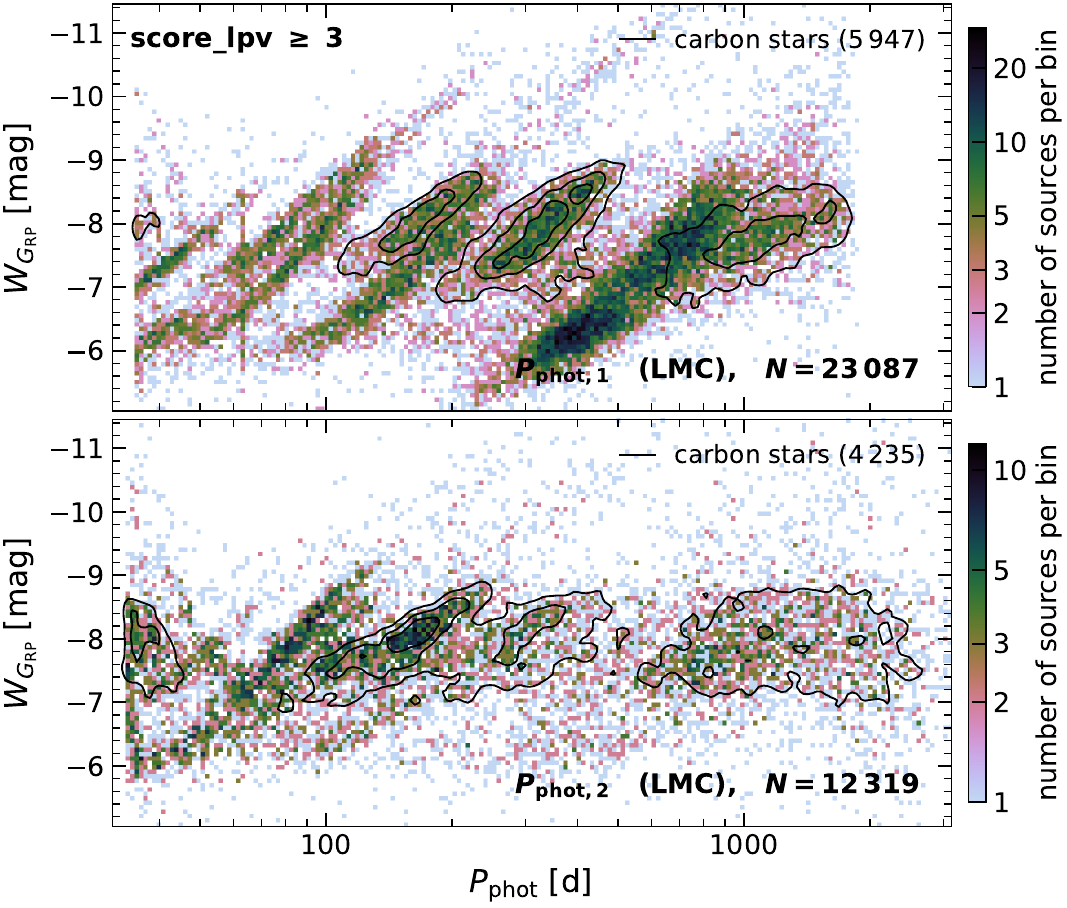}
\caption{
Period--Wesenheit diagram of the \lpvcatDRfour sources in the LMC, limited to \fieldName{score\_lpv}$\geq3$.
The ordinate is the absolute Wesenheit index $W_{G_\mathrm{RP}}$ (see text).
First and second periods are displayed in the top and bottom panels, respectively.
The contours delineate the distribution of the carbon stars in each panel, drawn at 12, 35, and 65\% of its peak density.
Scan-angle-induced spurious periods are not filtered.
}
\label{Fig:periods_PL_LMC}
\end{figure}

\begin{figure}
\centering
\includegraphics[width=\columnwidth]{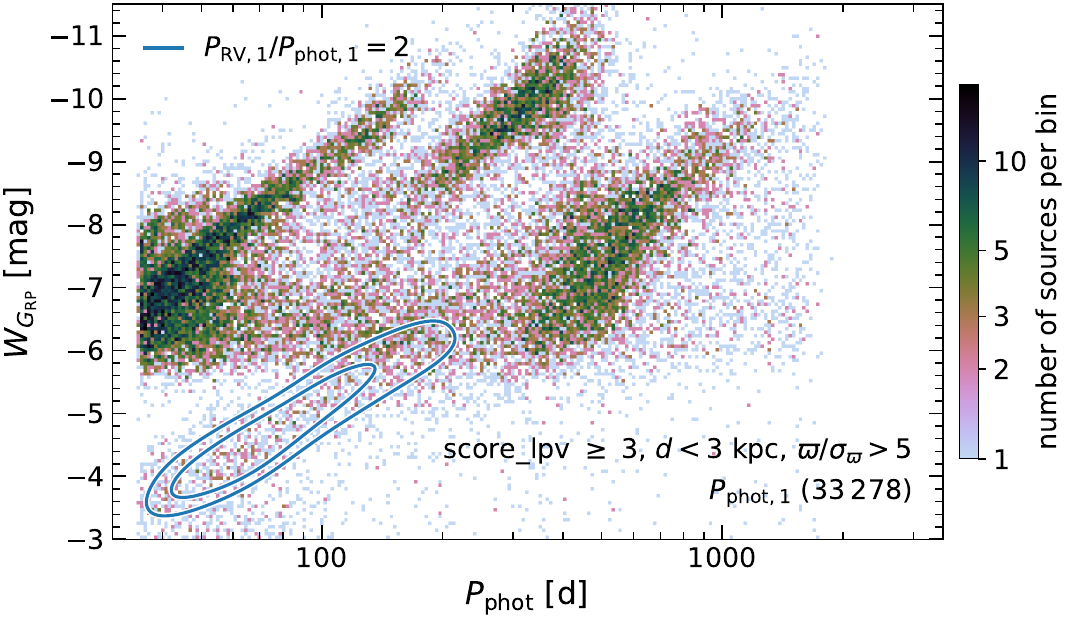}
\caption{
Same as the upper panel of Fig.~\ref{Fig:periods_PL_LMC}, but for the Galactic sources within a nominal 3\,kpc ($\varpi/\sigma_\varpi>5$, $\varpi>1/3$\,mas), with the absolute $M_{G_\mathrm{RP}}$ derived from the parallax and without the carbon-star contours.
The blue contours enclose 25\% and 50\% of the sources with $P_{\mathrm{RV},1}/P_\mathrm{phot,1}=2$ to within 10\%.
}
\label{Fig:PL_galactic}
\end{figure}

\begin{figure}
\centering
\includegraphics[width=\columnwidth]{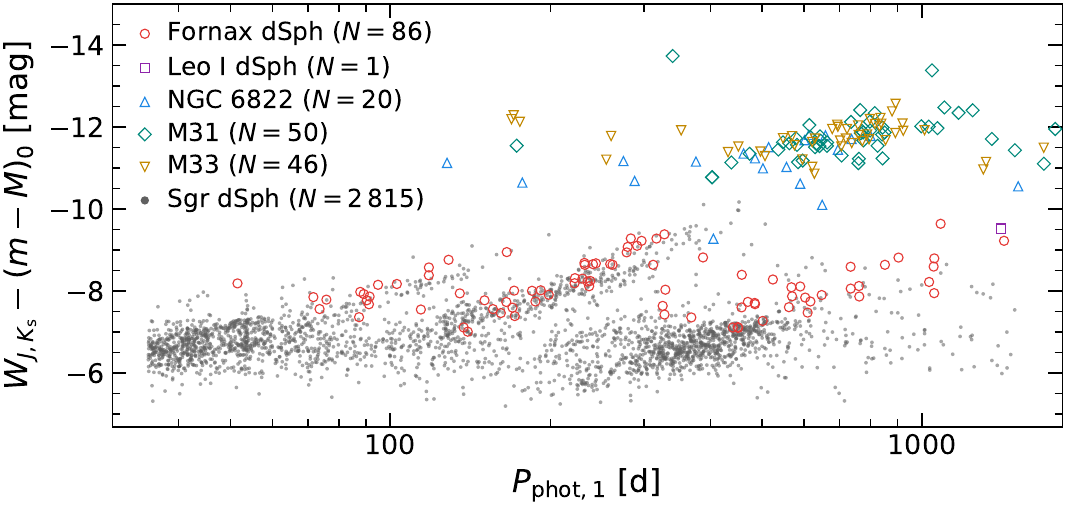}
\caption{
Period--Wesenheit diagram of the DR4 LPVs that are candidate members of Local Group galaxies other than the MCs, selected with the criteria and distance moduli of \citet{Lebzelter_etal_2023}.
The ordinate is the absolute 2MASS Wesenheit index $W_{J,K_\mathrm{s}} = K_\mathrm{s} - 0.686\,(J-K_\mathrm{s})$, and the abscissa the first published photometric period.
Sgr dSph is shown as grey points and the other galaxies as coloured symbols.
}
\label{Fig:PL_extragalactic}
\end{figure}

Period--luminosity relations are a workhorse for any class of radial pulsator, and for LPVs in particular \citep[e.g.][]{Soszynski_etal_2013, Lebzelter_etal_2019,Trabucchi_etal_2021,Trabucchi_Pastorelli_2025}.
In this section, we use period--Wesenheit diagrams, based on either \Gaia or 2MASS data, where the sequences appear narrower \citep[e.g.][]{Lebzelter_etal_2019}.
It must be kept in mind, however, that the Wesenheit indices are not luminosities, as their colour term makes them depend on temperature and chemistry, and that they are only approximately free of extinction, as their colour coefficient assumes a single extinction law.

Figure~\ref{Fig:periods_PL_LMC} shows the period--Wesenheit diagram of the \Gaia sources in the LMC, using the absolute \Gaia Wesenheit index $W_{G_\mathrm{RP}} = M_{G_\mathrm{RP}} - 1.3\,(G_\mathrm{BP}-G_\mathrm{RP})$ \citep[with the LMC distance modulus of 18.477~mag from][]{Pietrzynski_etal_2019}, and restricting to \fieldName{score\_lpv} $\geq$ 3.
The sequences due to fundamental and low-order overtone modes of pulsation \citep{Wood_2000} are clearly visible.
Owing to the properties of $W_{G_\mathrm{RP}}$ \citep{Lebzelter_etal_2018,Lebzelter_etal_2019}, the sequences of C-rich LPVs (identified by contour lines) split from their O-rich counterparts.
The C-rich LPVs lie below the O-rich LPVs of the same sequence, at larger $W_{G_\mathrm{RP}}$ values, on all sequences above the tip of the red giant branch.
The contour lines outline this only on sequences C$'$, C, and D, the carbon stars on sequences A and B being too few to reach the lowest contour level.

The availability of \Gaia parallaxes makes it possible to construct the period--Wesenheit diagram also for Galactic stars \citep{Lebzelter_etal_2023}.
We define a volume-limited sample with parallaxes better than 20\% within a nominal 3\,kpc sphere around the Sun, and, as for the LMC, restricted to \fieldName{score\_lpv} $\geq$ 3.
The distance limit and parallax quality cut are set jointly to keep the sample unbiased with respect to Miras, because the moving photocentre degrades the astrometric solution, so that large-amplitude LPVs are the first to fail the $\varpi/\sigma_\varpi$ cut.
We estimate that at 3\,kpc this selection retains 97\% of the sources with $\trimmedrangeG > 2$~mag.
Our final sample has 33\,278 LPVs.
The result is shown in Fig.~\ref{Fig:PL_galactic} for the first period, where the distinct sequences are clearly visible.
The second periods predominantly populate the shorter period sequences (shown in Fig.~\ref{Fig:PL_galactic_Pphot2} in Appendix~\ref{Appendix:figures_tables}).
It must be noted, however, that the separation by surface chemistry visible for the LMC in Fig.~\ref{Fig:periods_PL_LMC} is not clearly seen for the field stars as the carbon star population represents a comparatively much smaller fraction than in the LMC.
Instead, a group of sources lies on a sequence at $W_{G_\mathrm{RP}}>-5.5$, well below the main locus.
It includes a large population of ellipsoidal binaries (outlined by the blue contours).
Their $P_\mathrm{RV,1}/P_\mathrm{phot,1}$ ratios equal 2 (within 10\%) for 55\% of them, against 7\% in the rest of the sample (percentages relative to the sources having an RV model).
The sequence is not visible in the LMC (Fig.~\ref{Fig:periods_PL_LMC}), most probably due to their being too faint.

Another difference between the LMC and Galactic period--Wesenheit diagrams is the large concentration of sources at $W_{G_\mathrm{RP}} \leq -9$~mag and periods between about 250 and 500~d.
These are the Galactic O-rich Miras and SRVs on sequence C, which are brighter in $W_{G_\mathrm{RP}}$ than predicted by the LMC relation at the same period, by about 0.6~mag (median) for the stars with $\trimmedrangeG > 2$~mag, while both populations agree to within 0.1~mag in the 2MASS index $W_{J,K_\mathrm{s}}$.
A metallicity dependence of the period--$W_{G_\mathrm{RP}}$ relations was already noticed in \citet{Lebzelter_etal_2019} comparing the LMC and SMC.
The DR4 data for the Galactic LPVs confirm this for O-rich stars, the Galactic stars being more metal-rich than the LMC ones \citep[e.g.][]{Sanders_2023}, reflecting the strong sensitivity of the colour term of $W_{G_\mathrm{RP}}$ to the molecular bands and possibly other metallicity-dependent stellar and/or population properties.

The exercise is repeated for the Local Group galaxies beyond the MCs, adopting the same membership criteria and distance moduli as in \citet{Lebzelter_etal_2023}.
These are the seven galaxies already examined in DR3, with an increase by a factor of five in the number of LPV candidates in DR4. 
Only IC 10 still has no source with a published period, its 16 members being too faint.
The results are shown in Fig.~\ref{Fig:PL_extragalactic}, using the 2MASS Wesenheit index.
Sgr dSph, which supplies 93\% of the sample, populates the same sequences as the MCs.
The more distant systems, on the other hand, occupy the supergiant regime only, as the classical AGB variables are too faint (except possibly for one star in NGC 6822).

\subsection{Ellipsoidal, pulsating, and long-secondary-period candidates}
\label{Sect:cases_subclassif}

\begin{figure}
\centering
\includegraphics[width=\columnwidth]{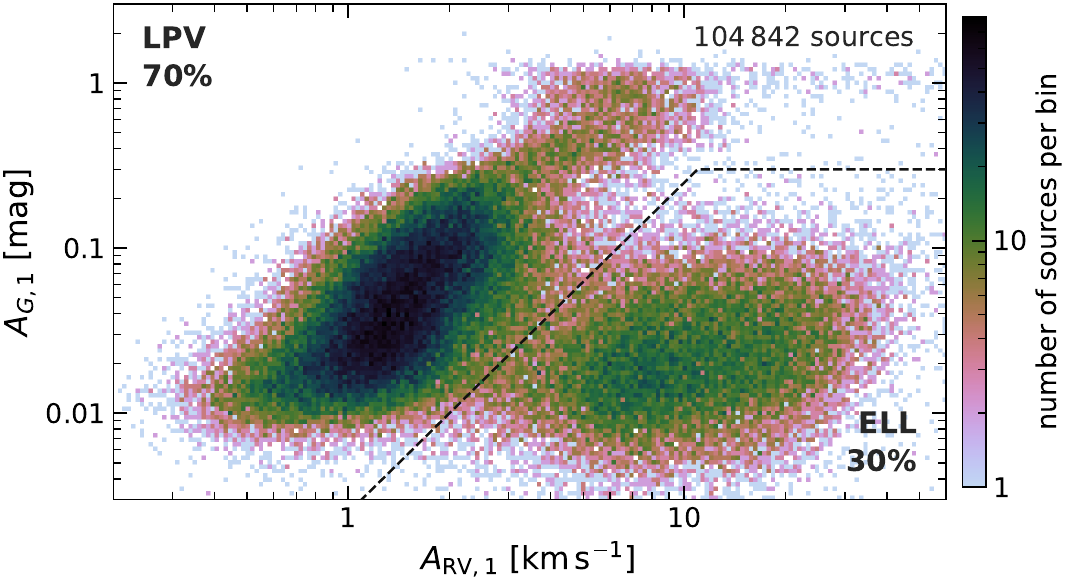}
\caption{
Photometric ($G$) versus RV semi-amplitudes for sources having both models published.
The dashed line separates LPVs from ellipsoidal variables (ELL) according to Eq.~9 of \citet{Trabucchi_FPR_2023}.
The axes are truncated for better visibility.
}
\label{Fig:subclass_lpv_ell}
\end{figure}

\begin{figure}
\centering
\includegraphics[width=\columnwidth]{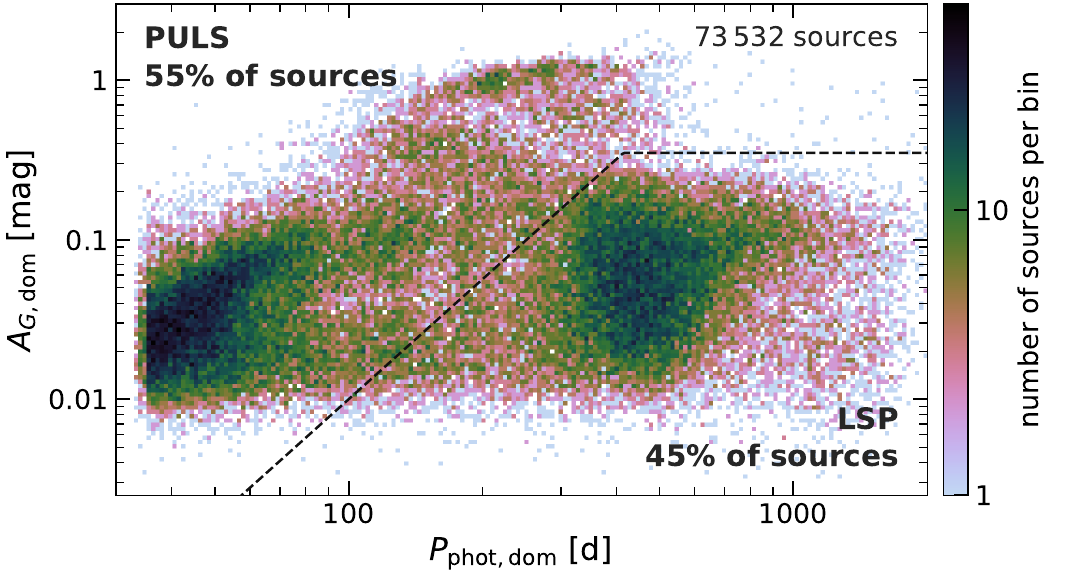}
\caption{
$G$ semi-amplitude versus photometric period of the dominant fundamental of each source for sources having both photometric and RV models, after excluding ELL candidates (see Fig.~\ref{Fig:subclass_lpv_ell}).
The dashed line separates pulsating (PULS) from LSP candidates according to Eq.~10 of \citet{Trabucchi_FPR_2023}.
}
\label{Fig:subclass_puls_lsp}
\end{figure}

\citet{Trabucchi_FPR_2023} used the periods and amplitudes derived from RV and \gmag time series to identify the most likely origin of the variability of the 9\,614 LPVs published in the FPR, distinguishing first ellipsoidal (ELL) variables from LPVs, then pulsating and LSP variables within the LPVs.
We adopt a similar approach here to examine the nature of the 104\,842 sources in \lpvcatDRfour that have both photometric and RV models, keeping in mind that these criteria are necessarily approximate and that the DR4 variability parameters have a different meaning than the FPR ones due to the multiple periods and Fourier components derived here.

The first criterion in \citet{Trabucchi_FPR_2023} distinguishes ELL variables from LPVs (their Eq.~9) based on the observation that ELL candidates have systematically larger RV semi-amplitudes than those associated to LPVs with comparable photometric semi-amplitude (their Fig.~10).
The distribution of the DR4 sample having RV models in the $G$ versus RV semi-amplitudes plane, shown in Fig.~\ref{Fig:subclass_lpv_ell}, confirms that their Eq.~9 remains valid to distinguish LPVs from ELL variables in the much larger DR4 sample.
The selection leads to the identification of 31\,310 ELL candidates ($\sim$30\% of the sample with RV model), the binary nature of which is supported by the fact that their RV over photometric period ratio equals 2 (within 10\%) for about half of the ELL sample while it equals 1 for only $\sim$10\% of them (see Fig.~\ref{Fig:RV_phot_period_ratio_histograms} in Appendix~\ref{Appendix:figures_tables}).

The second criterion in \citet{Trabucchi_FPR_2023} further splits LPVs into pulsating and LSP variables in the period-amplitude diagram (their Eq.~10 and Fig.~11).
For DR4, we use the dominant period (the one with the largest semi-amplitude) rather than the first period in order not to miss LSPs whose dominant long period may not be the first one.
The distribution in the $P_{\mathrm{phot,dom}}$ -- $A_{G\mathrm{,dom}}$ diagram of the LPVs is displayed in Fig.~\ref{Fig:subclass_puls_lsp}.
It leads to the identification of 40\,198 pulsating candidates and 33\,334 LSP candidates.
The distribution of the LSPs in the period--Wesenheit diagram follows remarkably well sequence~D for almost all the candidates, as shown in Fig.~\ref{Fig:LSP_dominant_period_wesenheit} (upper panel) of Appendix~\ref{Appendix:figures_tables}.
At the short period side of the distribution (typically below 200~d), however, the true nature of the period is more difficult to assess.
Restricting the criterion to periods larger than 200~d (150~d) would remove $\sim$6\% ($\sim$2\%) of the LSP candidates.

\begin{figure}
\centering
\includegraphics[width=\columnwidth]{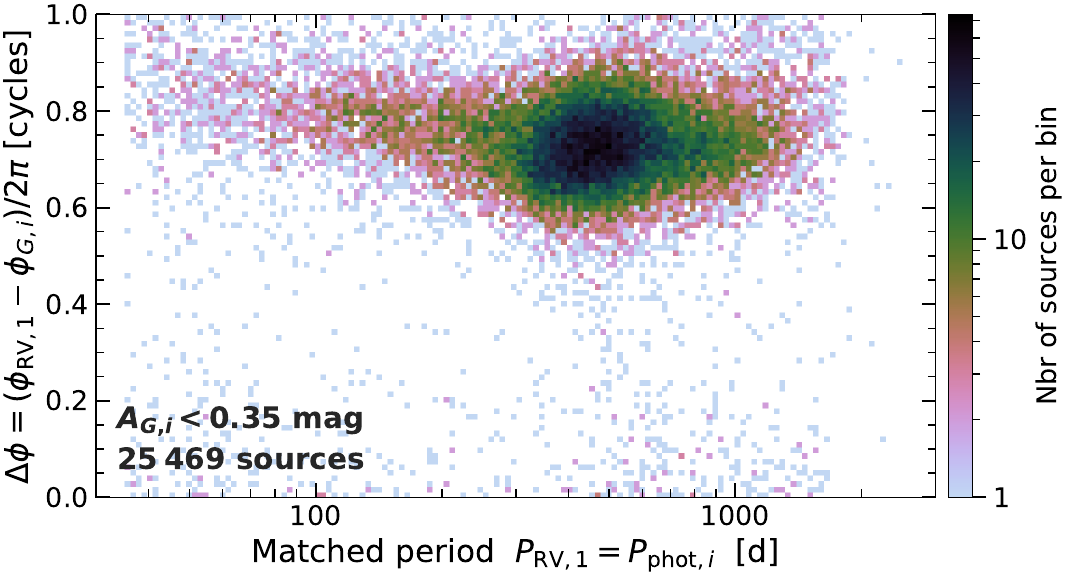}
\caption{
Phase difference between the RV and \gmag models against the matched period, for the sources with $A_{G,i} < 0.35$~mag whose first RV period reproduces a photometric fundamental period $i$, ellipsoidal candidates excluded.
The colour scale gives the number of sources per bin.
}
\label{Fig:RV_phot_phase_difference_vs_period}
\end{figure}

Two notes must be added.
The first one concerns multiperiodic LSP candidates.
The distribution of their shortest period is shown in the lower panel of Fig.~\ref{Fig:LSP_dominant_period_wesenheit}.
As expected, they fall on sequence A, the second-overtone mode \citep{Trabucchi_etal_2017}.
The bulk of their longest-to-shortest period ratio ranges from 5 to 15, compatible with the expected ratios for LSPs \citep[e.g.][]{Nicholls_etal_2009}.
A small fraction, however, have this ratio smaller than 3 (16\% of the multiperiodic LSP candidates), probably due to non-detection of their short pulsation periods in the \Gaia time series.
Moreover, the lower limit above which periods are published in \lpvcatDRfour (35~d for the first period) prevents the shortest LSPs to have their pulsation counterpart in the catalogue.
As a result, that ratio cannot be used to select LSPs, nor to exclude bright sequence-C stars.

The second note concerns RV periods.
Section~\ref{Sect:quality_periods_photom_RV} showed that a non-negligible fraction of the sources that have a published RV model have a long RV period (400-700~d) that is not detected in photometry (see Fig.~\ref{Fig:periods_rv_phot_distribution}).
Instead, the photometric periods are a factor of about ten smaller.
These have a high probability to be LSPs, but are missed in Fig.~\ref{Fig:subclass_puls_lsp}.
Counting them as such would add about 9\,100 candidates to the LSP sample identified above.
Long secondary periods are thus relatively numerous among LPVs.
LSP candidates make up 45\% of the \lpvcatDRfour candidates with an RV model (ellipsoidal candidates excluded), and almost 60\% when those identified from their long RV periods are added.
The majority of LPVs may thus harbour an LSP.

The origin of the LSP has been a matter of debate ever since their discovery by \citet{Wood_etal_1999}.
Two main scenarios prevail today, binarity \citep[e.g.][]{Soszynski_etal_2021} and oscillatory convective modes \citep[e.g.][]{Saio_etal_2015,Courtney-Barrer_etal_2026}.
In the binary scenario, a small-mass companion ($\sim$\mass{0.1}) is accreting mass from the wind of the red giant, forming a comet-like dust cloud at the origin of the observed dimming.
The combination of RV and photometric models also gives access to the nature of the LSPs.
The phase difference between the RV and \gmag models of the LPVs that have compatible RV and photometric periods is shown in Fig.~\ref{Fig:RV_phot_phase_difference_vs_period} as a function of the matched period.
Miras are excluded by restricting the sample to $A_{G,i} < 0.35$~mag.
Below 250~d, the phase difference is centred on $\sim$0.79~cycles and increases with decreasing period.
Above 250~d, it shows a strong concentration around 0.73~cycles.
In the binary scenario, this phase difference places the companion behind the giant at the luminosity minimum of the LSP, as suggested by \citet{Goldberg_etal_2024} who find similar results for Betelgeuse and $\sim$400 LSP candidates of \citet{Trabucchi_FPR_2023}.
These authors note that this is about half an orbit away from the configuration in which the dust cloud accompanying the companion occults the giant \citep{Soszynski_etal_2021}, challenging the comet-like dust configuration of \citet{Soszynski_etal_2021}.
\citet{Planquart_etal_2026}, however, show from the analysis of multi-epoch spectra of VZ~Per, a J-type carbon star displaying an LSP, that the comet-like tail is dominated by gas close to the companion, while the dust concentrates further behind, on the side of the giant opposite to the companion.
This explanation would be compatible with the results in Fig.~\ref{Fig:RV_phot_phase_difference_vs_period} in the binary scenario.

\subsection{Field carbon stars in the \Gaia--2MASS diagram}
\label{Sect:cases_cstars}

\begin{figure}
\centering
\includegraphics[width=\columnwidth, trim={0 38 0 0}, clip]{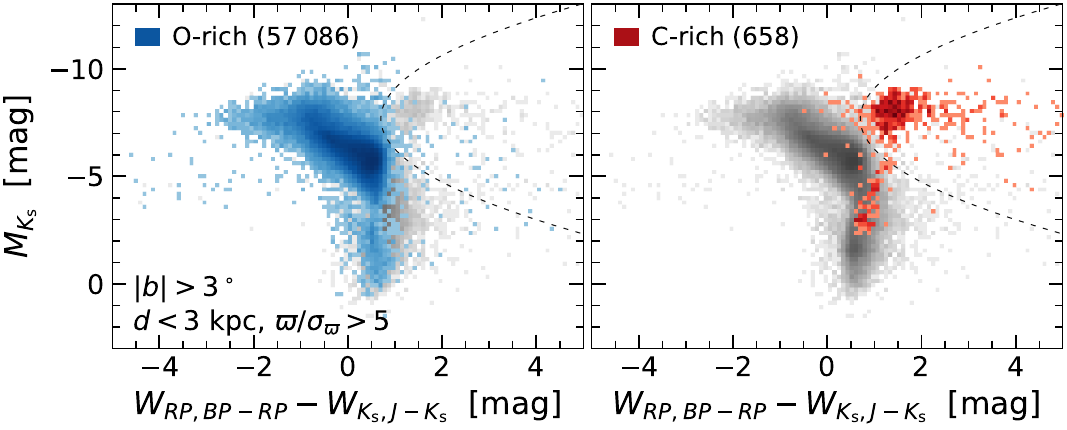}
\includegraphics[width=\columnwidth, trim={0 0 0 0}, clip]{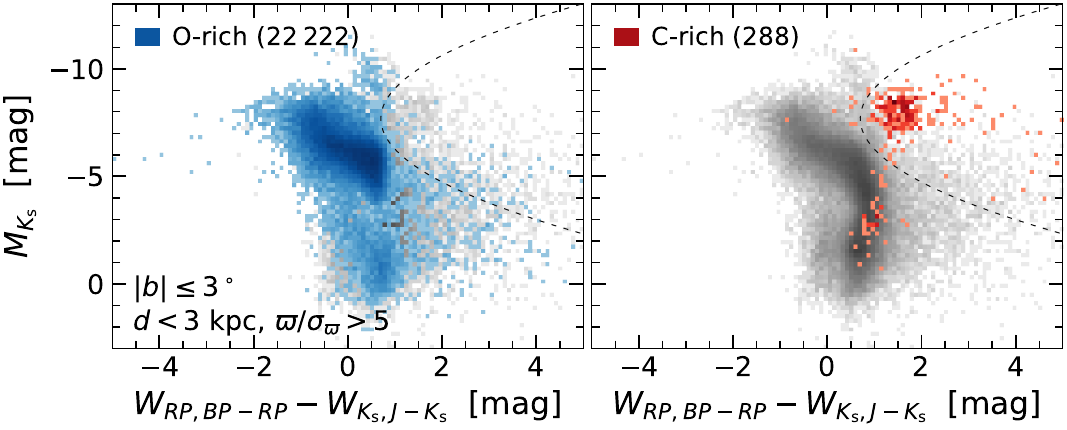}
\caption{
\Gaia--2MASS diagram of the sources within a nominal 3\,kpc with parallaxes better than 20\%, at Galactic latitudes $|b|>3\degr$ (upper panels) and $|b|\leq 3\degr$ (lower panels).
The ordinate is the absolute magnitude $M_{K_\mathrm{s}}$ and the abscissa the difference between the \Gaia and 2MASS Wesenheit indices (see text).
The O- and C-rich stars identified in \lpvcatDRfour are highlighted in blue (left panels) and red (right panels), the full sample including unclassified stars being shown in grey.
The dashed line is the boundary between C-rich and O-rich stars defined in \citet{Lebzelter_etal_2018} for the LMC and converted to absolute magnitudes with $\mu_\mathrm{LMC}=18.477$~mag.
}
\label{Fig:Gaia2mass}
\end{figure}

The \Gaia--2MASS diagram is a powerful tool to distinguish C-rich and O-rich LPVs and to identify their phase of evolution \citep{Lebzelter_etal_2018}.
It plots the absolute magnitude $M_{K_\mathrm{s}}$ against the difference between the \Gaia and 2MASS Wesenheit indices, $W_{RP,BP-RP} = G_\mathrm{RP} - 1.3\,(G_\mathrm{BP}-G_\mathrm{RP})$ and $W_{K_\mathrm{s},J-K_\mathrm{s}} = K_\mathrm{s} - 0.686\,(J-K_\mathrm{s})$.
The diagram is shown in Fig.~\ref{Fig:Gaia2mass} for the nominal 3~kpc volume-limited sample (same sample as in Fig.~\ref{Fig:PL_galactic}, but without the cut on \fieldName{score\_lpv} and on the availability of a photometric model).
The upper panels show the stars at Galactic latitudes $|b|>3\degr$, where extinction is expected to be small.
The O-rich (left panel) and the C-rich (right panel) stars separate well, as expected in this diagram.
However, a tail of C-rich stars (145 in total) is visible that extends to $M_{K_\mathrm{s}} > -5$~mag well below the AGB, on the giant branch.
These locate outside the boundary defined by \citet{Lebzelter_etal_2018} that separates the two types in their analysis of LMC stars (shown in dashed lines).
A crossmatch with SIMBAD confirms that they are predominantly carbon stars, including 27 of type R, 5 of type J and 1 CH star.
The \lpvcatDRfour catalogue therefore correctly also recovers the low-luminosity carbon-star population on the giant branch, which are mixed with O-rich stars in the \Gaia--2MASS diagram.

The lower panels of Fig.~\ref{Fig:Gaia2mass} show the stars at $|b|\leq 3\degr$ in the nominal 3~kpc sample.
A small fraction of the O-rich stars ($\sim$3\%) lie on the right side of the diagram.
Their larger $W_{RP,BP-RP} - W_{K_\mathrm{s},J-K_\mathrm{s}}$ values may be due to higher extinction that the Wesenheit indices cannot correct.
They are indeed redder, on the mean, than the O-rich stars on the left part of the diagram, and have predominantly poorer parallaxes, which may put their true distances further away.
Their position in the diagram is nevertheless compatible, for the majority of them, with the \Gaia--2MASS classification of O-rich stars.

\section{Summary and recommendations}
\label{Sect:Summary}

This third \Gaia catalogue of LPVs contains 4\,437\,454 candidates, of which 1\,208\,338 carry photometric models and 104\,842 an RV model, and identifies 28\,436 carbon stars.
Compared with DR3, it delivers several photometric periods per source instead of one, RV periods for the brighter sources, model parameters with all periods, and a chemical type using an improved classification procedure into C-rich, O-rich, or undefined type.

The external comparisons with OGLE and ASAS-SN confirm that the large-amplitude variables are recovered almost exhaustively.
The limits of the catalogue lie with the small-amplitude variables at the faint end.
The challenge concerns almost exclusively OSARGs, whose $\sim$0.01~mag amplitude and multi-periodicity become hardly detectable out of the photometric uncertainties at faint magnitudes, given the limited number of \Gaia epochs.
Nevertheless, the OSARG completeness relative to OGLE increases from 66\% in the SMC to 83\% in the LMC and to 95\% in the bulge.
The period determination for OSARGs also hits the 35~d limit above which first periods are published.

The comparison with ASAS-SN-classified sources implies a contamination of $\sim$5\%, estimated on sources with parallaxes better than 10\%, mainly by rotational variables and young stellar objects.
With respect to OGLE, the new \lpvcatDRfour candidates share the period--amplitude distribution of the confirmed ones, which points to genuine LPVs for the great majority of them.

About 90\% of the cross-matched stars of a reference sample of Galactic carbon stars confirm the C-rich classification in \lpvcatDRfour, and no M-type star of SIMBAD is classified as C-rich.
The counterpart of this reliability is a limited yield, a chemical type being provided for only 46\% of the catalogue.

\lpvcatDRfour offers to date the largest full-sky catalogue of LPV candidates, with multi-epoch photometry, RV, spectra, and astrometry.
Section~\ref{Sect:cases} illustrated some of the potential of the catalogue.
A summary of recommendations to the users of the catalogue is given in Appendix~\ref{Appendix:recommendations}.

The next \Gaia data release, DR5 (not before end of 2030), will again roughly double the time baseline and the number of epochs, improving the detection of small-amplitude variables and the characterisation of the longest periods.

\section*{Data availability}
The full version of Table~\ref{Tab:simbad_nref60} is available in electronic form at the CDS via anonymous ftp to \url{cdsarc.u-strasbg.fr} (130.79.128.5) or via \url{http://cdsweb.u-strasbg.fr/cgi-bin/qcat?J/A+A/}.

\begin{acknowledgements}
We thank Richard Anderson for his valuable comments on an early version of the paper, and the anonymous referee for various suggestions that helped clarify it.
This work presents results from the European Space Agency (ESA) space mission \Gaia.
\Gaia data are being processed by the \Gaia DPAC.
Funding for the DPAC is provided by national institutions, in particular the institutions participating in the \Gaia Multilateral Agreement (MLA).
The detailed list of acknowledgements for the \Gaia mission and data processing can be found in \citet{DR4-DPACP-297} and at \url{https://gea.esac.esa.int/archive/documentation/GDR4/Miscellaneous/sec_acknowl}.
\end{acknowledgements}

\bibliographystyle{aa}
\bibliography{references_DR4_LPV.bib}

\begin{appendix}
\nolinenumbers

\section{Chemical type identification procedure}
\label{Appendix:Spectra}

\begin{figure}
\centering
\includegraphics[width=\columnwidth]{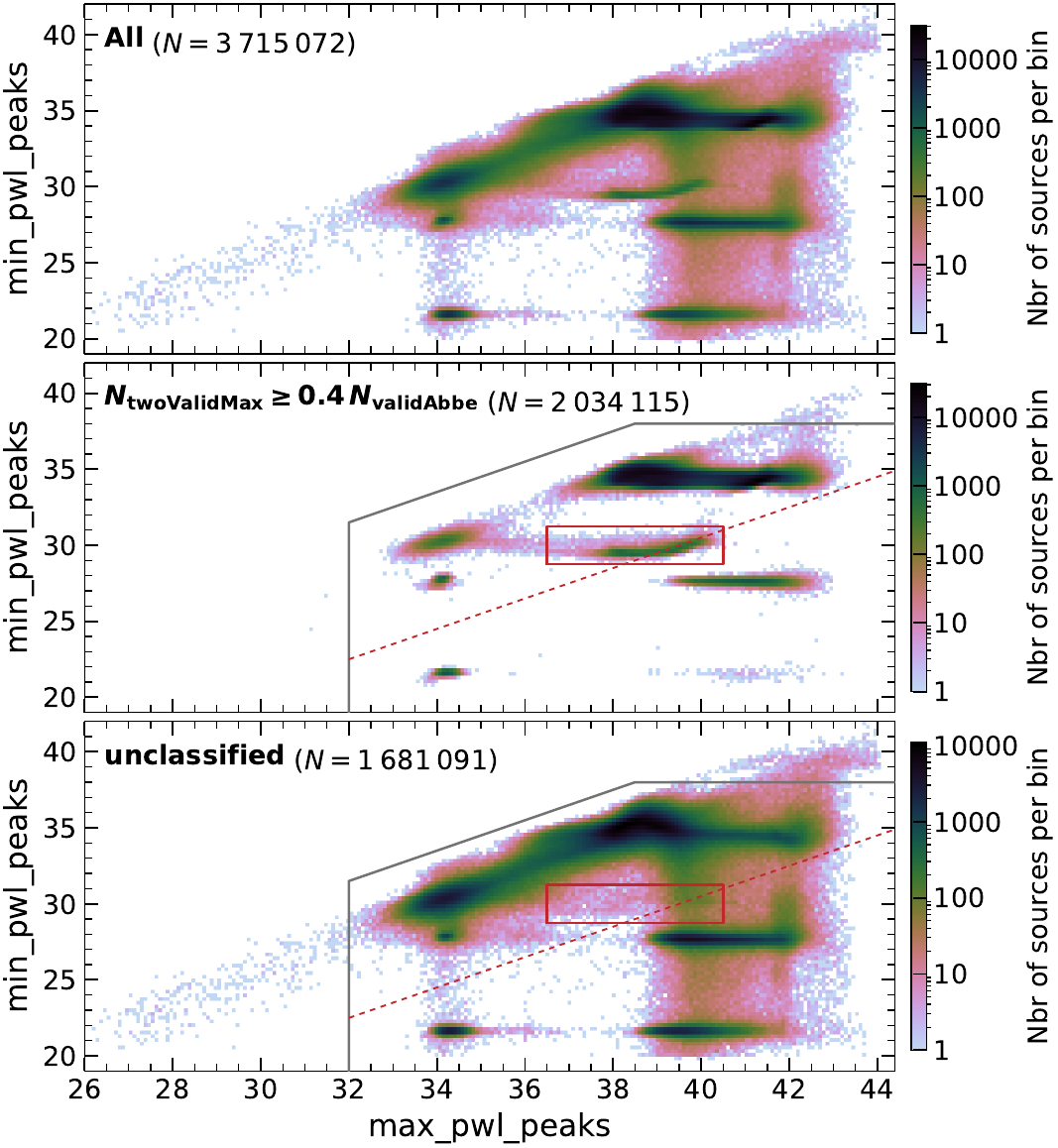}
\caption{
Density maps of the largest versus smallest of the two peak pseudo-wavelengths of the median RP spectra.
\textit{Top}: for all \lpvcatDRfour sources with at least one spectrum having two valid maxima.
\textit{Middle}: for those of the top sample satisfying $N_\mathrm{twoValidMax} \geq 0.4\,N_\mathrm{validAbbe}$.
\textit{Bottom}: for those of the top sample chemically unclassified.
The colour scales give the number of sources per bin.
The red box delineates the region of carbon stars, and the grey line the boundary of the region of O-rich stars.
The dashed red line traces a peak separation of 9.5.
}
\label{Fig:min_max_pwl_peaks}
\end{figure}

\begin{figure}
\centering
\includegraphics[width=\columnwidth]{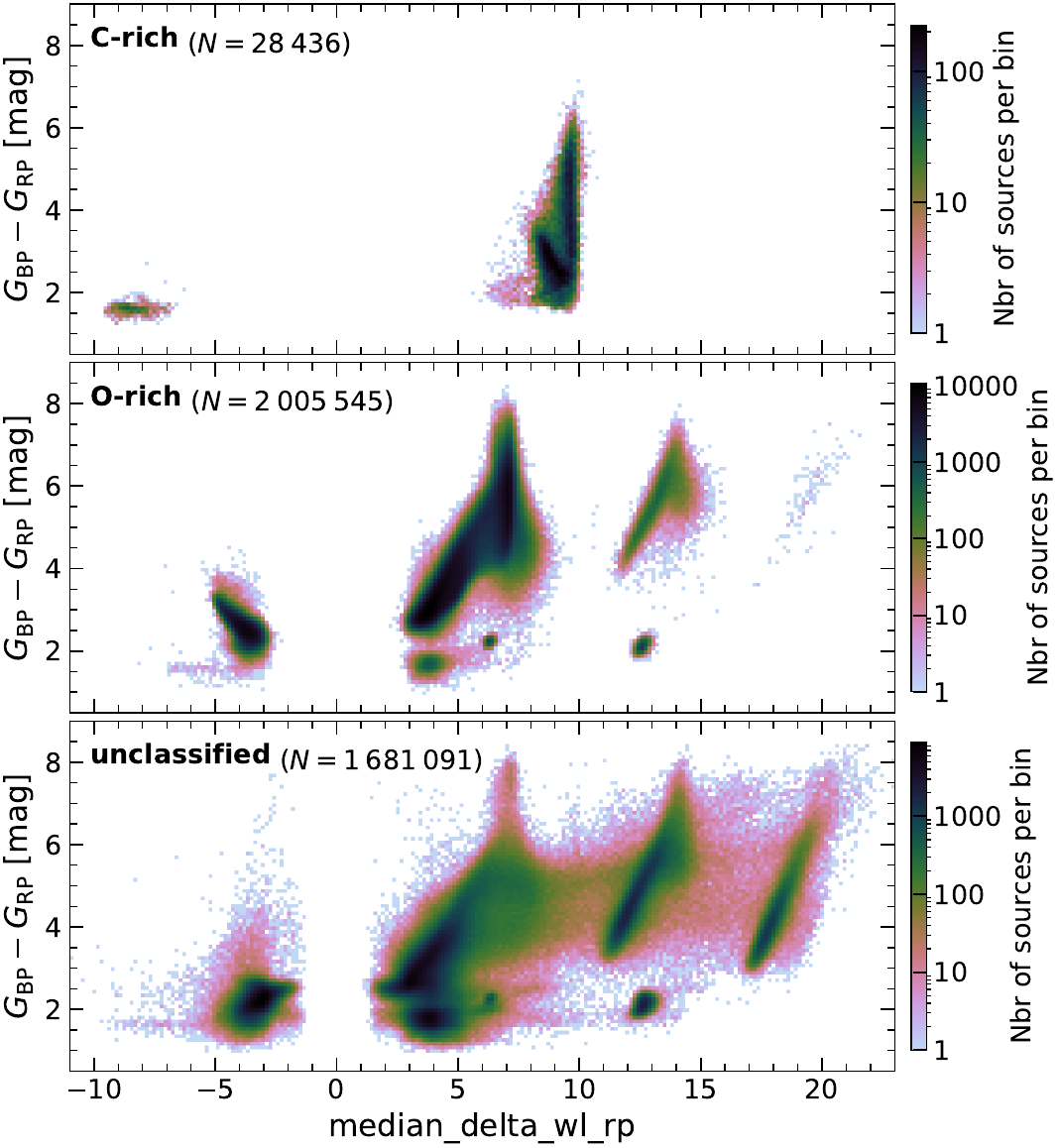}
\caption{
Density maps of the \lpvcatDRfour sources in the plane of the RP-spectrum peak separation \fieldName{median\_delta\_wl\_rp} versus the mean colour $G_\mathrm{BP}-G_\mathrm{RP}$.
\textit{Top}: carbon stars.
\textit{Middle}: O-rich stars.
\textit{Bottom}: sources without chemical classification.
The colour scales give the number of sources per bin.
Only sources with a valid \fieldName{median\_delta\_wl\_rp} are shown.
}
\label{Fig:deltaWL_colour}
\end{figure}

We detail in this Appendix the per-source procedure implemented to identify C-rich stars.
For each source, we first filter out unreliable epoch RP spectra (Sect.~\ref{Appendix:Spectra_Filter}), then identify spectra having two valid peaks (Sect.~\ref{Appendix:Spectra_TwoValidMaxima}), derive their characteristics (Sect.~\ref{Appendix:Spectra_Characterisation}), and finally identify the chemical type (Sect.~\ref{Appendix:Spectra_ChemicalType}).
The spectra fields made available in the catalogue are listed in Sect.~\ref{Appendix:Spectra_Fields}.
Additional information can be found in Sect.~15.10 of \citet{2026_DR4_Documentation}

\subsection{Filtering epoch RP spectra}
\label{Appendix:Spectra_Filter}

The Abbe value \citep{Mowlavi_2014} is computed for each epoch spectrum in the pseudo-wavelength (PWL) range [19,46] to avoid the noisy edges of the RP band.
Epoch spectra that are empty or do not cover this range are discarded first.
The median and the Median Absolute Deviation (MAD) of the Abbe values over the remaining epoch spectra are computed.
Epoch spectra are retained if their Abbe value does not exceed the median by more than five times the MAD, and form the base list of RP spectra used for all subsequent analysis.
The number $N_\textrm{validAbbe}$ of validAbbe spectra passing this Abbe filter is given in the field \fieldName{num\_rp\_spectra\_valid\_abbe} for each source.
3\,759\,182 sources have this number greater than 0.

\subsection{Identification of spectra having two valid maxima}
\label{Appendix:Spectra_TwoValidMaxima}

We first identify all local maxima in each epoch spectrum.
Since the peaks in O-rich and C-rich RP spectra are separated by at least 2.5 PWLs, consecutive maxima closer than this are treated as a single feature and only the one with the highest flux is retained.
This yields an initial time series of the highest ($\{PWL_{1,i}\}_\mathrm{initial}$) and second highest ($\{PWL_{2,i}\}_\mathrm{initial}$) maxima in each epoch spectrum.
We then derive robust median locations of the dominant ($PWL_1$) and second ($PWL_2$) peaks from these initial time series.
This requires several steps described below, because the epoch locations vary from one spectrum to another, sometimes in a non-consistent way, owing to spectral features that depend on stellar temperature and molecular absorption strength, and to noise.
We identify the dominant peak in the $\{PWL_{1,i}\}_\mathrm{initial}$ distribution using K-Means++, necessary in bimodal cases, and compute its median.
Epoch spectra where $PWL_{1,i}$ deviates from this median by more than 1.5 PWLs are removed, yielding the filtered set validMax, from which $PWL_1 = \mathrm{median}(\{PWL_{1,i}\}_\mathrm{validMax})$ is obtained.

The second peak $PWL_{2,i}$ may fall at shorter or longer PWLs than the dominant peak.
We select the side on which the majority of second peaks lie and compute the median of the second-peak locations over the validMax spectra of that side.
Similarly to what was done for the dominant peak, epoch spectra whose $PWL_{2,i}$ deviates from this median by more than 1.5 PWLs are rejected, yielding twoValidMax, a set of spectra with mutually consistent peak locations across epochs.
The number $N_\textrm{twoValidMax}$ of twoValidMax spectra having two valid peaks is given in the field \fieldName{num\_rp\_spectra\_two\_valid\_maxima} for each source.
3\,715\,072 sources have this number greater than 0.

\subsection{Spectra characterisation}
\label{Appendix:Spectra_Characterisation}

For each spectrum of the twoValidMax set, we record the locations and fluxes of the two retained peaks, as well as those of the flux minimum between them, and compute the ratios of the flux of the dominant peak to that of the second peak, as well as to that of the inter-peak minimum.
The characteristics of a source are then obtained as medians of these epoch quantities.
The location $PWL_1$ of the dominant peak is computed over the larger validMax set, which is available even when no valid second peak exists, and is published in \fieldName{median\_wl\_rp\_maximum}.
The location $PWL_2$ of the second peak, the location of the inter-peak minimum, and the two flux ratios are computed over the twoValidMax set.
The peak separation is defined as $\Delta PWL = PWL_1 - PWL_2$, and published in field \fieldName{median\_delta\_wl\_rp}.
It is negative when the second peak lies at longer pseudo-wavelengths than the dominant one.
The published fields holding these quantities are listed in Sect.~\ref{Appendix:Spectra_Fields}.

\subsection{Chemical type identification}
\label{Appendix:Spectra_ChemicalType}

\begin{figure}
\centering
\includegraphics[width=\columnwidth]{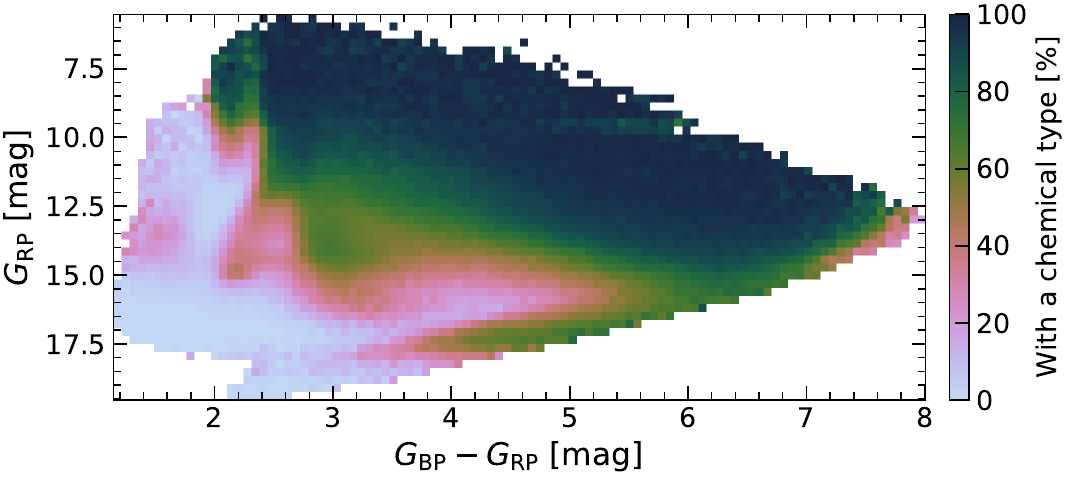}
\caption{
Fraction of \lpvcatDRfour sources, in the \grp versus $\gbp-\grp$ diagram, having a chemical type in the sample of 3\,715\,072 sources with two valid maxima identified in their RP spectra.
Cells containing fewer than 20 sources are left blank.
}
\label{Fig:chemtype_fraction_rp_bprp}
\end{figure}

The chemical type is determined from the location of the source in the plane of the maximum versus minimum peak pseudo-wavelengths shown in Fig.~\ref{Fig:min_max_pwl_peaks} ($PWL_2$ is given by $\fieldName{median\_wl\_rp\_maximum} - \fieldName{median\_delta\_wl\_rp}$).
It is only assigned if  $N_\textrm{twoValidMax} \geq 0.4\,N_\textrm{validAbbe}$.
2\,034\,115 sources with at least one twoValidMax spectrum satisfy this criterion (middle panel of Fig.~\ref{Fig:min_max_pwl_peaks}).
Sources are classified as C-rich if they fall in the region delineated by $36.5 < \max(PWL_1, PWL_2) < 40.5$ and $28.75 < \min(PWL_1, PWL_2) < 31.25$, drawn as a red box in Fig.~\ref{Fig:min_max_pwl_peaks}.
Sources are classified as O-rich if, instead, they fall in the region defined by $\max(PWL_1, PWL_2) \geq 32$, $\min(PWL_1, PWL_2) \leq 38$ and $\min(PWL_1, PWL_2) \leq \max(PWL_1, PWL_2) - 0.5$, delineated by the grey boundary in Fig.~\ref{Fig:min_max_pwl_peaks}.
This results in 28\,436 sources classified as C-rich, 2\,005\,545 as O-rich, and 2\,403\,473 remaining unclassified (field \fieldName{chemical\_type}).
Figure~\ref{Fig:deltaWL_colour} shows how the two chemical types separate in the plane of the peak separation $\Delta PWL$ versus the $G_\mathrm{BP}-G_\mathrm{RP}$ colour, which was used in DR3 to distinguish C-rich and O-rich stars \citep[see][and the discussion therein]{Lebzelter_etal_2023}.
The distribution of the unclassified sources in the plane of the maximum versus minimum peak pseudo-wavelengths, on the other hand, is displayed in the bottom panel of Fig.~\ref{Fig:min_max_pwl_peaks}.
For most unclassified sources, too few epoch RP spectra show the two maxima on which the identification relies, a situation more frequent for bluer stars and, at a given colour, for fainter ones, as shown in Fig.~\ref{Fig:chemtype_fraction_rp_bprp}.

\subsection{Spectra fields in the catalogue}
\label{Appendix:Spectra_Fields}

The spectra features published in \lpvcatDRfour are:

\begin{itemize}[itemsep=0.3em]
\item \fieldName{num\_rp\_spectra\_valid\_abbe}: Number $N_\textrm{validAbbe}$ of epoch spectra passing the Abbe filter.
\item \fieldName{num\_rp\_spectra\_two\_valid\_maxima}: Number $N_\textrm{twoValidMax}$ of epoch spectra in the twoValidMax set.
\item \fieldName{median\_wl\_rp\_maximum}: Location of the dominant peak, $PWL_1$, given by the median of $PWL_{1,i}$ in the set validMax.
\item \fieldName{median\_wl\_rp\_minimum}: Location of the minimum flux between the two highest peaks, computed as the median PWL of the flux minimum across spectra in the twoValidMax set.
\item \fieldName{median\_delta\_wl\_rp}: Pseudo-wavelength separation between the two highest peaks ($PWL_1 - PWL_2$, with $PWL_2$ given by the median of $PWL_{2,i}$ in the twoValidMax set).
We note that \fieldName{median\_delta\_wl\_rp} is the difference between the median locations of the two peaks, rather than the median of the per-spectrum separations as in \lpvcatDRthree.
\item \fieldName{median\_rp\_flux\_ratio\_max\_max}: Median over the twoValidMax spectra of the ratio between the flux of the dominant peak and that of the second peak.
This ratio can be less than one in very rare cases (5 sources out of $\sim$3.7 million) due to either negative fluxes in the RP spectra of very faint stars, or to bad RP spectra that were not caught by the Abbe-based spectral quality filter.
As expected, no chemical type is derived in these cases.
\item \fieldName{median\_rp\_flux\_ratio\_max\_min}: Median over the twoValidMax spectra of the ratio between the flux of the dominant peak and that of the minimum between the two peaks.
The ratio is less than one for 82 sources, for reasons similar to \fieldName{median\_rp\_flux\_ratio\_max\_max}.
\item \fieldName{chemical\_type}: \texttt{C}, \texttt{O}, or null if unclassified.
\end{itemize}

\section{Period search and model fitting}
\label{Appendix:Periods}

\begin{figure}
\centering
\includegraphics[width=\columnwidth]{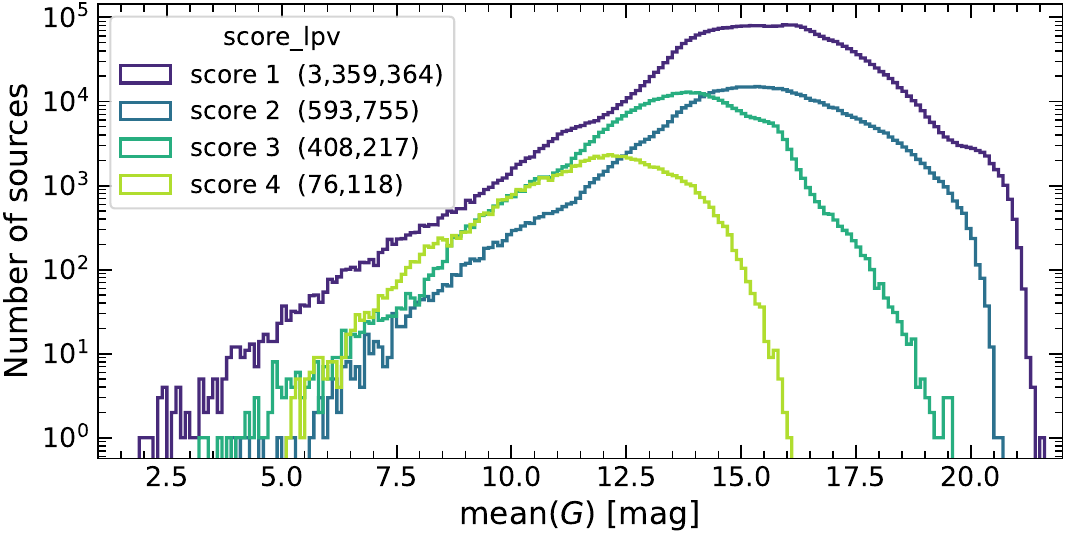}
\caption{
Distribution of the mean \gmag magnitude of the \lpvcatDRfour catalogue for each value of \fieldName{score\_lpv}.
The ordinate is logarithmic.
}
\label{Fig:hist_score}
\end{figure}

This appendix details the determination of the periods and Fourier models.
Additional information can be found in Sect.~15.10 of \citet{2026_DR4_Documentation}.

\paragraph{Per-series period search.}
Each time series (\gmag, \gbp, \grp, RV) is processed independently, requiring at least 20 epochs for \gmag, \grp and \gbp, and 10 for RV.
Frequencies are searched with a least-squares periodogram scanning $0.00034$--$0.03$~d$^{-1}$ (33--2941~d) with a step of $1.7\times10^{-5}$~d$^{-1}$.
Peak significance is assessed with a Baluev false-alarm probability \citep[FAP][]{2008_Baluev}.
Up to 3 frequencies are extracted iteratively by pre-whitening, each retained only if its $\mathrm{FAP}<0.01$.
Each extracted frequency is refined around its periodogram peak, and further adjusted in the subsequent non-linear model fit in which the frequencies are free parameters.
The published periods are therefore not confined to the scanned range.
The range of the published fundamental periods indeed spans 32.9 to 5\,631~d%
\footnote{
The 14\,087 fundamental periods longer than the typical DR4 time span ($\sim$2\,000~d) are all second or third periods, and are better considered as long-term trends rather than as periods.
}
(the first period is limited to $P>35$~d, but not the second and third).
Finally, for every frequency a Fourier series including up to two harmonics is fitted on top of a constant level, each harmonic being kept through an F-test.

\paragraph{Multi-band reconciliation and joint refit.}
A photometric period is retained for the photometric models when it is detected in at least two of the three photometric bands-
Two periods $P_1$ and $P_2$, found in time series of durations $T_1$ and $T_2$, are considered to match when the phase difference they accumulate at the last cycle remains below half a cycle,
\begin{equation}
  \max\left(\frac{|P_1-P_2|}{P_1}\,\frac{T_1}{P_1},\;\frac{|P_1-P_2|}{P_2}\,\frac{T_2}{P_2}\right) < 0.5,
  \label{Eq:period_match}
\end{equation}
that is, when the relative period difference multiplied by the number of cycles covered by each time series is less than half a cycle.

The periods are ordered by the number of time series in which they are detected, giving precedence, at equal numbers, to the sequence \gmag, \grp, \gbp, so that a period detected in \gmag+\grp precedes one detected in \gmag+\gbp.
For periods detected in the same set of time series, the order follows their extraction order from the periodogram.
As a result, the periods are not necessarily ordered by semi-amplitude.
At most three periods are kept.
This common set of fundamental periods, to which their first harmonics are added, is then used to fit a Fourier series independently to each of the \gmag, \gbp and \grp time series, but with a common reference time.
The photometric frequencies (up to six, including the harmonics) are published in the field \fieldName{model\_phot\_frequency}, together with their associated uncertainties \fieldName{model\_phot\_frequency\_error}, with the fundamental frequencies at indices 0, 2 and 4.
An additional column, \fieldName{model\_phot\_multiband\_info}, present in the \lpvcatDRfour table was meant to indicate in which photometric bands (and RV) each photometric period is detected.
Unfortunately, a problem in the downstream archive building step within the \Gaia DPAC led to a null value for all sources, and this information cannot be recovered from the other published data.

\paragraph{Radial-velocity model.}
The RV time series is processed with the same procedure as each photometric one, but keeps its own periods (the RV curve is not refitted on the photometric set).
The same reference time is however used to build the Fourier model.

\paragraph{Model definition.}
Explicitly, each Fourier model is written
\begin{equation}
  y(t) = y_{0} + \sum_{k}^{N_\mathrm{freq}} A_{k}\,
         \cos\!\left[2\pi f_{k}\,(t - t_{\mathrm{ref}}) + \phi_{k}\right],
  \label{Eq:fourier_model}
\end{equation}
where $y$ is the magnitude/RV for the photometric/RV models, $y_{0}$ the constant term, $t_{\mathrm{ref}}$ the reference time common to all models of a source, and $N_\mathrm{freq}$ the number of frequencies including all harmonics (2, 4 or 6 for photometry, and between 1 and 8 for RV).
The phases $\phi_{k}$ are expressed in radians.

\paragraph{Publication criteria.}
A photometric model is published only when it satisfies a set of quality criteria:
\begin{itemize}
\item the first photometric period $P_{\mathrm{phot},1} > 35$~d,
\item a well-determined constant term ($\sigma(y_{0}) < 0.3 \times \trimmedrangeG$),
\item a relative frequency error below $0.1$,
\item acceptable semi-amplitude and phase errors ($\sigma(A_1)/A_1 < 0.5$ and $\sigma(\varphi_1)<\pi/2$, both in \gmag and \grp) with a maximum semi-amplitude of $0.7 \times \trimmedrangeG$ (compared with 0.51 for a sinusoid and 0.64 for a square wave) for the largest of the three \gmag semi-amplitudes,
\item good scan-angle spurious-signal values, $S_\mathrm{astro} \times S_\mathrm{phot} < 80$ or either is null, where $S_\mathrm{astro}$ and $S_\mathrm{phot}$ are the fields \fieldName{astro\_scanangle\_ampl35\_over\_error} and \fieldName{phot\_g\_scanangle\_ampl24\_over\_error} of the \tableName{spurious\_signal} table,
\item either a high LPV classifier probability (one-vs-rest LPV-group probability > 0.95) or the first photometric period also confirmed in RV (Eq.~\ref{Eq:period_match} in Appendix~\ref{Appendix:Periods}), at the same period or at half the RV period.
\end{itemize}

For RV models to be published, the quality criteria are:
\begin{itemize}
\item an RV period longer than 35~d, with $G_\mathrm{RVS} < 14$,
\item a physical mean velocity ($-600 < y_0 < +600$~km/s) and velocity range ($\trimmedrangeRV < 500$~km/s),
\item a sufficient number of radial-velocity epochs ($N_\textrm{RV}>3+7\,N_\mathrm{freq}$),
\item an uncertainty on the constant term less than $0.1 \times \trimmedrangeRV$,
\item relative frequency and semi-amplitude errors less than 0.1 and 0.3, respectively,
\item a semi-amplitude of the first frequency less than \trimmedrangeRV,
\item a phase error less than $\pi/2$.
\end{itemize}

\paragraph{Periodicity score.}
The quality of the periodicity is summarised by the score \fieldName{score\_lpv}, ranging from~1 to~4, as described in Sect.~\ref{Sect:catalogue_score}.
The \gmag distribution for each quality score is shown in Fig.~\ref{Fig:hist_score}.
The faint limit of the magnitudes of each sample decreases with quality score, the magnitudes of the score=4 sample being essentially limited by the availability of RV time series.

\section{Comparison with DR3}
\label{Appendix:dr4_dr3}

\begin{figure}
\centering
\includegraphics[width=\columnwidth]{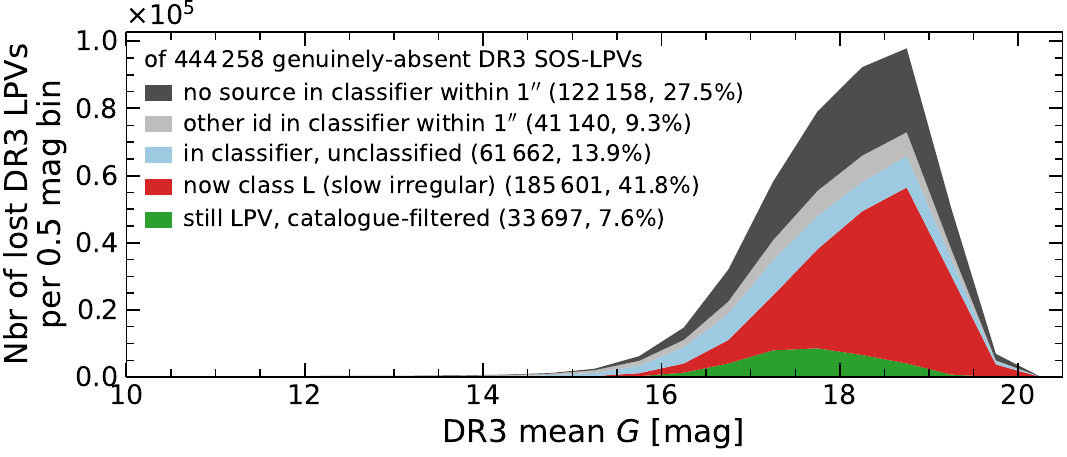}
\caption{
Fate in \Gaia DR4 of the 444\,258 \lpvcatDRthree that are absent from \lpvcatDRfour, as a function of their DR3 mean \gmag magnitude, in bins of 0.5~mag, and why they are absent.
In the legend, `classifier' stands for the variability classification table \tableName{vari\_classifier\_result} \citep{DR4-DPACP-258}.
}
\label{Fig:dr3_dr4_lost_sources}
\end{figure}

\begin{figure}
\centering
\includegraphics[width=\columnwidth]{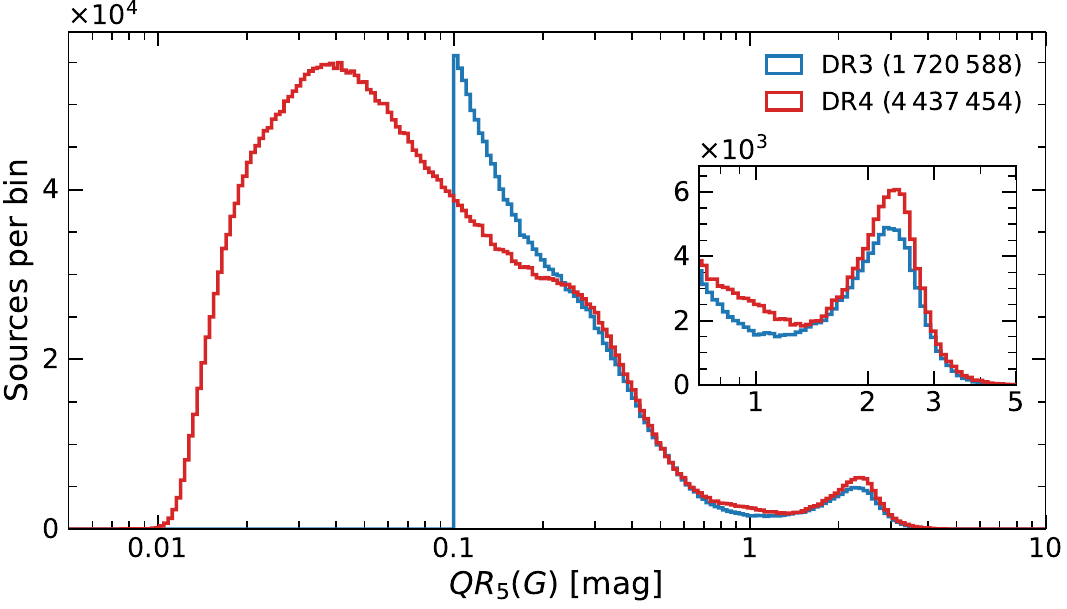}
\caption{
Distribution of \trimmedrangeG for the \lpvcatDRthree catalogue (blue) and \lpvcatDRfour (red).
The inset zooms on the Mira bump with its own vertical scale.
The bins are 0.014~dex wide in $\log \trimmedrangeG$, in both the main plot and the inset.
}
\label{Fig:dr3_dr4_trimmed_range}
\end{figure}

\begin{figure}
\centering
\includegraphics[width=\columnwidth]{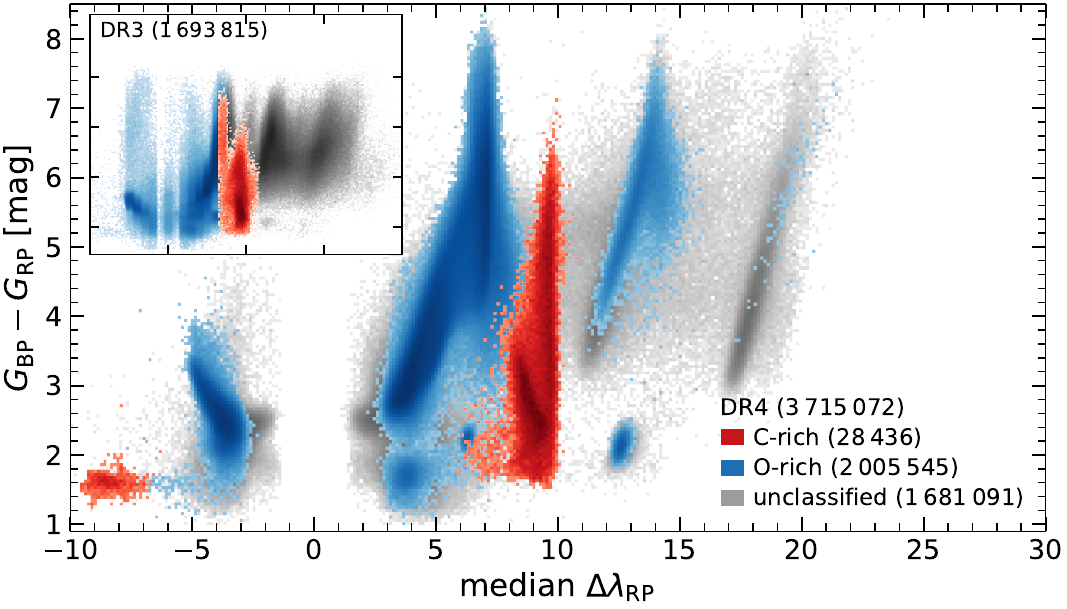}
\caption{
Distribution of the median pseudo-wavelength separation $\Delta\lambda_\mathrm{RP}$ between the two highest peaks of the epoch RP spectra against their mean $\gbp-\grp$ colour.
The density of the \lpvcatDRfour sources classified as carbon stars is shown in red, of those classified as O-rich stars in blue, and of the unclassified ones in grey.
The inset shows the equivalent diagram for the \lpvcatDRthree sources, classified as recommended by \citet{Lebzelter_etal_2023} (C-rich for $7<\Delta\lambda_\mathrm{RP}<11$ with $\gbp<19$, O-rich for \fieldName{is\_cstar} false, the remaining being left unclassified).
A uniform noise of $\pm0.5$ is added to the abscissa of the DR3 sample to smooth the rendering, its values clustering on a discrete set.
}
\label{Fig:dr3_dr4_deltawl}
\end{figure}

This appendix compares \lpvcatDRfour with \lpvcatDRthree \citep{Lebzelter_etal_2023}, which contains 1\,720\,588 sources.
We first analyse the source gains and losses, then show the difference in amplitude distribution, and finally compare the chemical type identifications.

\paragraph{Sources gained and lost.}
A quarter of the \lpvcatDRthree sources have no counterpart in the \lpvcatDRfour catalogue, while a majority of them are still in the \Gaia DR4 variability classification table \tableName{vari\_classifier\_result} \citep{DR4-DPACP-258}.
63\% of them are in that table with the same source ID, either as LPVs (but filtered out on the way to \lpvcatDRfour), as irregular variables, or as unclassified.
9\% are in that table with a different source ID (found by a $1\arcsec$ crossmatch).
The remaining 28\% have no source of that table within $1\arcsec$, being either absent from DR4 or never processed for variability.
The distributions of each group as a function of their DR3 mean \gmag magnitude are shown in Fig.~\ref{Fig:dr3_dr4_lost_sources}, the loss being concentrated at the faint end and peaking near \gmag${}\simeq18.5$~mag.

\paragraph{Amplitudes.}
\lpvcatDRfour covers a much larger amplitude range of the sources, as \lpvcatDRthree was limited to $\trimmedrangeG>0.1$~mag, while \lpvcatDRfour imposes no such condition and extends an order of magnitude lower, as shown in Fig.~\ref{Fig:dr3_dr4_trimmed_range}.
This $\trimmedrangeG<0.1$~mag population contributes to 64\% of \lpvcatDRfour, and is the main reason for the growth between the two releases.
Above $\trimmedrangeG \simeq 0.2$~mag, the two catalogues are of comparable size, and their distributions are closely similar.

\paragraph{Chemical types.}
DR3 published a carbon-star flag, \fieldName{is\_cstar}, together with the recommendation to restrict it to $7<\Delta\lambda_\mathrm{RP}<11$ and $\gbp<19$~mag in order to obtain a reliable sample (30\,023 carbon star candidates).
\lpvcatDRfour instead directly publishes the chemical type (C-rich, O-rich, or undefined), derived with an improved procedure involving the two-dimensional distribution of the two highest spectral peaks (Appendix~\ref{Appendix:Spectra}) that identifies 28\,436 carbon stars.
The two are compared in Fig.~\ref{Fig:dr3_dr4_deltawl}, in the plane of $\Delta\lambda_\mathrm{RP}$ against colour used for \lpvcatDRthree by \citet{Lebzelter_etal_2023}.
The DR3 selection is by construction a slice in $\Delta\lambda_\mathrm{RP}$, with an additional magnitude condition, whereas the DR4 classification is not constrained to that plane.
The counts are similar between DR3 and DR4, but only about 19\,500 carbon candidates are common to both.
The improvement in \lpvcatDRfour lies in the reliability of the identification, which is quantified in Sect.~\ref{Sect:quality_Cstars}.

\section{Inter-CU tables comparisons}
\label{Appendix:interCU}

\subsection{Comparison with CU5 photometry}
\label{Appendix:interCU_cu7_cu5}

\begin{figure}
\centering
\includegraphics[width=\columnwidth]{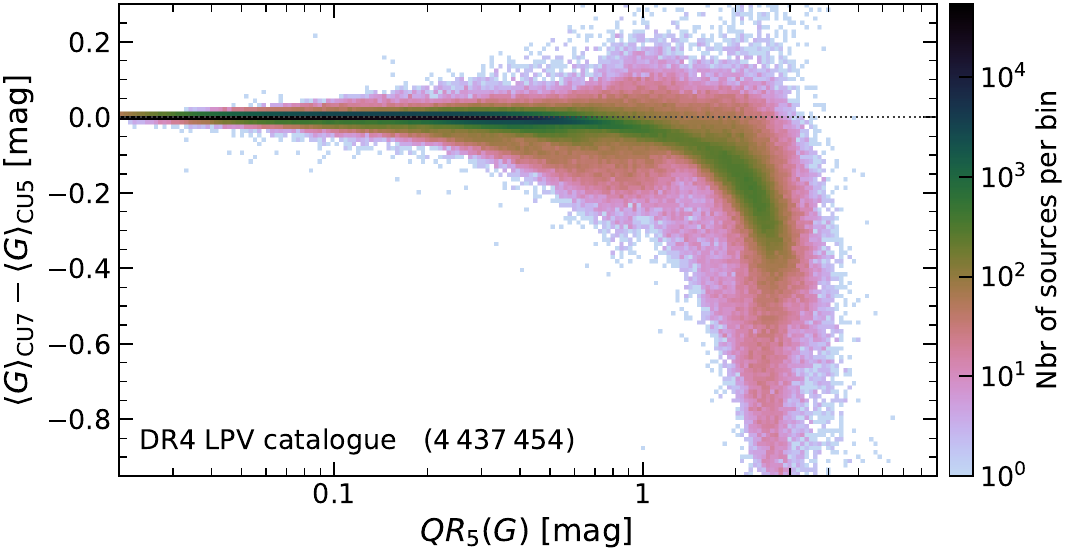}
\caption{
Difference between the CU7 (\fieldName{mean\_mag\_g\_fov}) and CU5 (\fieldName{phot\_g\_mean\_mag}) mean \gmag values as a function of \trimmedrangeG.
The axis ranges have been truncated for better visibility.
}
\label{Fig:cu7_cu5_mean_g}
\end{figure}
Section~\ref{Sect:quality_models} discussed the two mean magnitudes provided by CU7, the mean magnitudes from the clean CU7 time series published in \tableName{vari\_summary} for all variable stars (\fieldName{mean\_mag\_g\_fov} for \gmag), and the Fourier constant term of the light curve models available in \tableName{vari\_long\_period\_variable} when a photometric model is published for LPVs (\fieldName{model\_g\_mean\_mag} for \gmag).
A third estimate of the mean magnitude is available, that of CU5, published for all DR4 sources as \fieldName{phot\_g\_mean\_mag} in table \tableName{all\_source\_photometry} (Evans et al., in prep.).
This mean is derived from the inverse-variance weighted mean flux, which is optimal for a constant star where every epoch measures the same flux.
In a variable star, however, the flux genuinely changes, and since the flux uncertainty grows with the flux, the weights penalise the epochs where the star is bright.
As a result, the CU5 mean favours the faint end of the star's flux distribution.
This is clearly visible in Fig.~\ref{Fig:cu7_cu5_mean_g}, which plots the difference between the CU7 and CU5 mean values as a function of \trimmedrange amplitude.
The deviation increases with amplitude, being negligible below $\trimmedrangeG = 1$~mag, reaching $-0.14$~mag between 1 and 3~mag, and increasing to $-0.40$~mag above 3~mag (median values).

In addition to these mean magnitudes, CU7 also publishes the mean of the epoch fluxes (\fieldName{mean\_flux\_g\_fov} in \tableName{vari\_summary}).
It is not discussed here.
The CU5 mean flux (\fieldName{phot\_g\_mean\_flux} in \tableName{all\_source\_photometry}), on the other hand, is the flux counterpart of \fieldName{phot\_g\_mean\_mag}.

\subsection{Comparison with CU8 classification}
\label{Appendix:interCU_cu7_cu8}

\begin{table}
\caption{Chemical classification of the \lpvcatDRfour candidates, compared with the spectral types derived by CU8 from the BP/RP spectra.}
\centering
\setlength{\tabcolsep}{4.5pt}
\begin{tabular}{l|rrr|r}
\hline\hline
 & \multicolumn{3}{c|}{CU7 LPV catalogue} & \\
\cline{2-4}
CU8                         &                C &                    O &         Unclassified &       Total \\
\hline
\texttt{AGBC}, flag $=0$    &          21\,769 &                    5 &            1\,785 &     23\,559 \\
\texttt{M} or \texttt{K}    &           1\,806 &          1\,133\,841 &       1\,300\,735 & 2\,436\,382 \\
No type                     &           3\,494 &             669\,343 &          544\,999 & 1\,217\,836 \\
\hline
\texttt{AGBC}, flag $\neq0$ &              727 &              32\,831 &          173\,028 &    206\,586 \\
Other type                  &              640 &             169\,525 &          382\,926 &    553\,091 \\
\hline
Total                       &          28\,436 &          2\,005\,545 &       2\,403\,473 & 4\,437\,454 \\
\hline
\end{tabular}
\tablefoot{
The CU8 carbon class is \texttt{AGBC}, and the quality flag is \fieldName{flags\_espels\_spectraltype}$\,=0$.
The first three rows are ordered so that the corresponding classes lie on the diagonal.
}
\label{tab:cu7_cu8_chemistry}
\end{table}

CU8 derives spectral types from the mean (not epoch) BP/RP spectra \citep{DR4-DPACP-237}, published in \fieldName{spectraltype\_espels} in table \tableName{ap\_xp}.
The CU8 carbon class is \texttt{AGBC}, which should be restricted to the quality flag \fieldName{flags\_espels\_spectraltype}$\,=0$.

Table~\ref{tab:cu7_cu8_chemistry} compares our chemical type with the spectral types derived by CU8.
A chemical type is assigned in \lpvcatDRfour to 46\% of the sources, while a CU8 spectral type implying C-rich (\texttt{AGBC} with flag $=0$) or O-rich (\texttt{M} or \texttt{K}) chemistry is available for 55\% of the sources in \lpvcatDRfour.
In the intersection sample containing 1\,157\,421 sources, the two classifications agree for 99.84\% of the cases, leaving only 1\,811 disagreements.

If we limit the analysis to the samples of carbon stars, the sample in \lpvcatDRfour contains 28\,436 candidates, of which only 21\,769 are recovered by CU8.
Among the missing ones, 727 are \texttt{AGBC} with a flag $\neq 0$, 3\,494 have no CU8 type, 1\,806 are classified \texttt{M} or \texttt{K}, and 640 receive another type, mostly ultracool dwarfs.
On the other hand, we recover 21\,769 of the 23\,559 CU8 carbon star candidates.
Only five of the remaining CU8 carbon stars get an O-rich classification, the rest being unclassified.

\section{Catalogue usage recommendations}
\label{Appendix:recommendations}

Here are some recommendations for the use of the catalogue.
\begin{itemize}
\item \fieldName{score\_lpv} grades the reliability of the periodicity, not the likelihood that the source is an LPV, and must not be read as a membership probability.
A score of~1 does not mean that no model is published, since 130\,248 of these sources carry one whose photometric periods are simply not common to \gmag and \grp (they are common to either \gmag and \gbp, or \grp and \gbp).
Studies requiring a secure photometric period should take score $\geq$ 3.
Score~4 adds a published RV model to sources having at least one photometric period common to all three \gmag, \gbp, \grp bands, but RV models are also published for 28\,724 sources of scores 1 and 2.
It must be noted that the RV period need not match the photometric one at any score.
\item The catalogue is a filtered subset of the sources classified as LPVs by the \Gaia variability classification.
Studies aiming at completeness rather than at reliability should therefore also query the classification table, bearing in mind that no time series model is available there.
But all time series are released in DR4.
\item Users interested in oxygen-rich LPVs should not restrict themselves to the sources typed O-rich, many, if not the great majority, of the unclassified ones being expected to be oxygen rich as well, and a deeper investigation of the epoch RP spectra might identify them.
\item The \lpvcatDRfour classification has no S-type class.
The 32 S-type stars of the SIMBAD comparison sample are distributed among the O-rich (19), unclassified (10) and C-rich (3) sources (Sect.~\ref{Sect:quality_Cstars}).
Whether S-type stars could be identified from the epoch RP spectra by other means was not investigated in this paper.
\item Three estimates of the mean \gmag magnitude coexist, the CU7 mean of the CU7-cleaned time series, the CU7 constant term of the Fourier model (when a model is published in \lpvcatDRfour) and the CU5 mean derived from the weighted mean flux.
They differ increasingly with the amplitude of the source, the CU5 mean being biased towards faint magnitudes for large-amplitude variables (Appendix~\ref{Appendix:interCU_cu7_cu5}).
For statistical studies, we recommend the CU7 mean, available for all variables.
For individual source studies, we recommend inspecting the light curve and to decide on the most appropriate one to use.
\item Periods coinciding with the spurious values induced by the scanning law \citep{Holl_etal_2023} should be treated with caution, in particular below 100~d, where they produce the narrow peaks seen in the period distributions.
\end{itemize}

\section{Complementary tables and figures}
\label{Appendix:figures_tables}

\begin{figure}
\centering
\includegraphics[width=\columnwidth]{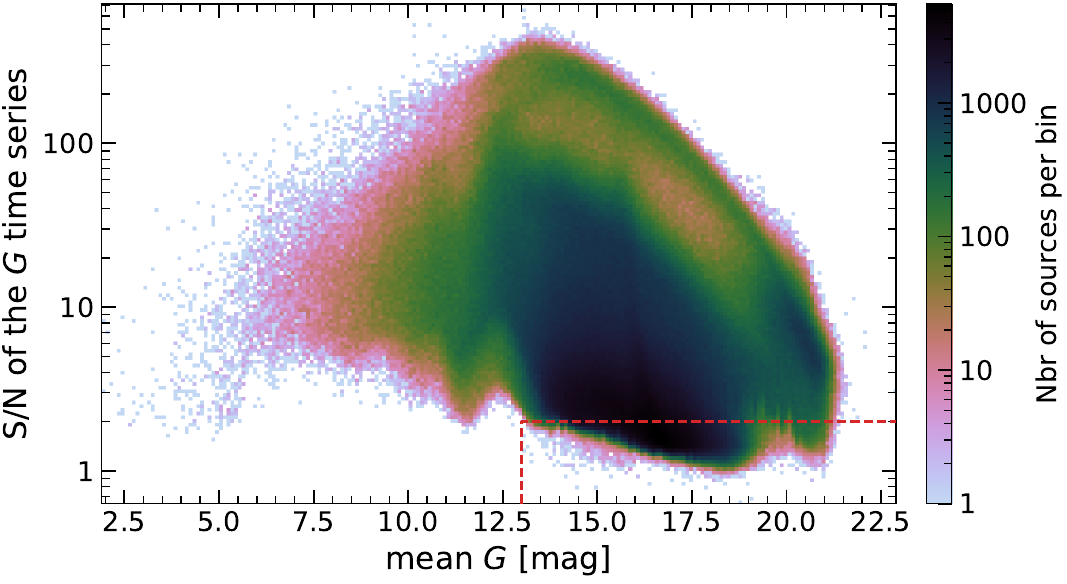}
\caption{
Signal-to-noise ratio of the \gmag time series versus $\textrm{mean}(\gmag)$ for the 5\,599\,341 sources of the initial list that pass the colour criterion (Sect.~\ref{Sect:catalogue_filter}).
The colour scale gives the number of sources per bin.
The red dashed line delimits the region rejected by the signal-to-noise criterion mentioned in Sect.~\ref{Sect:catalogue_filter}.
}
\label{Fig:snr_vs_gmag}
\end{figure}

\begin{figure}
\centering
\includegraphics[width=\columnwidth]{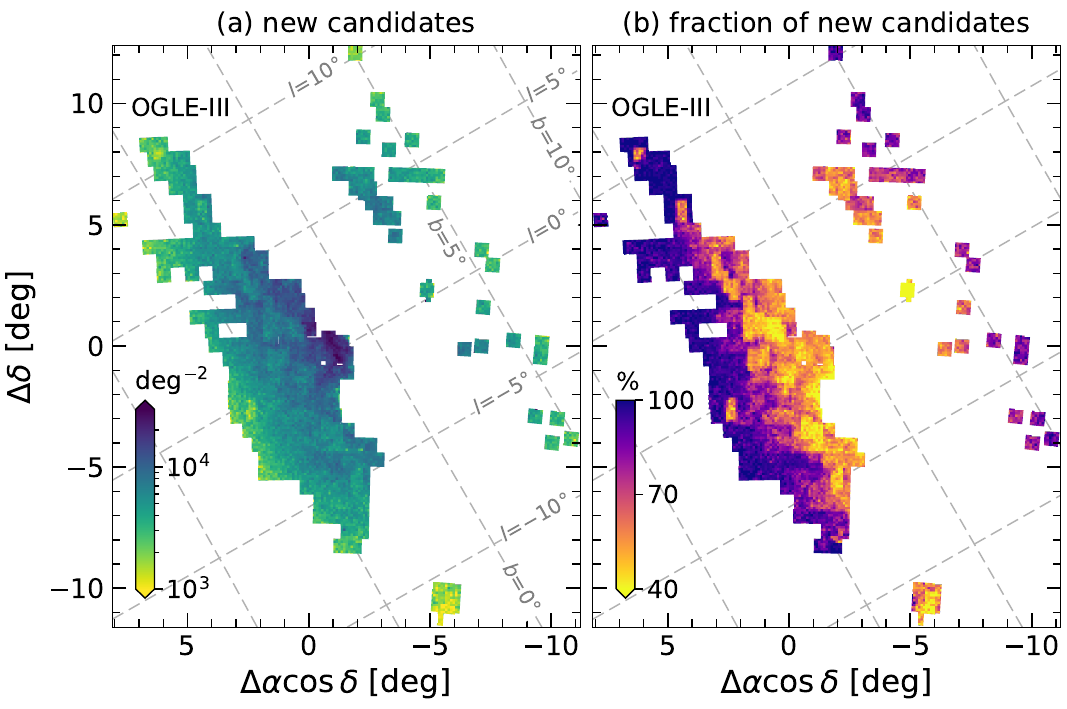}
\caption{
Sky distribution of the 448\,807 \lpvcatDRfour candidates that have no OGLE LPV counterpart ($1\arcsec$ crossmatch) in the OGLE-III footprint of the Galactic bulge (out of 671\,492 DR4 candidates in that footprint).
(a) Surface density of these new candidates, per unit area of the footprint.
(b) Fraction of the candidates that are new (cells with fewer than five candidates are left blank).
Cells are 0.1$\degr$ wide, in a gnomonic projection in equatorial coordinates centred on $(\alpha,\delta) = (269.34\degr, -29.58\degr)$, east to the left.
Dashed lines show Galactic coordinates in steps of 5$\degr$.
}
\label{Fig:ogle_new_sky_bulge}
\end{figure}

\begin{figure*}
\centering
\includegraphics[width=\textwidth]{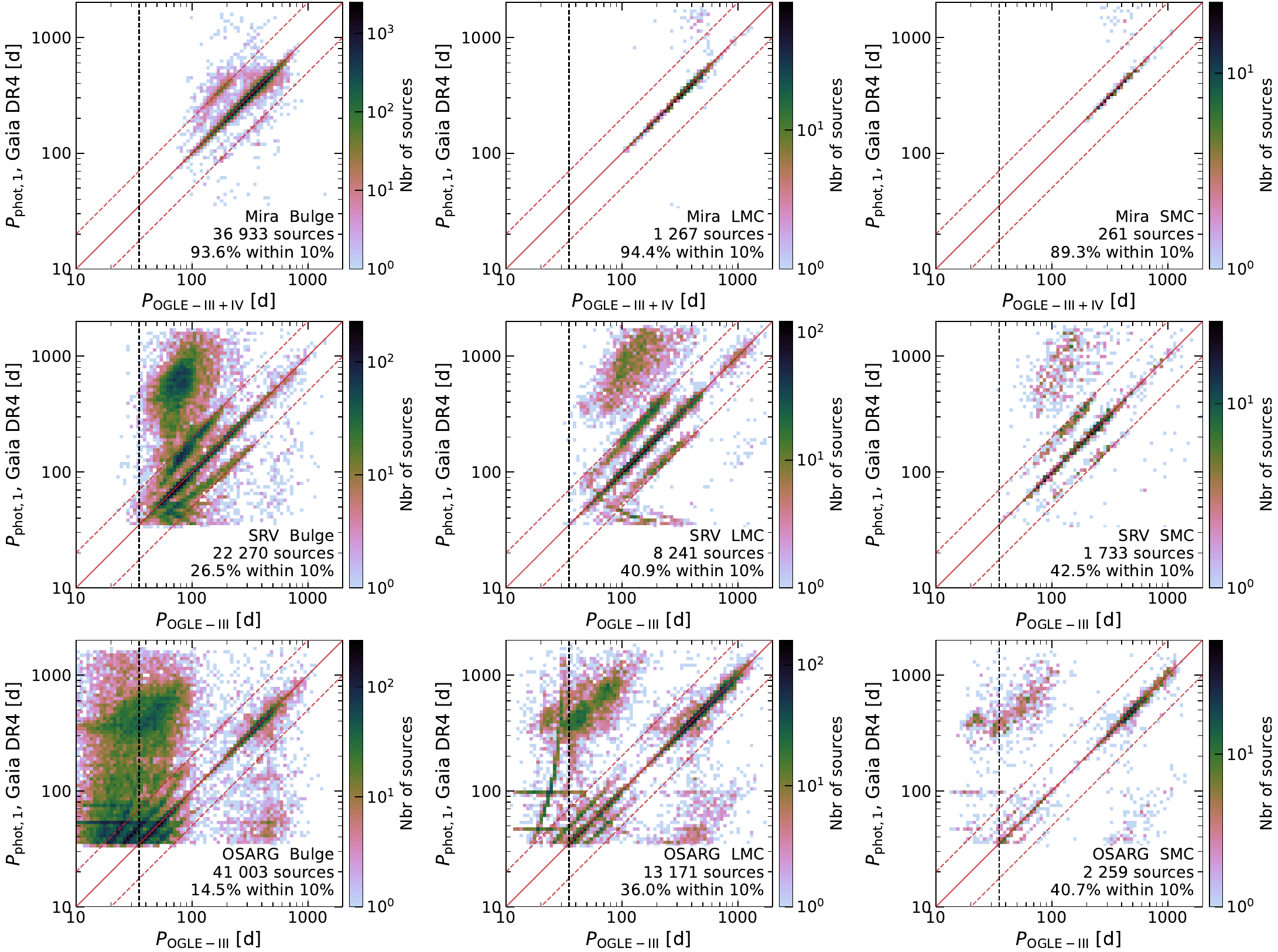}
\caption{
\Gaia DR4 primary photometric period against the primary period of their OGLE counterpart ($1\arcsec$ crossmatch), taken from OGLE-III (SRVs and OSARGs) or OGLE-III+IV (Miras).
The panels show Miras, SRVs and OSARGs from top to bottom, and in the bulge, LMC and SMC from left to right.
The red lines mark the 1:1 (solid) and 1:2 or 2:1 (dashed) relations.
The black vertical dashed line marks the 35~d lower limit imposed on the published \Gaia primary period, to the left of which no match is possible by construction.
The colour scales give the number of sources per bin.
Both axis ranges have been truncated for better visibility.
}
\label{Fig:periods_gaia_ogle_by_type_region}
\end{figure*}

\begin{figure}
\centering
\includegraphics[width=\columnwidth]{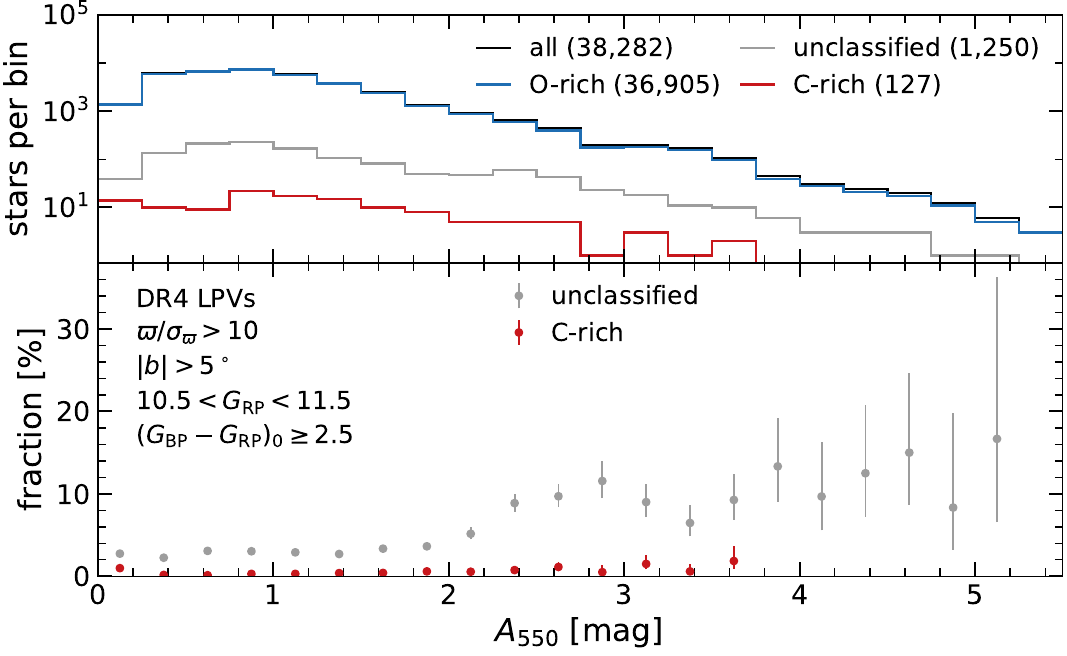}
\caption{
Chemical classification as a function of interstellar extinction in a fixed range of apparent \grp magnitude.
The sample comprises the \lpvcatDRfour sources with $\varpi/\sigma_\varpi>10$, $|b|>5\degr$, $10.5<\grp<11.5$ (not corrected for extinction) and $(\gbp-\grp)_0\geq2.5$ (corrected for extinction using the colour excess as $E(\gbp-\grp)=0.413\,A_{550}$ from the extinction coefficients of \citealt{Wang_Chen_2019}).
The extinction $A_{550}$ is obtained by integrating the 3D extinction density map of \citet{Vergely_etal_2022} along the line of sight up to the distance $1/\varpi$.
\textit{Top panel}: number of sources per 0.25~mag bin of $A_{550}$, for all sources and for the O-rich, C-rich and unclassified ones.
\textit{Bottom panel}: fractions of unclassified and C-rich sources among all sources of each bin, with 1$\sigma$ error bars; zero fractions are not shown.
}
\label{Fig:chemtype_vs_extinction}
\end{figure}

\begin{figure}
\centering
\includegraphics[width=\columnwidth]{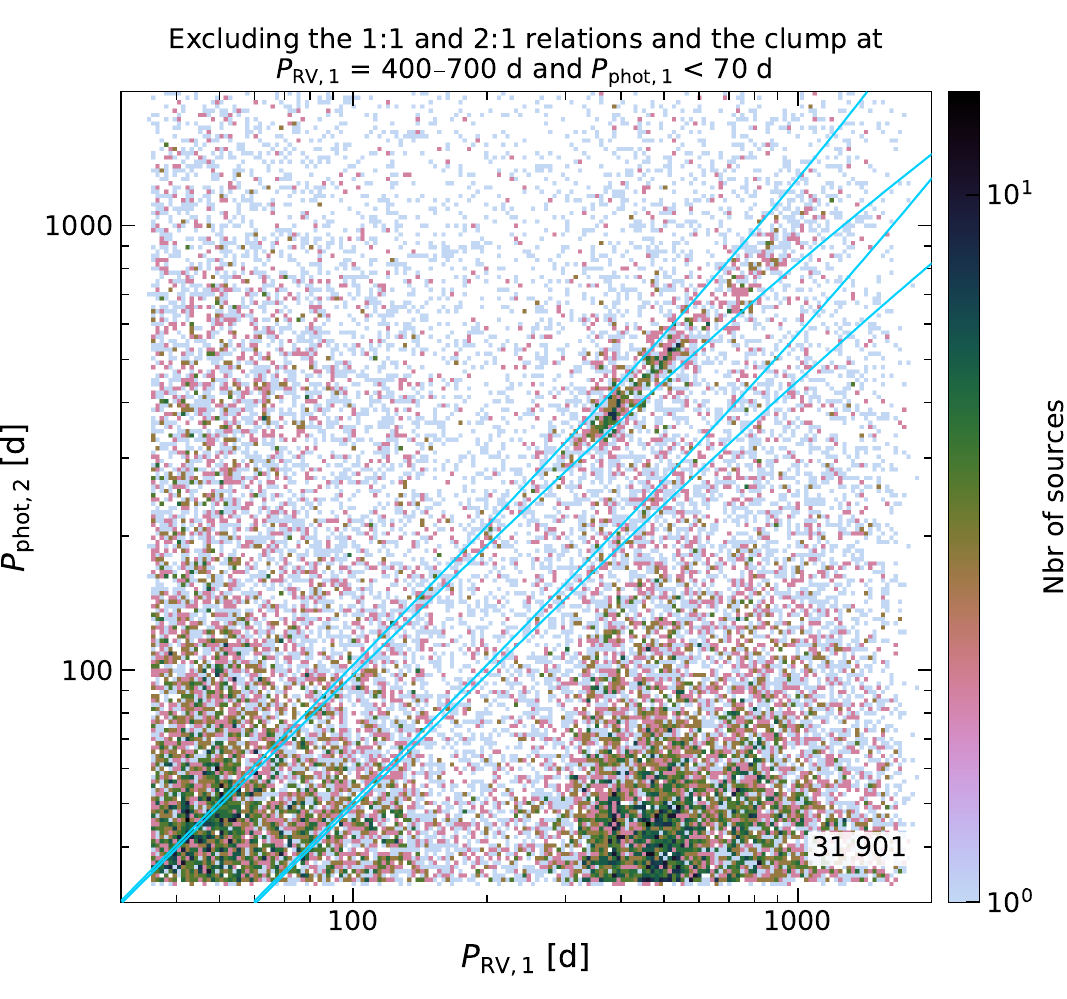}
\caption{
Same as Fig.~\ref{Fig:periods_rv_phot_distribution}, but for the second photometric period, when available, against the RV first period.
The sample is limited to \lpvcatDRfour sources whose $P_\mathrm{phot,1}$ matches neither $P_\mathrm{RV,1}$ nor $P_\mathrm{RV,1}/2$, excluding in addition those in the concentration seen at $P_\mathrm{RV,1}$ between 400 and 700~d with $P_\mathrm{phot,1} < 70$~d in Fig.~\ref{Fig:periods_rv_phot_distribution}.
}
\label{Fig:periods_rv_phot_distribution_Pphot2}
\end{figure}

\begin{figure}
\centering
\includegraphics[width=\columnwidth]{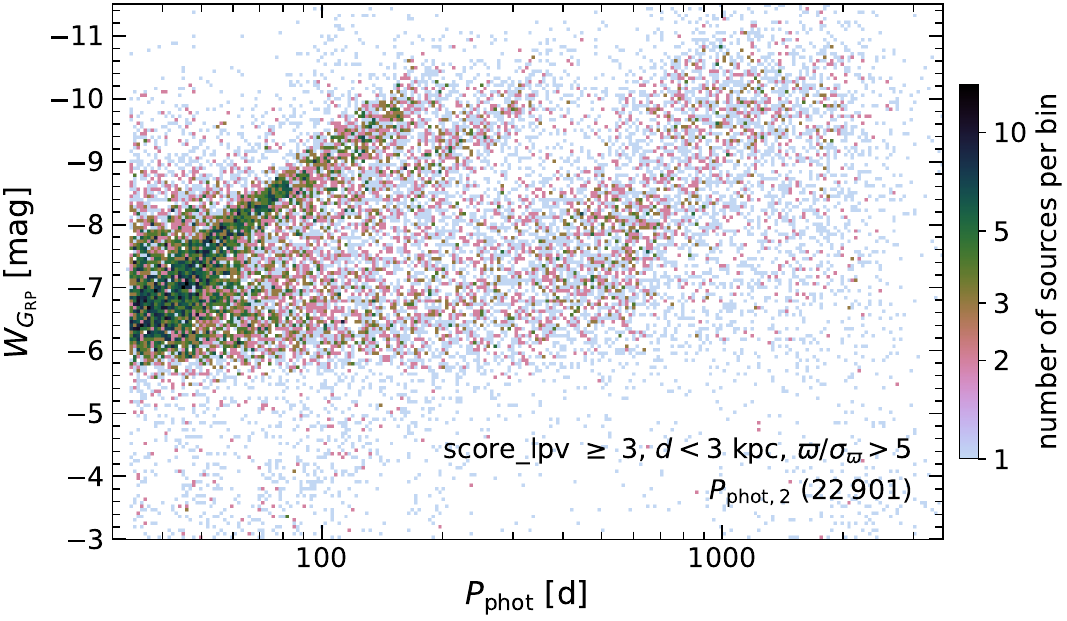}
\caption{
Same as Fig.~\ref{Fig:PL_galactic}, but for the second photometric period, and without the blue contours.
}
\label{Fig:PL_galactic_Pphot2}
\end{figure}

\begin{figure}
\centering
\includegraphics[width=\columnwidth]{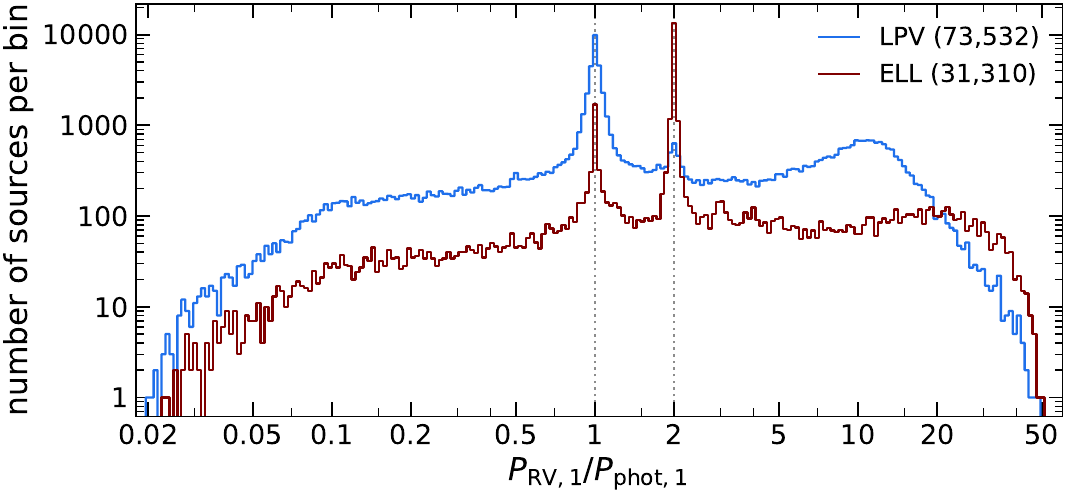}
\caption{
Distribution of the period ratio $P_{\mathrm{RV},1}/P_\mathrm{phot,1}$ of the LPVs (in blue) and ellipsoidal variables (in red) identified in Sect.~\ref{Sect:cases_subclassif} and shown in Fig.~\ref{Fig:subclass_lpv_ell}.
The dotted lines mark the 1:1 and 2:1 ratios.
}
\label{Fig:RV_phot_period_ratio_histograms}
\end{figure}

\begin{figure}
\centering
\includegraphics[width=\columnwidth]{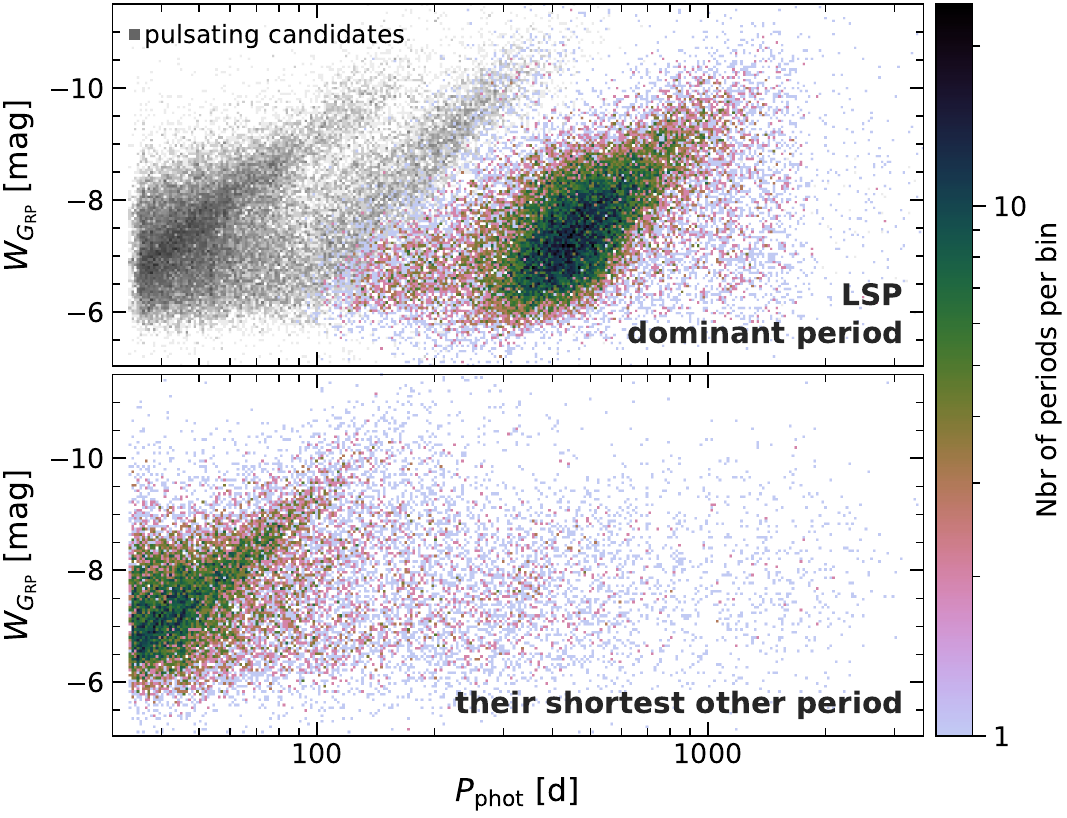}
\caption{
\textit{Upper panel}: Period--Wesenheit diagram of the LSP candidates identified in Sect.~\ref{Sect:cases_subclassif} and shown in Fig.~\ref{Fig:subclass_puls_lsp}, and whose parallax is better than 20\%.
The grey density in the background shows, at their dominant period, the pulsating candidates (non-ellipsoidal and non LSP candidates as classified in Sect.~\ref{Sect:cases_subclassif}) with a parallax better than 20\%.
\textit{Lower panel}: Same as the upper panel, but for the shortest of the other periods published for the multiperiodic LSP candidates.
The axes ranges are truncated for better visibility.
}
\label{Fig:LSP_dominant_period_wesenheit}
\end{figure}

\begin{figure*}
\centering
\includegraphics[width=\textwidth]{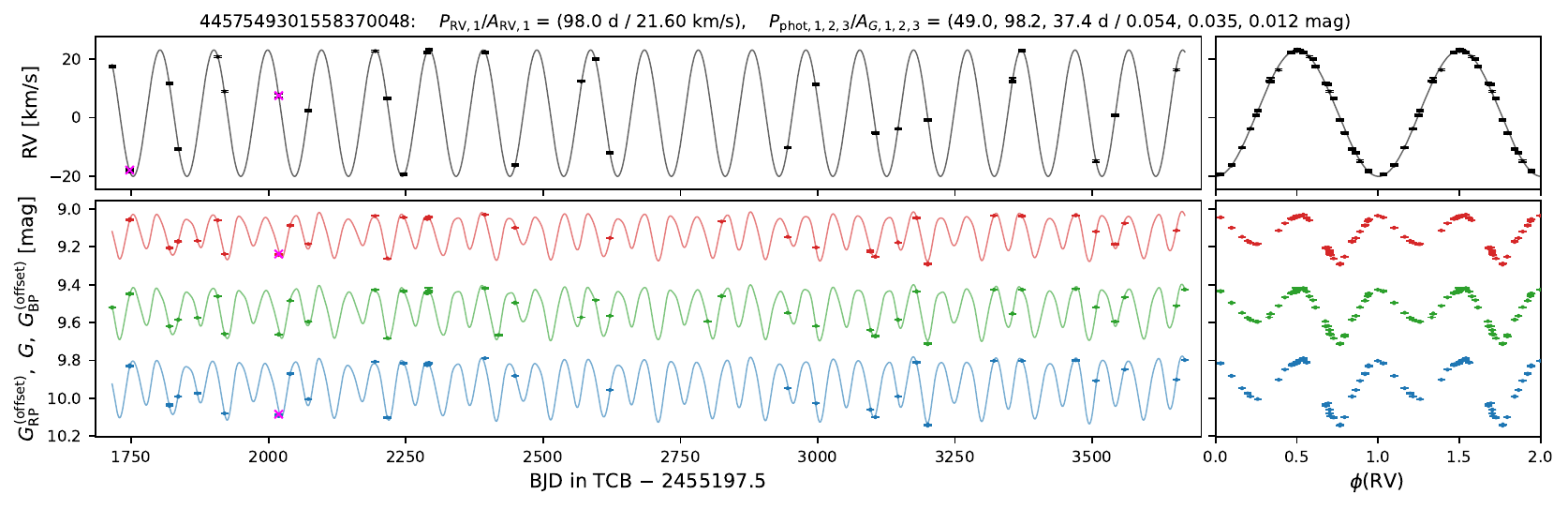}
\includegraphics[width=\textwidth]{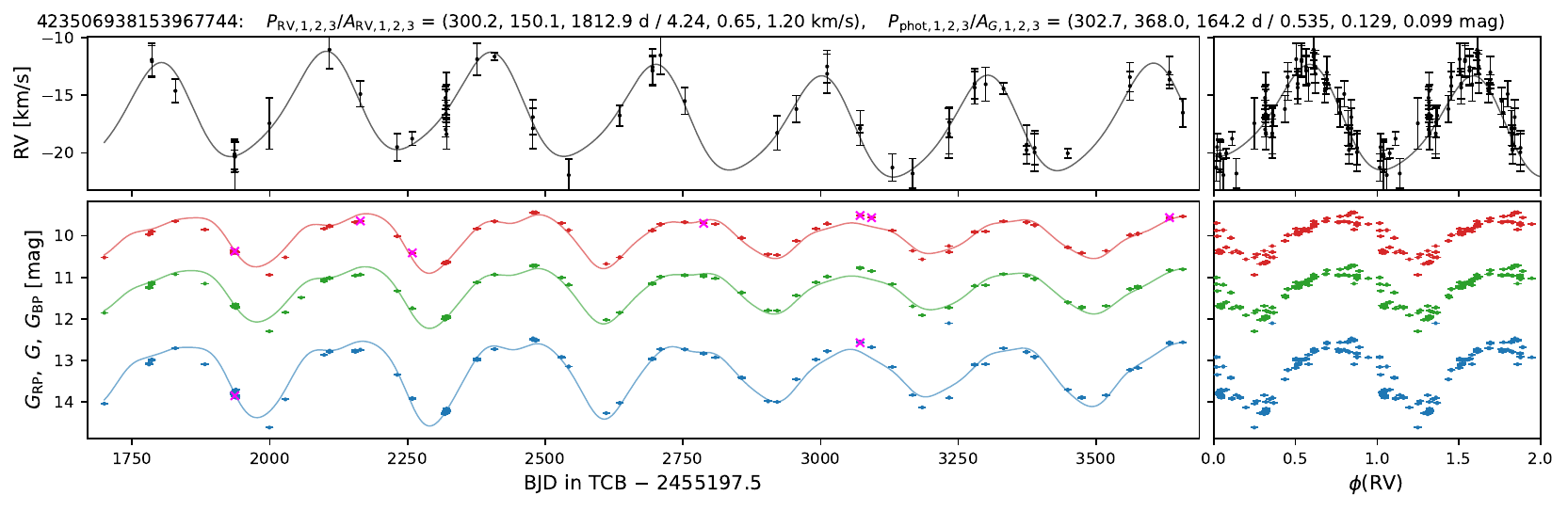}
\includegraphics[width=\textwidth]{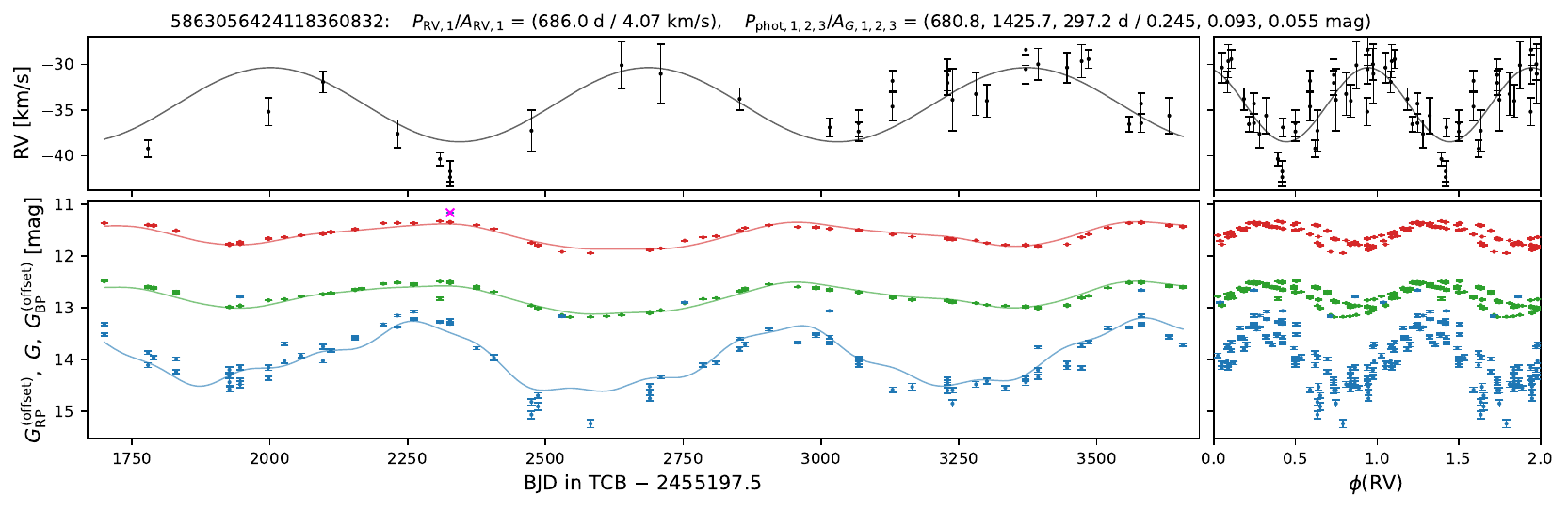}
\caption{
Example time series of sources selected among those shown in \citet{Trabucchi_FPR_2023}.
From top to bottom: an ellipsoidal variable (source 4457549301558370048), a pulsating LPV (423506938153967744), and an LSP variable (5863056424118360832).
The RV data and model are shown in the top panels in each figure, and the photometric data and corresponding models in the bottom panels (in red, green, and blue for \grp, \gmag, and \gbp, respectively).
CU7-rejected epochs (see Eyer et al., in prep.) are marked with magenta crosses.
For visualisation purposes, the \grp and \gbp time series may be shifted by an arbitrary offset, as indicated by the 'offset' label on the ordinate.
The periods and semi-amplitudes of the best-fit \gmag-band and RV time series models are given in the title.
The panels on the right show the time series folded by the RV period.
}
\label{Fig:TimeSeries}
\end{figure*}

Complementary tables and figures mentioned in the main body of the text are given in Tables~\ref{Tab:ogle_incompleteness_origin} to \ref{Tab:simbad_nref60} and Figs.~\ref{Fig:snr_vs_gmag} to \ref{Fig:TimeSeries}, respectively.

\begin{table}
\caption{Origin of the incompleteness of the \lpvcatDRfour catalogue with respect to OGLE, by OGLE variability type.}
\centering
\setlength{\tabcolsep}{3pt}
\begin{tabular}{l | r r r | r}
\hline
 & Mira & SR & OSARG & All \\
\hline
\hline\noalign{\medskip}
OGLE reference        &  68\,106 &  46\,589 & 288\,653 & 403\,348 \\
In DR4 catalogue      &  66\,966 &  45\,738 & 260\,285 & 372\,989 \\
Recovery rate         &   98.3\% &   98.2\% &   90.2\% &   92.5\% \\[3pt]
Missing               &   1\,140 &      851 &  28\,368 &  30\,359 \\
\hline\noalign{\smallskip}
\quad not in classification &   117 &   346 &  10\,173 &  10\,636 \\
\quad in classification     & 1\,023 &   505 &  18\,195 &  19\,723 \\
\quad\quad no best class          &   329 &   200 &   3\,276 &   3\,805 \\
\quad\quad non-LPV class          &    18 &    44 &      664 &      726 \\
\quad\quad LPV, excluded          &   676 &   261 &  14\,255 &  15\,192 \\
\quad\quad\quad failing S/N only        &     0 &     1 &  13\,133 &  13\,134 \\
\quad\quad\quad $<20$ points only       &   593 &   252 &   1\,092 &   1\,937 \\
\quad\quad\quad $\gbp\!-\!\grp\!<\!1$ only &   1 &     1 &        0 &        2 \\
\quad\quad\quad two criteria            &    80 &     4 &        5 &       89 \\
\quad\quad\quad other                   &     2 &     3 &       25 &       30 \\
\hline
\end{tabular}
\tablefoot{
All regions are included.
Each indented block sums to the line above it.
The `other' line counts the sources that are absent for a reason other than the three filtering criteria (4 are removed as overlaps with other \Gaia variability catalogues and 26 not processed).
}
\label{Tab:ogle_incompleteness_origin}
\end{table}

\begin{table}
\caption{Recovery of the ASAS-SN sources in the \lpvcatDRfour catalogue, by ASAS-SN variability type.}
\centering
\begin{tabular}{c | r | r r}
\hline
Selection & ASAS-SN & \multicolumn{2}{c}{Matched $\leq 2\arcsec$} \\
\hline
\hline\noalign{\medskip}
\multicolumn{4}{c}{ASAS-SN sources with amplitudes $\Delta V > 0.15$ mag} \\
\hline
Mira       &    11\,249 &    10\,906 &  97.0\% \\
SR         &   139\,980 &   130\,593 &  93.3\% \\
L          &    74\,497 &    65\,353 &  87.7\% \\
LSP        &        168 &        165 &  98.2\% \\
\hline\noalign{\smallskip}
Total LPVs &   225\,894 &   207\,017 &  91.6\% \\
VAR        &    54\,590 &     3\,256 &   6.0\% \\
non LPV    &   253\,516 &     3\,041 &   1.2\% \\
\hline
\hline\noalign{\medskip}
\multicolumn{4}{c}{ASAS-SN sources with amplitudes $\Delta V \leq 0.15$ mag} \\
\hline
Mira       &          2 &          2 &    --- \\
SR         &    65\,181 &    57\,442 &  88.1\% \\
L          &     9\,522 &     6\,122 &  64.3\% \\
LSP        &         17 &         14 &  82.4\% \\
\hline\noalign{\smallskip}
Total LPVs &    74\,722 &    63\,580 &  85.1\% \\
VAR        &     9\,121 &        638 &   7.0\% \\
non LPV    &    69\,852 &     1\,267 &   1.8\% \\
\hline
\end{tabular}
\tablefoot{
The table compares the number of sources in the ASAS-SN sample with those successfully matched with the \lpvcatDRfour catalogue, the ratio of the latter to the former giving the recovery rate (last column).
The upper and lower parts of the table show the ASAS-SN samples with $V$-band amplitudes $\Delta V > 0.15$ mag and $\Delta V \leq 0.15$ mag, respectively.
`VAR' denotes variables that ASAS-SN left unclassified.
The three groups `Total LPVs', `VAR' and `non LPV' are disjoint.
}
\label{Tab:asassn_recovery_rates}
\end{table}

\begin{table}
\caption{Comparison between SIMBAD spectral type and \lpvcatDRfour chemistry classification.}
\centering
\begin{tabular}{l|r|r|r|r}
      \hline
      \multicolumn{2}{c|}{SIMBAD} & \multicolumn{3}{c}{DR4 catalogue}\\
      \hline
       Spectral type & Total & O-rich & C-rich & undefined\\
       \hline
        K & 10 & 5 & 0 & 5\\
        M0/M1 & 15 & 5 & 0 & 10\\
        M2/M3 & 61 & 41 & 0 & 20\\
        M4/M5 & 101 & 90 & 0 & 11\\
        M6/M7 & 111 & 82 & 0 & 29 \\
        M8-M10 & 27 & 21 & 0 & 6\\
        Me & 2 & 1 & 0 & 1\\
        O-rich & 1 & 0 & 0 & 1\\
        S & 32 & 19 & 3 & 10\\
        C & 111 & 0 & 94 & 17\\
        SC & 7 & 0 & 5 & 2 \\
        N & 1 & 0 & 1 & 0\\
        Total & 479 & 264 & 103 & 112\\
        \hline
\end{tabular}
\tablefoot{
For M-type stars, the given spectral type refers to the hottest type reported.
}
\label{tab:SIMBADspec}
\end{table}

\begin{table*}
\caption{The 497 SIMBAD LPVs defined in Sect.~\ref{Sect:quality_completeness_SIMBAD}, matched against the \lpvcatDRfour catalogue.}
\begin{tabular}{lrrcrrrcccc}
\hline\hline
Name & \multicolumn{1}{c}{RA} & \multicolumn{1}{c}{Dec} & Type & \multicolumn{1}{c}{$V$} & \multicolumn{1}{c}{$N_{\rm ref}$} & \multicolumn{1}{c}{\textit{Gaia} DR4 source id} & $d$ & mean(\gmag) & \trimmedrangeG & $P_\mathrm{phot,1}$\\
 & \multicolumn{1}{c}{(deg)} & \multicolumn{1}{c}{(deg)} & & \multicolumn{1}{c}{(mag)} & & & ($\arcsec$) & (mag) & (mag) & (d)\\
\hline
omi Cet &  34.83663 &  $-$2.97764 & Mi* &  6.53 & 1580 & 2493390319631956352 & 0.07 & 3.38 & 2.77 & 330 \\
R Leo   & 146.88952 &    11.42884 & Mi* &  7.53 &  939 &  612958873284344448 & 0.20 & 4.05 & 2.51 & 312 \\
R Aqr   & 355.95610 & $-$15.28449 & Sy* &  7.68 &  818 & 2419576358847950592 & 0.01 & 6.36 & 4.83 & 366 \\
T CrB   & 239.87568 &    25.92017 & Sy* & 10.25 &  800 & 1220110705972528512 & 0.00 & 8.76 & 0.34 & 114 \\
CH Cyg  & 291.13777 &    50.24142 & Sy* &  7.08 &  796 & 2130088038314195200 & 0.01 & 5.25 & 1.14 & 911 \\
... \\
\hline
\end{tabular}
\tablefoot{
RA and Dec are the SIMBAD positions (ICRS, J2000), $d$ is the crossmatch separation, mean(\gmag) and \trimmedrangeG are taken from \tableName{vari\_summary}, and $P_\mathrm{phot,1}$ is the first published photometric period (`--' if no photometric model is published).
A full version is available at the CDS.
}
\label{Tab:simbad_nref60}
\end{table*}

\end{appendix}

\end{document}